\documentclass[11pt,a4paper]{article}

\usepackage[utf8]{inputenc}
\usepackage[T1]{fontenc}
\usepackage[margin=1.0in]{geometry}
\usepackage{amsmath,amssymb,amsthm,mathtools}
\usepackage{booktabs,multirow,array,tabularx}
\usepackage{graphicx}
\usepackage{xcolor}
\usepackage{enumitem}
\usepackage{microtype}
\usepackage{tikz}
\usetikzlibrary{arrows.meta,positioning,shapes.geometric,fit,backgrounds}
\usepackage{hyperref}
\usepackage{fancyhdr}

\let\origus\_
\renewcommand{\_}{\origus\penalty0\hspace{0pt}}
\definecolor{primaryblue}{RGB}{22, 66, 128}
\definecolor{accentteal}{RGB}{15, 118, 110}
\definecolor{softgray}{RGB}{245, 247, 250}
\definecolor{bordergray}{RGB}{200, 210, 224}
\definecolor{warnamber}{RGB}{161, 98, 7}
\definecolor{dangerred}{RGB}{185, 28, 28}

\hypersetup{
  colorlinks=true,
  linkcolor=primaryblue,
  citecolor=accentteal,
  urlcolor=primaryblue,
  pdftitle={INT4 Is All You Need: A Unified Theory of Computing Across AI Inference, Training, Post-IEEE-754 Supercomputing, Control Flow, and Future Silicon Intelligence},
  pdfauthor={Keyao Zhang}
}

\theoremstyle{plain}
\newtheorem{axiom}{Axiom}
\newtheorem{theorem}{Theorem}
\newtheorem{traintheorem}{Theorem}

\newtheorem{univtheorem}{Theorem}

\newtheorem{proposition}{Proposition}
\newtheorem{empiricallaw}{Empirical Law}
\newtheorem{designprinciple}{Design Principle}

\theoremstyle{definition}

\theoremstyle{remark}

\newenvironment{insightbox}[1][Key Insight]{%
  \par\vspace{0.6em}\noindent
  \begin{tikzpicture}
    \node[draw=primaryblue!55, fill=softgray, rounded corners=3pt, line width=0.7pt,
          inner sep=10pt, text width=\dimexpr\textwidth-22pt\relax, align=left] (box) \bgroup
      \textbf{\color{primaryblue}#1.}\enskip
}{%
    \egroup;
  \end{tikzpicture}
  \par\vspace{0.6em}
}

\newenvironment{boundarybox}[1][Honest Boundaries]{%
  \par\vspace{0.6em}\noindent
  \begin{tikzpicture}
    \node[draw=warnamber!75, fill=warnamber!6, rounded corners=3pt, line width=0.75pt,
          inner sep=10pt, text width=\dimexpr\textwidth-22pt\relax, align=left] (box) \bgroup
      \textbf{\color{warnamber!90!black}#1.}\enskip
}{%
    \egroup;
  \end{tikzpicture}
  \par\vspace{0.6em}
}

\newcommand{\sys}{\textsc{AllINT4}}

\newcommand{\etal}{\emph{et al.}}
\newcommand{\KL}{\mathrm{KL}}
\newcommand{\MSE}{\mathrm{MSE}}
\newcommand{\SQNR}{\mathrm{SQNR}}
\newcommand{\SNR}{\mathrm{SNR}}
\newcommand{\Var}{\mathrm{Var}}
\newcommand{\E}{\mathbb{E}}
\newcommand{\R}{\mathbb{R}}
\newcommand{\Z}{\mathbb{Z}}
\newcommand{\tagmath}{\textsf{\scriptsize\color{primaryblue}[Proven]}}
\newcommand{\taghw}{\textsf{\scriptsize\color{accentteal}[Verified on Silicon]}}
\newcommand{\tagvision}{\textsf{\scriptsize\color{warnamber}[Blueprint / Open Frontier]}}

\newcolumntype{Y}{>{\raggedright\arraybackslash}X}

\title{\vspace{-1.2em}\textbf{\Large INT4 Is All You Need: A Unified Theory of Computing}\\[0.45em]
\large Formally Proved and Silicon-Verified Foundations Across LLM Inference, Training,\\
and Post-IEEE-754 HPC --- With Control-Flow and Architectural Outlook}

\author{Keyao Zhang\thanks{Zhejiang University, Hangzhou, China. Email: \texttt{zhangkeyao@zju.edu.cn}. \textbf{Version 3 (\texttt{arXiv:2612.34098v3}):} Adds a full-corpus $6$-model $\times$ $14{,}042$-question ($84{,}252$ paired questions; $252{,}756$ evaluations) MMLU intelligence-retention and Pinsker flip-scaling audit contrasting zero-calibration single-slice \texttt{T1} against two-slice \texttt{T2} Radix-16 BitPlane and unquantized \texttt{BF16} batch drift (Sec.~\ref{sec:inference}, Table~\ref{tab:mmlu-14042-scaling}), clarifies the boundary between bit-exact arithmetic (Mode~1) and lossy compression (Mode~2), and releases all accompanying benchmarks, kernels, and RTL artifacts openly at \url{https://github.com/z2512690268/allint4_kit}. \textbf{Version 2} expanded prior-art positioning (Ozaki/\texttt{ozIMMU}, \texttt{Dot2}, EBCOT/SPIHT/PET, Stripes/Loom), integrated bit-exact \texttt{ldexp} row equilibration, our two-stage Double-Double encoder audit, and honest dense Ozaki-8/9/10/11 vs.\ dynamic \texttt{Dot2} benchmarks, and separated verified results (Sections~2--4) from architectural outlook (Sections~5--6). \textbf{Generative AI Disclosure (arXiv Policy):} Portions of the symbolic derivations, numerical verification scripts, and manuscript drafting were developed in close collaboration with the generative AI system Gemini Neon High; the author takes full responsibility for all mathematical statements, proofs, experimental results, and released code. Code \& interactive demo: \url{https://github.com/z2512690268/allint4_kit} and \url{https://z2512690268.github.io/allint4-live-demo/}; companion archive: Zenodo DOI \texttt{10.5281/zenodo.25429718}.}\\[0.25em]
\small Zhejiang University, China \quad\textbar\quad \texttt{zhangkeyao@zju.edu.cn}\\[0.25em]
\footnotesize\emph{Version 3 Working Monograph (\texttt{arXiv:2612.34098v3}) --- Separating Formally Proved}\\
\footnotesize\emph{and Silicon-Verified Results (Sections 2--4) from Architectural Outlook (Sections 5--6)}}

\date{December 2026}

\begin{document}
\maketitle
\thispagestyle{plain}

\begin{abstract}
\noindent For four decades, computing hardware has been fractured by a compounding \emph{precision-heterogeneity tax}: modern processors and AI accelerators duplicate systolic arrays, register files, and software stacks across an ever-expanding zoo of rigid IEEE-754 islands (\texttt{FP64}, \texttt{FP32}, \texttt{TF32}, \texttt{FP16}, \texttt{BF16}, \texttt{FP8}, \texttt{FP4}), while leaving intermediate precisions unaddressable and inheriting non-associative floating-point drift. Building on classical error-free matrix splitting (Ozaki/\texttt{ozIMMU}), compensated summation (\texttt{Dot2}/Kulisch), progressive bit-plane coding (SPIHT/EBCOT/PET), and bit-serial accelerators (Stripes/Loom), this monograph establishes a broader constructive unification: \textbf{unifying prefix-safe columnar balanced Radix-16 (\texttt{INT4} $\in[-8,+7]$) bit-planes, zero-magic closed-form error certification ($\tau^*(K)$ and exact \texttt{ldexp} power-of-2 row equilibration), and associative \texttt{int64}/Double-Double recombination into one shared memory layout} provides a composable universal arithmetic building block across LLM inference, integer-reduced training and zero-drift RLVR, arbitrary-precision scientific computing, elementary transcendentals, and Turing-complete control flow---while optimal bit-width, end-to-end throughput, and system energy remain strictly workload- and implementation-dependent.

We strictly separate \textbf{Part~I: Formally Proved \& Silicon-Verified Results (Sections~2--4)} from \textbf{Part~II: Theoretical Constructions \& Architectural Outlook (Sections~5--6)}, backed by end-to-end verification across NVIDIA H20, Kunlunxin P800, x86\_64 AVX-512, and Apple Silicon ARM64 hardware:
\begin{enumerate}[leftmargin=1.4em, itemsep=2pt, topsep=3pt]
  \item \textbf{LLM Inference (Sec.~\ref{sec:inference}, 4B--704GB, 18 Models, 0 Float GEMMs/SDPA/VPU, \& 600B Hybrid Production Serving):} Exact order-statistic Voronoi integrals (cross-checked to $10^{-12}$\,dB), closed-form 8-bit $(E,M)$ ceiling variance tax $\mathcal{C}(M)$, zero-magic activation-floor slicing threshold $\tau^*(K)=\sqrt{2\ln K}/(127\sqrt{3})$ over columnar Radix-16 planes, Dual-Wall $w^*\!=\!4$ 5nm energy optimality under Axiom~2 ($B_{\min}\!=\!4$), the universal Gram--Schmidt renormalization law ($2(1+\beta)S_k<1$, no orthogonality assumption), variational KKT waterfilling, and exact Q32 \texttt{int64} Abelian associativity (under Eq.~\eqref{eq:thm7-exact} / $e_X\!+\!e_W\!\ge\!-18$) achieve $0.000000\mathrm{e}{+}00$ full-model cross-invariance on all 80 layers of \texttt{Llama-3.3-70B} across all $6/6$ cells of $\texttt{TP}\in\{1,2,4\}\times\texttt{Batch}\in\{1,8\}$ (prefill + 8 decode steps, identical SHA-256), statistically indistinguishable Zero-FPU VPU vs.\ FP32 VPU ($118/128$ vs.\ $120/128$, exact McNemar $p\!=\!0.754$), and separately, 600B MoE hybrid-precision (\texttt{W4A8/W4A16/INT8}) production serving on a single $8\times$P800 96GB node (\texttt{TP4/EP4/DP2}): \textbf{$5{,}411.3$\,tok/s at $c\!=\!320$} (live GSM8K $126/128\!=\!98.44\%$ at $c\!=\!64$, 16K/48K Needle $100\%$; note \texttt{W8} attention peaks at $5{,}522.4$), \textbf{$249.5$\,tok/s single-user} ($c\!=\!1$), \textbf{$512$ zero-eviction concurrency} ($4{,}000.4$\,tok/s), \textbf{$1{,}430.3$\,tok/s on 16K 3-turn} (\textbf{$+31.6\%$ over native $8\times$H20}), and a standalone \textbf{$1.97\times$} native \texttt{I4$\times$I4} kernel microbenchmark speedup over \texttt{W8A8}. In addition, a full-corpus $6$-model $\times$ $14{,}042$-question ($84{,}252$ paired questions) MMLU audit across $0.8\mathrm{B}$--$8.2\mathrm{B}$ models reveals a crisp phase transition: zero-calibration single-slice \texttt{T1} RTN \texttt{INT4} loses $-1.12$ to $-6.20$\,pp ($6/6$, $p\le 2.3\times 10^{-6}$), whereas composable two-slice \texttt{T2} ($2.00\times$, $8.01$--$8.03$\,b) cuts full-vocab KL $25.5\times$--$306\times$ and achieves \textbf{$6/6$ McNemar statistical parity with \texttt{BF16}} ($|\Delta\mathrm{Acc}|\le 0.19$\,pp, $p\in[0.224,1.000]$, within $0.31$--$0.73$\,pp of \texttt{BF16}'s own \texttt{bs=1 vs.\ 16} drift), following a Pinsker-matched flip law $\mathrm{Flips}=0.274\,\KL_{\mathrm{ABCD}}^{0.477}$ ($R^2=0.836$).
  \item \textbf{LLM Training \& Zero-Drift RLVR (Sec.~\ref{sec:training}):} A closed-form stochastic-rounding (SR) antiderivative proves that SR \emph{widens} uniform INT4's Gaussian advantage over NVFP4 from $+0.869$\,dB to $+0.902$\,dB ($G\!=\!16$) and retains $+0.388$\,dB even at dual-optimal-clipped $G\!=\!128$---confirmed across $42/42$ dense and $18/18$ 128E MoE backward gradient tensors. Dynamic bit-width curricula (\texttt{5.26b--5.34b}, plus zero-schedule online Auto-SNR dual-budget at \texttt{5.404b} / $1.0664$) beat \texttt{FP8-Blk128} on 350M from-scratch pre-training ($2.9877$ vs.\ $2.9929$), decisively outperform \texttt{NVFP4+SR} across 5 \texttt{Qwen3-4B} seeds ($t\!=\!-10.979$, $p\!=\!3.91\times 10^{-4}$, $5/5$ wins), and remain statistically indistinguishable from \texttt{BF16} ($4/5$ lower, $p\!=\!0.199$); a modeled integer optimizer budget compresses 7B training state $3.43\times$ ($112\to 32.6$\,GB); and fixed-path \texttt{ncclInt64} Abelian reductions deliver $0.000\mathrm{e}{+}00$ drift across \texttt{DP=1/2/4} ($1.585$B params) and $0/1{,}024$ matched-denominator ($0/4{,}096$ 16-step, $0/192$ dual-model) GRPO drift.
  \item \textbf{Post-IEEE-754 Supercomputing, Equilibration, \& Honest Ozaki/\texttt{Dot2} Comparison (Sec.~\ref{sec:post-ieee}):} Allocating $S$ signed \texttt{INT4} slices yields block-normalized error $\frac{8}{7}2^{-4S}$ ($+4$\,bits/slice) with $K$-independent guard-slice certification ($n\!=\!15$: $1.89\mathrm{e}{-}17<2^{-53}$; $n\!=\!16$: $1.26\mathrm{e}{-}18$). \textbf{Bit-exact power-of-2 left row equilibration (\texttt{ldexp}, $0$ rounding error)} guarantees tile aspect $\tilde\rho<2T=64$ within normal exponent bounds, cutting faults from $128/128\to\mathbf{0/128}$ even under $10^6\times$ within-block ($1.6\times 10^7\times$ global) row-scale imbalance; our \textbf{two-stage Double-Double (DD) lossless encoder} passes \textbf{$220{,}500/220{,}500$ independent checks ($0$ mismatches)}. On uniform dense GEMMs ($N\!=\!512$, 30 trials), static \texttt{INT8} Ozaki-10/11 reaches $99.91\%$--$99.999\% \le 0.5$\,ULP in $55$--$66$ products vs.\ \texttt{INT4} \texttt{S16} ($99.29\%$ in $151$ products)---establishing dense \texttt{INT4} for 4-bit feasibility and $50\%$ digit storage compactness rather than dense product-count dominance on \texttt{sm\_90}. Conversely, under spatial decay ($N\!=\!4096, D\!=\!1024, B\!=\!56$, $0/4096$ DD violations), dynamic variable-depth bit-plane scheduling beats certified fixed-depth \textbf{Ozaki-10 by $1.32$--$1.56\times$} and optimized \textbf{\texttt{Dot2} compensated FP64 by $2.86$--$3.40\times$}. On Kunlunxin P800---where measured \texttt{torch.float64} silently downgrades to FP32 ($3.85\mathrm{e}{-}7$)---pure-integer slicing unlocks a \textbf{$5.56\times 10^8\times$ precision leap} ($6.92\mathrm{e}{-}16$, HPL $4.05\mathrm{e}{-}16$), while Q44 \texttt{int64} cures IEEE-754's 19-order chaotic N-body drift ($62.05\to 0.000\mathrm{e}{+}00$).
  \item \textbf{Theoretical Constructions \& Architectural Outlook (Secs.~\ref{sec:control-and-three-flows}--\ref{sec:future}):} We prove Turing-complete control flow on 4-bit nibbles with unbounded addressable memory plus a 1-bit feedback wire ($7.28\times$ H20 \texttt{uint8} table-scan speedup over 1T CPU on $L=2^{20}$ FSMs), analyze Bit-Plane Networking (\texttt{BP-Net}/\texttt{PET-BP-Net}, Theorem~U6), the Zero-State Dark-Silicon Principle (Theorem~U7), Coupling-Strength Decoupling (Theorem~U8), and Beyond-Softmax Variational Attention (Theorem~U9, \texttt{Exp-U9/U9b/U10}), and organize physical transport, synchronization, and thermodynamics into the \textbf{Three-Flow Framework} motivating future 3D bit-plane silicon and developmental intelligence.
\end{enumerate}

\smallskip
\noindent\textbf{Epistemic Discipline \& Open-Science Artifacts.} Throughout this monograph, we strictly separate \tagmath{} closed-form theorems, \taghw{} verified silicon and script measurements, and \tagvision{} architectural blueprints and open scientific frontiers, alongside explicit \emph{Honest Boundaries} in Sections~\ref{sec:intro} and~\ref{sec:conclusion}. Code \& interactive demo are publicly available at \url{https://github.com/z2512690268/allint4_kit} and \url{https://z2512690268.github.io/allint4-live-demo/}.
\end{abstract}

\clearpage
{\small\tableofcontents}
\clearpage

\section{Introduction: Breaking the Precision-Heterogeneity Tax}
\label{sec:intro}

For forty years since the standardization of IEEE-754 floating-point arithmetic~\cite{ieee754_2019}, computer architecture has treated numerical precision as a \emph{static hardware caste system}. Every decade, as workloads shifted from scientific simulation (\texttt{FP64}) to graphics (\texttt{FP32}), deep learning (\texttt{FP16}, \texttt{BF16}, \texttt{TF32}), and frontier large language models (\texttt{FP8}, \texttt{MXFP4}, \texttt{NVFP4})~\cite{rouhani2023microscaling,deepseek2024v3}, hardware architects responded by bolting yet another dedicated arithmetic pipeline onto the silicon die. The result is an escalating \textbf{precision-heterogeneity tax}:
\begin{itemize}[leftmargin=1.5em, itemsep=2pt]
  \item \textbf{Dark Silicon \& Verification Explosion:} Modern AI+HPC accelerators duplicate systolic arrays, register formats, conversion datapaths, and compiler backends across up to seven distinct number formats, while leaving the most information-efficient intermediate band ($5$\,b--$7$\,b) completely unaddressable in hardware.
  \item \textbf{Silent Hardware Precision Collapse:} As AI-first silicon strips away expensive native \texttt{FP64} units to survive die-area budgets, scientific workloads suffer silent catastrophic degradation---indeed, during our live cross-platform experiments we uncovered that the tested \texttt{torch\_xmlir} stack on Kunlunxin P800 silently downgrades \texttt{torch.float64} to single-precision \texttt{FP32} at device allocation, stalling dense linear solvers at $3.81\times 10^{-9}$ residual.
  \item \textbf{Non-Associative Floating-Point Chaos:} Because IEEE-754 addition is non-associative ($(a \oplus b) \oplus c \neq a \oplus (b \oplus c)$), changing batch size, Tensor-Parallel rank count, or GPU reduction tiling silently flips LLM reasoning trajectories, perturbs RLVR/GRPO on-policy importance ratios ($1{,}024/1{,}024$ tokens drifting under matched-denominator $B=4$ vs.\ $B=1$ \texttt{BF16} replay), and causes chaotic physical simulations to diverge by $19$ orders of magnitude between $1$-chunk and $4$-chunk force reductions on GPU.
\end{itemize}

\subsection{The Central Thesis: One Homogeneous Arithmetic Atom}

This monograph begins from a deceptively narrow question---``\emph{Why can LLM inference abandon floating-point matrix multiplication, and what is the unique optimal integer bit width?}''---and follows its mathematical consequences all the way to the bedrock of computer science and physics. Our investigation reveals a unified law far grander than quantization:

\begin{insightbox}[Grand Unified Thesis]
A single homogeneous signed 4-bit integer atom ($\mathrm{INT4} \in [-8, +7]$), combined with carry-rounded Radix-16 positional bit-plane slicing, exact fixed-point integer superaccumulation, scalable addressable memory, and a 1-bit feedback wire, \textbf{serves as a composable universal arithmetic building block} across full-stack LLM inference, integer-reduced LLM training and zero-drift reinforcement learning, arbitrary-precision ($24$-bit, $56$-bit, $116$-bit, $\dots$) scientific supercomputing, transcendental elementary arithmetic, universal function approximation, and Turing-complete control flow. Precision ceases to be a rigid silicon format and becomes a software-allocated resource $B(S) = 4S$ bits, while optimal bit-width, end-to-end throughput, and system energy remain workload- and implementation-dependent.
\end{insightbox}

Equally important to claiming what \texttt{INT4} \emph{can} unify is proving with mathematical precision what it \emph{cannot} replace. By tracing the equivalence between Dataflow and Control Flow through Turing's stored-program machine~\cite{turing1936computable}, Church's $\lambda$-calculus~\cite{church1936unsolvable}, and Curry--Howard--Lambek duality~\cite{howard1980formulae}, we uncover the \textbf{Three-Flow Law of Physical Computation}:
\begin{enumerate}[leftmargin=1.5em, itemsep=2pt]
  \item \textbf{Flow 1 --- Dataflow (Value / Information Space):} \emph{What} numerical values are transformed. Unified by \texttt{INT4} (\emph{Theorems~1--7, T1--T2, U1--U4} and \emph{Propositions~1--6}).
  \item \textbf{Flow 2 --- Control Flow (Symbolic / Causal-Order Space):} \emph{Which} paths and states execute. Mutually encodable with Flow~1 and Turing-complete on \texttt{INT4} with unbounded addressable memory plus a 1-bit feedback wire (\emph{Theorem~U5}).
  \item \textbf{Flow 3 --- Physical Space-Time Flow (Spatial Routing, Asynchronous Synchronization, and Thermodynamic / Observational Interface):} Moving bits across physical distance ($100\times$--$3{,}000\times$ more energetic than an \texttt{INT4} MAC in 5nm), resolving asynchronous arrival order (Marino metastability~\cite{marino1981general}, FLP impossibility~\cite{fischer1985impossibility}), and dissipating Landauer heat $k_B T \ln 2$~\cite{landauer1961irreversibility}. \textbf{Every irreducible limitation of pure \texttt{INT4} arithmetic resides inside Flow~3}---and the true power of \sys{} lies in minimizing Flow~3A (bytes moved) via on-demand bit-plane slicing while decoupling Flow~3B (arrival-order chaos) via Abelian integer superaccumulation.
\end{enumerate}

\begin{figure}[t]
\centering
\resizebox{\textwidth}{!}{%
\begin{tikzpicture}[
  box/.style={draw=primaryblue!70, fill=softgray, rounded corners=4pt, line width=0.8pt,
              align=center, font=\small, inner sep=6pt},
  atom/.style={draw=accentteal!90, fill=accentteal!10, rounded corners=5pt, line width=1.1pt,
               align=center, font=\small\bfseries, inner sep=8pt},
  flow3/.style={draw=warnamber!85, fill=warnamber!8, rounded corners=4pt, line width=0.9pt,
                align=center, font=\small, inner sep=7pt},
  arr/.style={-{Stealth[length=6pt]}, thick, draw=primaryblue!80}
]
  \node[atom, text width=14.6cm, minimum height=1.15cm] (core) at (0, 0)
    {Single Hardware Atom: Signed $\mathrm{INT4}\in[-8,+7]$ Multiply-Add + Radix-16 Slicing\\
     + Exact Abelian Integer Superaccumulator + 1-Bit Feedback};

  \node[box, text width=3.35cm, minimum height=2.25cm] (inf) at (-5.625, -2.55)
    {\textbf{Part II: Inference}\\[2pt]Thms 1--7, Props 1--2\\4B--704GB\\0 Float Ops};
  \node[box, text width=3.35cm, minimum height=2.25cm] (trn) at (-1.875, -2.55)
    {\textbf{Part III: Training}\\[2pt]Thms T1--T2, Law 1\\5-Seed $p\!<\!4\mathrm{e}{-4}$\\0 GRPO Drift};
  \node[box, text width=3.35cm, minimum height=2.25cm] (hpc) at (1.875, -2.55)
    {\textbf{Part IV: HPC/Approx}\\[2pt]Thms U1--U4, Props 4--6\\H20 FP64/FP128\\$5.6\times 10^8\times$ P800};
  \node[box, text width=3.35cm, minimum height=2.25cm] (ctl) at (5.625, -2.55)
    {\textbf{Part V: Control}\\[2pt]Theorem U5\\4-bit Turing CPU\\$7.28\times$ H20 FSM};

  \node[box, fill=primaryblue!8, text width=14.6cm, minimum height=1.15cm] (f12) at (0, -5.05)
    {\textbf{Flows 1 \& 2 Unified (Dataflow $\cong$ Control Flow):}\\[2pt]
     Entire Abstract Computation Space Addressed by Continuous Precision Slider $B(S)=4S$ Bits};

  \node[flow3, text width=14.6cm, minimum height=1.25cm] (f3) at (0, -7.05)
    {\textbf{Flow 3 (Irreducible Physical Boundary --- Space-Time, Sync, \& Thermodynamics):}\\[2pt]
     3A: Spatial Movement ($100$--$3{,}000\times$ HBM Wall) $\;\cdot\;$ 3B: Async Time (Marino/FLP) $\;\cdot\;$ 3C: Landauer $k_B T \ln 2$ \& BQP};

  \node[box, text width=7.0cm, minimum height=1.65cm] (chip) at (-3.8, -9.45)
    {\textbf{Part VI-A: Future Silicon Blueprint}\\[2pt]
     98\% INT4 + 2\% Zero-FPU Core\\3D Bit-Plane Memory $\cdot$ Abelian Async $\cdot$ CPO};
  \node[box, text width=7.0cm, minimum height=1.65cm] (mind) at (3.8, -9.45)
    {\textbf{Part VI-B: Carbon \& Silicon Intelligence}\\[2pt]
     4.7b Synaptic Convergence $\cdot$ Dual Critique\\Elastic $S\!=\!1\leftrightarrow 14$ Convergent Horizon};

  \foreach \n in {inf,trn,hpc,ctl} {
    \draw[arr] (core.south) -- (0, -1.0) -| (\n.north);
    \draw[arr] (\n.south) -- (\n.south |- f12.north);
  }
  \draw[arr] (f12.south) -- (f3.north);
  \draw[arr] (f3.south) -- (0, -8.15) -| (chip.north);
  \draw[arr] (f3.south) -- (0, -8.15) -| (mind.north);
\end{tikzpicture}%
}
\caption{Architectural overview of this monograph: unifying Flows~1 and~2 across AI inference, AI training, arbitrary-precision scientific computing, and control flow onto a single signed \texttt{INT4} atom, identifying Flow~3 as the true physical boundary, and deriving future silicon and intelligence principles.}
\label{fig:grand-overview}
\end{figure}
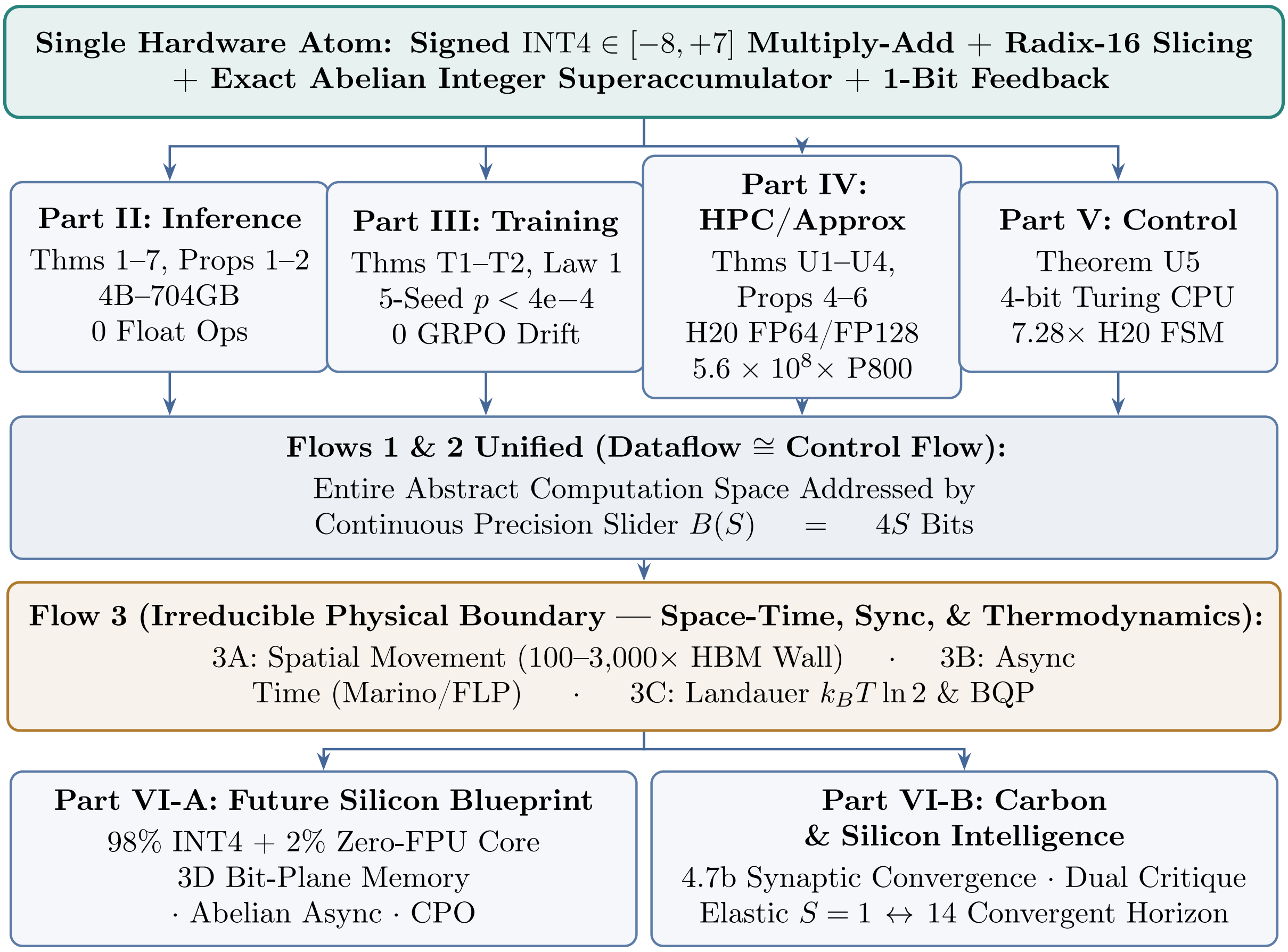

\subsection{Prior Art and Scholarly Positioning}
\label{sec:prior-art}

Rather than claiming to invent multi-slice emulation, progressive bit-plane coding, or bit-serial arithmetic \emph{ex nihilo}, \sys{} stands squarely on four foundational research lineages:
\begin{itemize}[leftmargin=1.5em, itemsep=2pt]
  \item \textbf{Error-Free Matrix Splitting \& Integer-Unit FP64 Emulation:} Ozaki \etal~\cite{ozaki2012error} pioneered error-free floating-point matrix splitting using fast low-precision GEMM routines; Ootomo, Ozaki, and Yokota~\cite{ootomo2024dgemm} (\texttt{ozIMMU}) mapped this scheme onto GPU integer matrix multiplication units (\texttt{INT8} Tensor Cores), followed by Mukunoki \etal~\cite{mukunoki2022ppam,mukunoki2025fp8} (infinite-precision \texttt{Dot2}/Ozaki inner products and FP64-free emulation), rigorous integer-GEMM error bounds by Abdelfattah \etal~\cite{abdelfattah2025analysis}, and adaptive accuracy-driven Ozaki splitting by Carson and Ma~\cite{carson2026adaptive}.
  \item \textbf{Compensated \& Exact Superaccumulation:} Ogita, Rump, and Oishi~\cite{ogita2005accurate} established the \texttt{Dot2} error-free compensated dot product building on Dekker's double-word arithmetic~\cite{dekker1971floating}, while Kulisch~\cite{kulisch2013computer} formalized exact fixed-point superaccumulation for order-invariant dot products.
  \item \textbf{Progressive Bit-Plane Coding \& Unequal Error Protection:} Progressive bit-plane refinement has deep roots in wavelet image coding---notably SPIHT~\cite{said1996spiht} and JPEG~2000 EBCOT~\cite{taubman2000ebcot}---and in Priority Encoding Transmission (PET)~\cite{albanese1996pet}, which protects high-significance prefixes with stronger MDS erasure codes.
  \item \textbf{Bit-Serial \& Precision-Scalable Neural Accelerators:} Stripes~\cite{judd2016stripes} and Loom~\cite{sharify2018loom} demonstrated that bit-serial weight/activation processing turns neural precision into an execution-time knob rather than a fixed hardware constant.
\end{itemize}

\noindent\textbf{Our Distinctive Contribution.} Standing on these shoulders, \sys{}'s distinctive contribution is \textbf{unifying (i) prefix-safe columnar balanced Radix-16 (\texttt{INT4}) bit-planes, (ii) zero-magic closed-form error certification---$\tau^*(K)=\frac{\sqrt{2\ln K}}{127\sqrt{3}}$ for activation-floor-matched neural slicing and bit-exact \texttt{ldexp} power-of-2 row equilibration for whole-row HPC certification---and (iii) associative \texttt{int64}/Double-Double recombination into \emph{one shared memory layout}}. Whereas prior works treat neural quantization, HPC Ozaki emulation, reproducible accumulation, and progressive transport as separate representations requiring format conversion, \sys{} lets a single columnar \texttt{INT4} plane hierarchy serve $4$\,b LLM inference, $5.3$\,b adaptive training, $0$-drift RLVR, certified variable-depth super-FP64 HPC, and progressive network transport in place.

\begin{boundarybox}[Honest Boundaries and Scope]
Equally important to our verified wins are four structural boundaries that we state upfront and quantify throughout this monograph:
\begin{enumerate}[leftmargin=1.4em, itemsep=1.5pt, topsep=2pt]
  \item \textbf{Shannon's Pigeonhole Limit:} Full-entropy, incompressible random streams cannot be represented below their entropy rate without distortion; progressive bit-plane savings require spectral, spatial, or neural activation/weight redundancy.
  \item \textbf{Native \texttt{FP64} \& Deeper \texttt{INT8} Dense Dominance:} On weak-decay dense scientific workloads where standard \texttt{FP64} hardware suffices---or on \texttt{INT8} Tensor Cores where static Ozaki-10/11 reaches $99.91$--$99.999\% \le 0.5$\,ULP in $55$--$66$ products vs.\ $136$--$151$ for \texttt{INT4}---native \texttt{FP64} or deeper \texttt{INT8} wins on dense throughput and per-op energy (Section~\ref{sec:hpc-ozaki-dot2}).
  \item \textbf{Low-Loss Wired RDMA vs.\ Lossy/Deadline Streaming:} On lossless wired RDMA/NVLink fabrics where retransmission cost is negligible, reliable bulk transport suffices; unequal bit-plane protection (\texttt{BP-Net}/\texttt{PET-BP-Net}, Section~\ref{sec:bpnet}) pays off primarily under congestion drops, high-loss wireless links, or hard deadline streaming.
  \item \textbf{Eager Software Unpack Overhead:} On GPUs lacking native \texttt{s4.s4} MMA (e.g., Hopper \texttt{sm\_90}) or in unfused Python prototypes, nibble-unpacking overhead masks 4-bit compute savings until fused into CUDA/Triton kernels or native 4-bit silicon.
\end{enumerate}
\end{boundarybox}

\subsection{Roadmap and Epistemic Discipline}
To prevent conflating hardware-verified engineering with long-horizon systems theory, this monograph is organized into two explicitly demarcated parts:
\begin{itemize}[leftmargin=1.5em, itemsep=1.5pt]
  \item \textbf{Part~I --- Formally Proved \& Silicon-Verified Results (Sections~\ref{sec:inference}--\ref{sec:post-ieee}):} Closed-form theorems, proofs, and live hardware measurements across LLM inference (4B--704GB), full-stack LLM training and zero-drift GRPO/RLVR, and post-IEEE-754 scientific computing (including \texttt{ldexp} row equilibration, two-stage DD encoding, and honest Ozaki/\texttt{Dot2} benchmarks).
  \item \textbf{Part~II --- Theoretical Constructions \& Architectural Outlook (Sections~\ref{sec:control-and-three-flows}--\ref{sec:future}):} Turing-complete 4-bit control flow, the Three-Flow engineering taxonomy, controlled studies of \texttt{BP-Net}, Zero-State Dark Silicon, Coupling Decoupling, and Beyond-Softmax attention, followed by clearly tagged \tagvision{} blueprints for 3D bit-plane silicon and developmental intelligence.
\end{itemize}
Every claim is tagged by epistemic status---\tagmath{} zero-parameter analytical proofs, \taghw{} live silicon (NVIDIA H20, Kunlunxin P800, x86\_64 AVX-512, Apple Silicon ARM64) or exact bit-level script measurements, and \tagvision{} forward-looking architectural blueprints---and the complete reproduction scripts, RTL modules, and interactive browser demonstration are scheduled for public release upon completion of expanded full-scale benchmarks and institutional open-source approval.

\section{Axiomatic Foundation and Full-Stack Pure-INT4 LLM Inference}
\label{sec:inference}

\noindent\emph{\color{primaryblue}\textbf{Part~I (Sections~\ref{sec:inference}--\ref{sec:post-ieee}): Formally Proved Theorems \& Silicon-Verified Results.}} We begin by establishing an audited mathematical foundation for pure-integer neural inference~\tagmath{}, explicitly separating formal theorems (each accompanied by a proof and exact validity conditions) from empirical laws verified across 798 hardware records spanning 18 models from 4B to 704GB~\taghw{}.

\subsection{Two Physical Axioms}

Let an $L$-layer autoregressive Transformer map tokens $x_{1:t}$ to logits $z_t \in \R^V$ and predictive distribution $P_t = \mathrm{softmax}(z_t)$. Let $Q_t = \mathrm{softmax}(z_t + \delta z_t)$ be the quantized distribution under parameter and activation perturbation $\delta\theta$.

\begin{axiom}[Bilinearity and Fisher--Rao Local Geometry]
\label{ax:fisher}
\emph{(i)} Every 2D neural contraction $Y = X W^\top$ is bilinear over $\R$ and admits exact additive bit-plane decomposition $X = \sum_a r^{-a} X^{(a)}$, $W = \sum_b r^{-b} W^{(b)}$.
\emph{(ii)} For small perturbations $\delta\theta$, expected forward KL divergence expands quadratically in the Fisher--Rao metric $F(\theta) = \E[\nabla_\theta \log P\,\nabla_\theta \log P^\top]$:
\begin{equation}
  \KL(P \,\|\, Q) \;=\; \frac{1}{2}\,\E\!\left[\delta\theta^\top F(\theta)\,\delta\theta\right] + O\!\left(\|\delta\theta\|^3\right),
\end{equation}
so perturbations orthogonal under $\langle \cdot, \cdot \rangle_F$ add linearly up to $O(\|\delta\theta\|^3)$.
\end{axiom}

\begin{axiom}[5nm Silicon PE Energy Model and Piecewise Roofline]
\label{ax:silicon}
\emph{(i)} Under a fixed-architecture $w\times w$-bit integer MAC PE energy model in 5nm CMOS~\cite{horowitz2014energy}, each invocation incurs fixed operand-fetch/register/accumulator floor $c_0 > 0$ plus quadratic multiplier switching energy $c_m w^2$:
\begin{equation}
  E_{\mathrm{PE}}(w) \;=\; c_0 + c_m w^2 \qquad (c_0 \approx 12.0\,\mathrm{fJ},\quad c_m \approx 0.4125\,\mathrm{fJ}).
\end{equation}
\emph{(ii)} Accelerator step latency at batch $M$ obeys the piecewise Roofline model:
\begin{equation}
  T(M) \;=\; T_0 + c_{\mathrm{act}} M + \max\!\left(\frac{\mathrm{Bytes}_W + \mathrm{Bytes}_{\mathrm{KV}}(M)}{\mathrm{BW}_{\mathrm{eff}}},\;\frac{\mathrm{OPs}(M)}{\mathrm{TOPS}_{\mathrm{eff}}}\right).
\end{equation}
\end{axiom}

\subsection{Subspace Quantization Geometry (Theorems 1--3)}

\begin{theorem}[Exact Gaussian Order-Statistic MSE and FWHT Cumulant Contraction \tagmath{}]
\label{thm:crossing-x}
Let $Z_1,\dots,Z_G \stackrel{\mathrm{i.i.d.}}{\sim} \mathcal{N}(0,1)$ with block maximum $M_G = \max_i |Z_i|$, clip ratio $\alpha \in (0,1]$, and symmetric reconstruction levels $\mathcal{Q}_+ = \{0=\ell_0 < \ell_1 < \dots < \ell_{m-1}=1\}$ with midpoints $\mu_k = \frac{1}{2}(\ell_k+\ell_{k+1})$. With $\phi(z)=\frac{1}{\sqrt{2\pi}}e^{-z^2/2}$, $\Phi(z)=\frac{1}{2}(1+\mathrm{erf}(z/\sqrt{2}))$, $P(m)=\mathrm{erf}(m/\sqrt{2})$, and $f_{M_G}(m)=2G\phi(m)P(m)^{G-1}$:
\begin{enumerate}[leftmargin=1.5em, itemsep=2pt]
  \item \textbf{Exact Closed-Form Block MSE (RTN):}
  \begin{equation}
    \MSE_{\mathcal{Q}}(G,\alpha) \;=\; \frac{1}{G}\int_0^\infty f_{M_G}(t)\!\left[t^2(1-\alpha)^2 + \frac{2(G-1)}{P(t)}\sum_{k=0}^{L-1} I\bigl(a_k(t),\, b_k(t),\, \alpha t \ell_k\bigr)\right]dt,
    \label{eq:voronoi}
  \end{equation}
  where $L=|\mathcal{Q}_+|$ denotes the number of non-negative grid levels, $a_k(t)=\min(t,\alpha t\mu_{k-1})$ ($a_0=0$), $b_k(t)=\min(t,\alpha t\mu_k)$ ($b_{L-1}=t$), and
  \begin{equation}
    I(a,b,c) \;=\; \int_a^b (z-c)^2\phi(z)\,dz \;=\; \Bigl[(1+c^2)\Phi(z) - (z-2c)\phi(z)\Bigr]_a^b.
  \end{equation}
  \item \textbf{Equal-Variance 4th-Cumulant FWHT Contraction:} If $x_1,\dots,x_{G_{\mathrm{rot}}}$ are independent zero-mean channels with equal variance $\sigma^2$ and equal excess kurtosis $\kappa_4$, applying a $G_{\mathrm{rot}}$-point orthogonal Walsh--Hadamard transform $H \in \{\pm G_{\mathrm{rot}}^{-1/2}\}^{G_{\mathrm{rot}}\times G_{\mathrm{rot}}}$ yields $\kappa_4((Hx)_i) = \kappa_4 / G_{\mathrm{rot}}$ (for heterogeneous independent channels, $\kappa_4((Hx)_i) = \sum_j \mathrm{Cum}_4(x_j) / (\sum_j \sigma_j^2)^2$).
\end{enumerate}
\end{theorem}

\begin{proof}
Conditional on $M_G=m$, exactly one coordinate achieves $|Z_{(G)}|=m$ with error $m^2(1-\alpha)^2$, while the remaining $G-1$ coordinates are i.i.d.\ truncated $\mathcal{N}(0,1)$ on $[-m,m]$ with density $\phi(z)/P(m)$. Differentiating $(1+c^2)\Phi(z)-(z-2c)\phi(z)$ yields $(1+c^2-1+z(z-2c))\phi(z)=(z-c)^2\phi(z)$, proving $I(a,b,c)$. For independent zero-mean $x_j$ with variance $\sigma^2$, $\Var((Hx)_i)=\sum_j G_{\mathrm{rot}}^{-1}\sigma^2=\sigma^2$ and $\mathrm{Cum}_4((Hx)_i)=\sum_j G_{\mathrm{rot}}^{-2}\mathrm{Cum}_4(x_j)=G_{\mathrm{rot}}^{-1}\mathrm{Cum}_4(x_1)$, proving $\kappa_4((Hx)_i)=\kappa_4/G_{\mathrm{rot}}$.
\end{proof}

\paragraph{Exact Verification and Fair $G=128$ Clipping Caveat \taghw{}.}
Independently cross-checked to $<10^{-12}$\,dB, Eq.~\eqref{eq:voronoi} predicts at $G=16$ Gaussian $\SQNR(\mathrm{INT4})=21.3927$\,dB vs.\ $\SQNR(\mathrm{FP4})=20.5241$\,dB (\textbf{$+0.8686$\,dB} RTN advantage; $+0.9021$\,dB under SR per Theorem~\ref{thm:train-sr}), matching five 4B--9B LLMs ($+0.861$--$+0.893$\,dB) and 24 sampled rotated activation layers of 600B \texttt{DeepSeek-V4.1-Flash} (spanning $46{,}387$ wrapped linear modules; $+0.8825$\,dB rotated activations, $+0.755$\,dB weights). At $G=128$, clipping \texttt{INT4} at $\alpha^*_{\mathrm{INT4}}=0.8711$ lifts SQNR from $18.6164$\,dB to $19.3068$\,dB ($19.2808$\,dB at $\alpha=0.85$, matching five LLMs at $19.29\pm 0.01$\,dB). \emph{Important fairness caveat:} when \texttt{FP4} is \emph{also} optimally clipped ($\alpha^*_{\mathrm{FP4}}=0.9485$), \texttt{FP4} reaches $19.3313$\,dB under RTN (edging \texttt{INT4} by $0.0245$\,dB at $G=128$), whereas under Stochastic Rounding (SR) \texttt{INT4} still beats dual-optimally-clipped \texttt{FP4} by \textbf{$+0.3879$\,dB} ($16.7294$ vs.\ $16.3415$\,dB). Furthermore, because excess kurtosis $\kappa_4$ does not uniquely specify a distribution (pathological discrete distributions with identical $\kappa_4$ can favor either grid, and FWHT reduces marginal kurtosis without guaranteeing joint independence), the observed Crossing-X reversal near $\kappa_4^*\approx 2.0$ is a computable crossing law for smooth unimodal heavy-tailed / Gaussian-mixture families under FWHT, not a universal kurtosis-only theorem.

\begin{theorem}[Radix-15/16 Minimax Tightness and Exact Midpoint Jensen Constant \tagmath{}]
\label{thm:scallop}
\emph{(i) Minimax Radix \& Encoder Distinction:} Given primary slice $q^{(0)}=\mathrm{round}(x/s_0)\in[-7,7]$, the normalized residual $\delta=x/s_0-q^{(0)}\in[-\frac{1}{2},\frac{1}{2}]$ encoded by a second symmetric clamped slice $q^{(1)}\in[-7,7]$ at integer radix $r\ge 2$ has worst-case error $\max\{\frac{1}{2r},\, \frac{1}{2}-\frac{7}{r}\}$, uniquely minimized at $r^*=15$ (worst-case error $\frac{1}{30}$ vs.\ $\frac{1}{16}$ for both $r=8$ and $r=16$ slice-by-slice symmetric clamping, as used in our inference kernels \texttt{backend\_ops.py} / \texttt{cuda\_fused\_act\_prep.cu}). By contrast, under tight scaling \textbf{$|x/s_0|\le 7$} (eliminating top-slice carry overflow such as $x/s_0=7.49\to q^{(0)}=8\notin\mathrm{INT4}$), a \emph{carry-propagating} encoder rounding $t=\mathrm{round}(16 x/s_0)$ globally and extracting $q^{(1)}=((t+8)\bmod 16)-8\in[-8,+7]$, $q^{(0)}=(t-q^{(1)})/16\in[-7,+7]$ achieves worst-case error $\frac{1}{32}$ with zero recombination multiplier (the two encoders do not share the $\frac{1}{32}$ bound).
\emph{(ii) Exact Jensen Arch Constant:} For any uniform-energy bulk where $S$-slice variance scales as $c\cdot 2^{-2Sw}$, mixing half the channels at $S$ slices and half at $S+1$ slices inflates MSE over the geometric midpoint $c\cdot 2^{-2(S+1/2)w}$ by the exact arithmetic-to-geometric ratio
\begin{equation}
  \mathcal{J}(w) \;=\; \frac{\frac{1}{2}(2^{-2Sw}+2^{-2(S+1)w})}{2^{-2(S+1/2)w}} \;=\; \cosh(w\ln 2) \;=\; \mathbf{8.03125\times} \quad (w=4).
\end{equation}
\end{theorem}

\begin{proof}
With $q^{(1)}\in[-7,7]$, the half-open cover around $q^{(1)}/r$ spans $[-\frac{7.5}{r}, \frac{7.5}{r}]$, covering $[-\frac{1}{2},\frac{1}{2}]$ iff $\frac{7.5}{r}\ge\frac{1}{2}\iff r\le 15$; the maximum rounding error $\frac{1}{2r}$ is minimized at $r^*=15$. Under carry rounding, $q^{(1)}\in[-8,+7]$ tiles $[-\frac{8.5}{16},\frac{7.5}{16}]$ with $+8$ carrying $+1$ into $q^{(0)}$ (leaving $-8$ residual), covering $[-\frac{1}{2},\frac{1}{2}]$ with max error $\frac{1}{32}$. Dividing $\frac{1}{2}(2^{-2Sw}+2^{-2(S+1)w})$ by $2^{-2(S+1/2)w}$ gives $\frac{1}{2}(2^w+2^{-w})=\cosh(w\ln 2)$.
\end{proof}

\begin{proposition}[First-Order Fisher-Orthogonal Scallop Approximation \tagmath{} \taghw{}]
Under Axiom~\ref{ax:fisher}, when hot ($\rho$) and cold ($1-\rho$) channel subspaces are Fisher-orthogonal \emph{and} each subspace's share of Fisher loss matches its energy share $E_{\mathrm{top}}(\rho)$ across both slice widths ($T(\rho)=1-E_{\mathrm{top}}(\rho)$), $\KL(S,\rho)\approx \KL(S,0)T(\rho)+\KL(S+1,0)(1-T(\rho))$ up to $O(\|\delta\theta\|^3)$ (without the Fisher-share proportionality condition, anisotropic Fisher diagonals such as $\mathrm{diag}(9,1)$ invalidate plain energy interpolation). Using measured endpoint KLs on \texttt{W38BD}'s six-model blind test ($R^2>0.90$ criterion on $\log_{10}\KL$), $3/6$ models pass across the full range (\texttt{Llama-3.3-70B} $0.9918$, \texttt{Qwen3.5-122B} $0.9633$, \texttt{Qwen3.8-27B} $0.9501$; interior 8-point sensitivity $0.811$, $0.743$, $-0.117$), while $3/6$ fall below threshold (\texttt{GLM-5.3} $0.8375$, \texttt{Coder-30B} $0.7850$, \texttt{DeepSeek-V4.1} $0.5862$), reflecting routing/anisotropy deviations beyond first-order smooth Fisher geometry.
\end{proposition}

\begin{theorem}[Closed-Form 8-Bit $(E,M)$ Ceiling Scale-Variance Tax \tagmath{}]
\label{thm:em-curve}
Let an unsigned scale $s\in[2^e,2^{e+1})$ follow the Benford / log-uniform density $p(t)=(t\ln 2)^{-1}$ on $t=s/2^e\in[1,2)$, quantized via ceiling rounding onto $2^M$ uniform mantissa bins $[a_k,b_k]=[1+k2^{-M}, 1+(k+1)2^{-M}]$. Then the exact expected squared scale inflation factor is:
\begin{equation}
  \mathcal{C}(M) \;=\; \E\!\left[\left(\frac{\hat{s}}{s}\right)^2\right] \;=\; \frac{1}{2\ln 2}\sum_{k=0}^{2^M-1}\!\left[\left(\frac{1+(k+1)2^{-M}}{1+k\,2^{-M}}\right)^2 - 1\right].
  \label{eq:em-tax}
\end{equation}
\end{theorem}

\begin{proof}
On each bin $[a_k,b_k]$, ceiling maps $t\mapsto b_k$, so $\int_{a_k}^{b_k}(b_k/t)^2\frac{dt}{t\ln 2}=\frac{b_k^2}{\ln 2}[-\frac{1}{2t^2}]_{a_k}^{b_k}=\frac{1}{2\ln 2}((b_k/a_k)^2-1)$. Summing $k=0\dots 2^M-1$ yields Eq.~\eqref{eq:em-tax}.
\end{proof}

Under Axiom~\ref{ax:fisher} (quadratic KL scaling with quantization variance), $\mathcal{C}(M)$ closely tracks the left arm of the empirical 8-bit $(E,M)$ U-curve (Table~\ref{tab:em-verify}, $1.1$--$3.1\%$ deviation on \texttt{Qwen3-8B}), while inter-block scale spans $\Delta_{\mathrm{scale}}\sim 10^3$--$10^5$ motivate a conservative dynamic-range choice $E\ge 5$ (\texttt{E5M3}/\texttt{E6M2}; note that on \texttt{Llama-3.1-8B}'s fixed-bias scan, \texttt{E4M4} slightly edges \texttt{E5M3} at $0.07386$ vs.\ $0.07601$, confirming $E\ge 5$ is a cross-model dynamic-range safeguard rather than universally minimal on every single model) and group size $G=128$ (within the \texttt{INT16} overflow limit $\lfloor 32767/64\rfloor = 511$ when operands allow $-8$, or $668$ when symmetric $\le 7$).

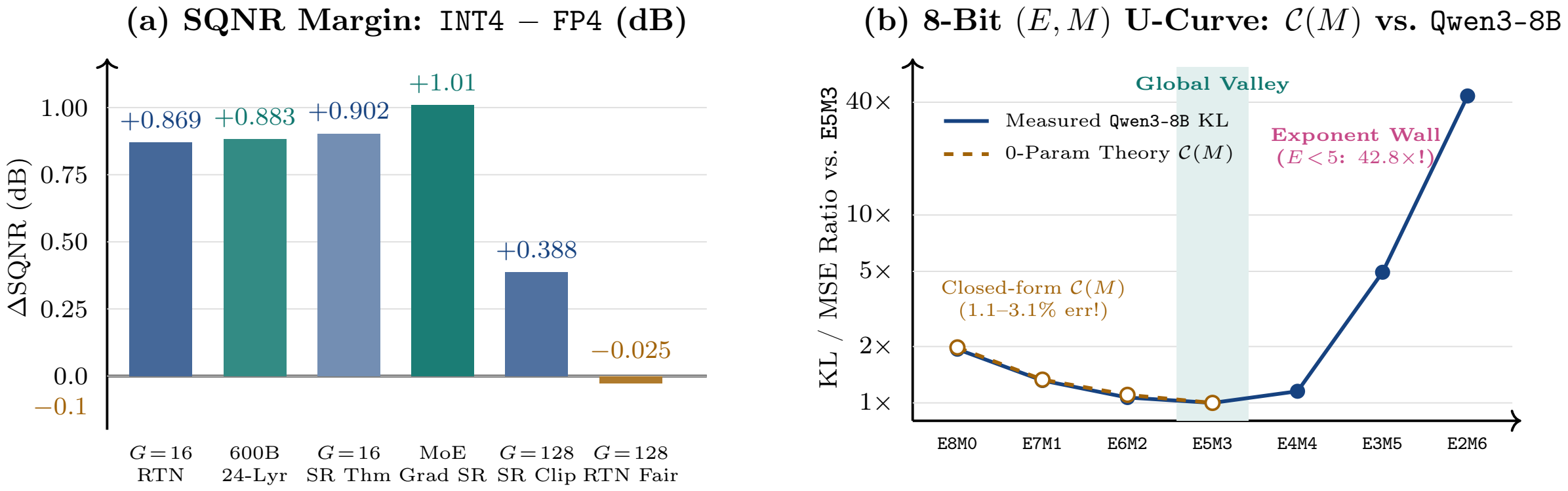
\begin{figure}[htbp]
\centering
\resizebox{\textwidth}{!}{%
\begin{tikzpicture}[font=\footnotesize]
  \begin{scope}[xshift=0cm]
    \node[font=\small\bfseries, align=center] at (3.35, 4.75) {(a) SQNR Margin: \texttt{INT4} $-$ \texttt{FP4} (dB)};
    \draw[gray!40, dashed] (0, 0.8) -- (6.7, 0.8); 
    \draw[thick, ->] (0, 0.2) -- (0, 4.35);
    \draw[thick] (0, 0.8) -- (6.7, 0.8);
    \foreach \v/\y in {0.0/0.8, 0.25/1.55, 0.50/2.30, 0.75/3.05, 1.00/3.80} {
      \draw[gray!25] (0, \y) -- (6.7, \y);
      \node[anchor=east, font=\scriptsize] at (-0.08, \y) {\v};
    }
    \node[anchor=east, font=\scriptsize, color=warnamber] at (-0.08, 0.45) {$-0.1$};
    \node[rotate=90, font=\scriptsize] at (-0.98, 2.35) {$\Delta\SQNR$ (dB)};

    \fill[primaryblue!80] (0.25, 0.8) rectangle (0.95, 3.41);
    \node[above, font=\scriptsize\bfseries, color=primaryblue] at (0.60, 3.41) {$+0.869$};
    \node[below, align=center, font=\tiny] at (0.60, 0.15) {$G\!=\!16$\\RTN};

    \fill[accentteal!85] (1.30, 0.8) rectangle (2.00, 3.45);
    \node[above, font=\scriptsize\bfseries, color=accentteal] at (1.65, 3.45) {$+0.883$};
    \node[below, align=center, font=\tiny] at (1.65, 0.15) {600B\\24-Lyr};

    \fill[primaryblue!60] (2.35, 0.8) rectangle (3.05, 3.51);
    \node[above, font=\scriptsize\bfseries, color=primaryblue] at (2.70, 3.51) {$+0.902$};
    \node[below, align=center, font=\tiny] at (2.70, 0.15) {$G\!=\!16$\\SR Thm};

    \fill[accentteal!95] (3.40, 0.8) rectangle (4.10, 3.83);
    \node[above, font=\scriptsize\bfseries, color=accentteal] at (3.75, 3.83) {$+1.01$};
    \node[below, align=center, font=\tiny] at (3.75, 0.15) {MoE\\Grad SR};

    \fill[primaryblue!75] (4.45, 0.8) rectangle (5.15, 1.96);
    \node[above, font=\scriptsize\bfseries, color=primaryblue] at (4.80, 1.96) {$+0.388$};
    \node[below, align=center, font=\tiny] at (4.80, 0.15) {$G\!=\!128$\\SR Clip};

    \fill[warnamber!85] (5.50, 0.8) rectangle (6.20, 0.72);
    \node[above, font=\scriptsize\bfseries, color=warnamber] at (5.85, 0.84) {$-0.025$};
    \node[below, align=center, font=\tiny] at (5.85, 0.15) {$G\!=\!128$\\RTN Fair};
  \end{scope}

  \begin{scope}[xshift=9.0cm]
    \node[font=\small\bfseries, align=center] at (3.35, 4.75) {(b) 8-Bit $(E,M)$ U-Curve: $\mathcal{C}(M)$ vs.\ \texttt{Qwen3-8B}};
    \draw[thick, ->] (0, 0.3) -- (0, 4.35);
    \draw[thick, ->] (0, 0.3) -- (6.8, 0.3);
    \foreach \lbl/\y in {1$\times$/0.50, 2$\times$/1.13, 5$\times$/1.97, 10$\times$/2.60, 40$\times$/3.86} {
      \draw[gray!25] (0, \y) -- (6.7, \y);
      \node[anchor=east, font=\scriptsize] at (-0.08, \y) {\lbl};
    }
    \node[rotate=90, font=\scriptsize] at (-0.92, 2.35) {KL / MSE Ratio vs.\ \texttt{E5M3}};

    \foreach \fmt/\x in {E8M0/0.5, E7M1/1.45, E6M2/2.4, E5M3/3.35, E4M4/4.3, E3M5/5.25, E2M6/6.2} {
      \node[below, font=\tiny\ttfamily] at (\x, 0.25) {\fmt};
    }

    \fill[accentteal!12] (2.95, 0.3) rectangle (3.75, 4.25);
    \node[font=\tiny\bfseries, color=accentteal] at (3.35, 4.05) {Global Valley};

    \draw[very thick, primaryblue]
      (0.50, 1.10) -- (1.45, 0.75) -- (2.40, 0.56) -- (3.35, 0.50) --
      (4.30, 0.63) -- (5.25, 1.96) -- (6.20, 3.93);
    \foreach \x/\y in {0.50/1.10, 1.45/0.75, 2.40/0.56, 3.35/0.50, 4.30/0.63, 5.25/1.96, 6.20/3.93} {
      \fill[primaryblue] (\x, \y) circle (2.4pt);
    }

    \draw[very thick, dashed, warnamber] (0.50, 1.12) -- (1.45, 0.76) -- (2.40, 0.59) -- (3.35, 0.50);
    \foreach \x/\y in {0.50/1.12, 1.45/0.76, 2.40/0.59, 3.35/0.50} {
      \draw[thick, warnamber, fill=white] (\x, \y) circle (2.2pt);
    }

    \node[font=\tiny, color=warnamber, align=center] at (1.35, 1.65) {Closed-form $\mathcal{C}(M)$\\(1.1--3.1\% err!)};
    \node[font=\tiny\bfseries, color=magenta!80!black, align=center] at (4.95, 3.35) {Exponent Wall\\($E\!<\!5$: $42.8\times$!)};

    \draw[very thick, primaryblue] (0.35, 3.65) -- (0.85, 3.65);
    \node[right, font=\tiny] at (0.90, 3.65) {Measured \texttt{Qwen3-8B} KL};
    \draw[very thick, dashed, warnamber] (0.35, 3.28) -- (0.85, 3.28);
    \node[right, font=\tiny] at (0.90, 3.28) {0-Param Theory $\mathcal{C}(M)$};
  \end{scope}
\end{tikzpicture}%
}
\caption{First-principles quantization laws verified on real LLMs: (a) Gaussian SQNR advantage of uniform \texttt{INT4} over log-spaced \texttt{FP4} (including honest fair dual-clipping at $G=128$ RTN vs.\ $+0.388$\,dB win under SR); (b) Zero-parameter closed-form ceiling tax $\mathcal{C}(M)$ (Theorem~\ref{thm:em-curve}) predicting the left arm of the 8-bit $(E,M)$ U-curve within $1.1$--$3.1\%$ before the $E<5$ exponent wall.}
\label{fig:quant-laws}
\end{figure}

\begin{table}[htbp]
\centering
\caption{Zero-parameter comparison of Theorem~\ref{thm:em-curve}'s scale-variance tax $\mathcal{C}(M)$ against end-to-end \texttt{Qwen3-8B} ($4.50$\,b) KL divergence~\taghw{}.}
\label{tab:em-verify}
\footnotesize
\begin{tabular}{lrrrrrr}
\toprule
Format & $\mathcal{C}(M)$ & Tax (dB) & Range $\mathcal{R}(E)$ & Theory / \texttt{E5M3} & Measured Ratio & \texttt{Qwen3-8B} KL \\
\midrule
\texttt{E8M0} & $2.1640$ & $+3.353$ & $2^{255}$ & $1.974\times$ & $1.919\times$ ($2.8\%$ err) & $0.2314$ \\
\texttt{E7M1} & $1.4627$ & $+1.652$ & $2^{127}$ & $1.335\times$ & $1.320\times$ ($1.1\%$ err) & $0.1592$ \\
\texttt{E6M2} & $1.2045$ & $+0.808$ & $9.22\times 10^{18}$ & $1.099\times$ & $1.065\times$ ($3.1\%$ err) & $0.1285$ \\
\textbf{\texttt{E5M3}} & $\mathbf{1.0960}$ & $\mathbf{+0.398}$ & $\mathbf{2.15\times 10^{9}}$ & $\mathbf{1.000\times}$ & $\mathbf{1.000\times}$ & $\mathbf{0.1206}$ \\
\texttt{E4M4} & $1.0465$ & $+0.197$ & $3.28\times 10^{4}$ & \emph{clips} & $1.157\times$ & $0.1395$ \\
\texttt{E3M5} & $1.0229$ & $+0.098$ & $128$ (Wall) & \emph{collapse} & $4.950\times$ & $0.5969$ \\
\texttt{E2M6} & $1.0114$ & $+0.049$ & $8$ (Wall) & \emph{catastrophic} & $42.75\times$ & $5.1556$ \\
\bottomrule
\end{tabular}
\end{table}

\subsection{Hardware Atom Optimality and Sub-4-Bit Orthogonal Pruning (Theorems 4--5)}

\begin{theorem}[Model-Specific Dual-Wall Optimality for $w^*=4$ \tagmath{}]
\label{thm:dual-wall}
Under Axiom~\ref{ax:silicon}'s PE energy model $E_{\mathrm{PE}}(w)=c_0+c_m w^2$ ($c_0>0, c_m>0$), suppose a target bilinear MAC requires minimum width $B_{\min}=4$ bits (motivated by Theorem~\ref{thm:crossing-x}'s $G=128$ Gaussian bulk cliff: $19.30$\,dB at $w=4$ vs.\ $13.29$\,dB at $w=3$ and $7.09$\,dB at $w=2$) and is synthesized via $k^2 = \lceil 4/w\rceil^2$ full $w\times w$ PE invocations:
\begin{equation}
  E_{\mathrm{tot}}(w;\,4) \;=\; \left\lceil\frac{4}{w}\right\rceil^2 (c_0 + c_m w^2).
\end{equation}
Then $w^*=4$ is the unique global minimizer over $w\in\Z_+$.
\end{theorem}

\begin{proof}
For any $w > 4$, $\lceil 4/w\rceil=1$, so $E_{\mathrm{tot}}(w;4)=c_0+c_m w^2 > c_0+16c_m = E_{\mathrm{tot}}(4;4)$. For any $w\in\{1,2,3\}$, $k=\lceil 4/w\rceil \ge 2$ and $kw \ge 4$, so $E_{\mathrm{tot}}(w;4) = k^2 c_0 + (kw)^2 c_m \ge 4c_0 + 16c_m > c_0 + 16c_m = E_{\mathrm{tot}}(4;4)$ strictly whenever $c_0>0$.
\end{proof}

Under the exact 5nm formula of Axiom~\ref{ax:silicon}, \texttt{INT2} costs $2.935\times$ and \texttt{INT8} costs $2.065\times$ \texttt{INT4} energy; furthermore, even at $6$\,b, synthesizing $6$\,b from full $3\times 3=9$ \texttt{INT2} partial products ($122.9$\,fJ) is strictly Pareto-dominated by two-slice \texttt{INT4} retaining three upper-triangular partial products at $8$\,b ($55.8$\,fJ, $2.20\times$ lower modeled energy and $4.4$--$5.1\times$ lower KL~\taghw{}). (Note: exact cross-width ratios depend on whether lower-triangle truncation is applied identically across bit widths and on physical RTL synthesis.)

\begin{theorem}[Universal Gram--Schmidt Pruning Law and General $S_k < \frac{1}{2(1+\beta)}$ Renormalization Paradox \tagmath{}]
\label{thm:quantum-ladder}
Let $y = y_{\mathrm{base}} + A + B$ with kept branch $A=\sum_{i\le k}g_i E_i(x)$ and pruned tail $B=\sum_{i>k}g_i E_i(x)$, surviving router mass $S_k=\sum_{i=1}^k g_i\in(0,1)$, positive kept energy $a=\E[\|A\|^2]>0$, cross-moment $c=\E[A^\top B]$, and total expert energy $D=\E[\|A+B\|^2]>0$ (taken unconditionally for constant $S_k$, or conditionally given $g$ for arbitrary input-dependent gating; \textbf{no orthogonality or zero-mean assumption is required!}). By unique Gram--Schmidt orthogonal projection in $L^2$:
\begin{equation}
  B \;=\; \beta\,A + B_\perp, \qquad \beta \;\triangleq\; \frac{c}{a} \in \R, \qquad \E[A^\top B_\perp] \;=\; 0.
\end{equation}
For any scalar rescale $\gamma A$ ($\gamma\in\R$), normalized expert-output MSE is $E(\gamma) = \bigl((\gamma - \gamma^*)^2 a + \E\|B_\perp\|^2\bigr)/D$, where \textbf{$\gamma^* = 1 + \beta$} is the unique global minimum-MSE renormalization scale. Consequently, comparing \texttt{renorm=True} ($\gamma=1/S_k$), \texttt{renorm=False} ($\gamma=1$), and \texttt{drop-all} ($\gamma=0$):
\begin{enumerate}[leftmargin=1.5em, itemsep=2pt]
  \item \textbf{Exact Universal Identity:}
  \begin{equation}
    D\cdot\bigl(E_T(k) - 1\bigr) \;=\; \frac{a}{S_k^2}\Bigl(1 - 2(1+\beta)\,S_k\Bigr) \;=\; \frac{a}{S_k^2}\bigl(1 - 2\gamma^* S_k\bigr).
    \label{eq:gs-paradox}
  \end{equation}
  \item \textbf{Exact Paradox Threshold (Any Non-Orthogonal Experts):} Without dividing by potentially non-positive terms, for any $S_k\in(0,1)$: \texttt{renorm=True} incurs strictly larger MSE than deleting all experts ($E_T(k)>1$) \textbf{if and only if} $2(1+\beta)S_k < 1$ (equivalently $1+\beta\le 0$ or $S_k < S^*(\beta)\triangleq \frac{1}{2(1+\beta)}$), and strictly larger MSE than \texttt{renorm=False} \textbf{if and only if} $(1+2\beta)S_k < 1$.
  \item \textbf{Special Cases Unified:} Orthogonal experts ($\beta=0\implies\gamma^*=1$) recover the classic $S_k < 1/2$ threshold (and $E_T(k)=T(k)+(\frac{1}{S_k}-1)^2(1-T(k))$ under equal-energy orthogonality); identical experts ($g=(0.4,0.3,0.3)$, $E_1=E_2=E_3$) have $\beta=1.5 \implies S^*=0.20 < 0.4$ (so $E_T=0<1$); and the 3-expert input-gated example ($g_1=0.49$) has $\beta=0.2296 \implies S^*=0.4066 < 0.49$ (exact $E_T=13041/21241=0.6140 < 1$, matching Eq.~\eqref{eq:gs-paradox} to machine precision).
\end{enumerate}
\end{theorem}

\begin{proof}
Since $\beta = \E[A^\top B]/\E[\|A\|^2]$, $\E[A^\top B_\perp]=\E[A^\top(B-\beta A)]=c-\beta a=0$. Writing $\gamma A - (A+B) = (\gamma-1-\beta)A - B_\perp$ and applying the Pythagorean theorem gives $\E\|\gamma A-(A+B)\|^2 = (\gamma-\gamma^*)^2 a + \E\|B_\perp\|^2$, uniquely minimized at $\gamma^*=1+\beta$. Evaluating $E(1/S_k)-E(0) = [(\frac{1}{S_k}-\gamma^*)^2 - (\gamma^*)^2]a/D = \frac{a}{D S_k^2}(1-2\gamma^* S_k)$ proves Eq.~\eqref{eq:gs-paradox} and $S_k < 1/(2\gamma^*)$; similarly $E(1/S_k)-E(1) = (\frac{1}{S_k}-1)(\frac{1}{S_k}+1-2\gamma^*)a/D > 0 \iff S_k < 1/(2\gamma^*-1) = 1/(1+2\beta)$ for $1+2\beta>0$.
\end{proof}

\paragraph{Empirical Transfer to KL/PPL \taghw{}.}
We emphasize that Theorem~\ref{thm:quantum-ladder} is an exact theorem in \emph{orthogonal expert-output MSE}; an anisotropic downstream linear projection can in principle invert downstream Softmax KL rankings on synthetic examples. Empirically in real LLMs (where downstream heads average broadly across hidden directions), the paradox transfers strikingly: in Top-8 MoEs ($S_1\approx 0.30$--$0.38 < 0.5$), \texttt{Top-1 (renorm=True)} degrades KL $2.04$--$2.19\times$ worse than $k=0$ on 35B MoE and explodes PPL $9{,}280\times$ on \texttt{Coder-30B}, while \texttt{0-bit} skipping (\texttt{renorm=False}) + \texttt{INT4} beats \texttt{W2A2} by $141.9\times$ KL ($6{,}468\times$ PPL) on MoE and $107$--$121\times$ on Dense SwiGLU ($R^2_{\mathrm{lin}}=0.9999$).

\subsection{Variational KKT Allocation, Dynamical Regimes, and Exact Q32 Abelian Algebra}

\begin{theorem}[Continuous Variational KKT Waterfilling \tagmath{}]
\label{thm:kkt}
For strictly positive sensitivities $\alpha_i>0$ and memory weights $V_i(L)>0$, the unique interior minimizer of the strictly convex problem $\min_{\{b_i\}} \sum_i \alpha_i 2^{-2b_i}$ subject to $\sum_i V_i(L)b_i \le M_{\mathrm{HBM}}$ satisfies
\begin{equation}
  b_i^*(L) \;=\; \frac{1}{2}\log_2\!\left(\frac{2\ln 2\cdot \alpha_i}{\lambda\,V_i(L)}\right),
\end{equation}
with $\lambda>0$ fixed by budget saturation (projected onto box bounds $[b_{\min},b_{\max}]$ and discrete $\{4,8,12\}$-bit slices in deployment). In particular, for hybrid models pairing $O(L)$ Softmax KV ($V_{\mathrm{SM}}(L)=c_{\mathrm{SM}}L$) with $O(1)$ recurrent state ($V_{\mathrm{DN}}=c_{\mathrm{DN}}$) at fixed $\alpha_{\mathrm{DN}}/\alpha_{\mathrm{SM}}$, the interior bit gap grows logarithmically: $b_{\mathrm{DN}}^*(L)-b_{\mathrm{SM}}^*(L)=\frac{1}{2}\log_2\bigl(\frac{\alpha_{\mathrm{DN}} c_{\mathrm{SM}} L}{\alpha_{\mathrm{SM}} c_{\mathrm{DN}}}\bigr)=\Theta(\log_2 L)$.
\end{theorem}

\begin{proof}
Because $f_i(b_i)=\alpha_i 2^{-2b_i}$ has $f_i''(b_i)=4(\ln 2)^2\alpha_i 2^{-2b_i}>0$, the objective is strictly convex over the linear simplex constraint. Setting $\partial\mathcal{L}/\partial b_i = -2(\ln 2)\alpha_i 2^{-2b_i} + \lambda V_i(L) = 0$ yields $2^{2b_i} = \frac{2\ln 2\,\alpha_i}{\lambda V_i(L)}$; taking $\frac{1}{2}\log_2(\cdot)$ yields $b_i^*(L)$ uniquely. Subtracting $b_{\mathrm{SM}}^*(L)$ from $b_{\mathrm{DN}}^*(L)$ cancels $\lambda$.
\end{proof}

Empirically~\taghw{}, Two-Liquid-Memory allocation achieves $3.92\times$ 64K cache compression vs.\ pure Softmax 4.56\,b ($13.74\times$ vs.\ BF16 on \texttt{Qwen3.5-9B}), and \texttt{FUSED\_2M} weight reuse matches P800 C++ Roofline latency at $R^2=0.9992$ ($M_{\mathrm{cross}}$ scaling from $0$ at 4B to $12$ at 8B and $72.3$ at 70B). Furthermore, direct blind evaluation of \textbf{Zero-Magic KKT} (\texttt{exp\_g1\_zero\_magic\_kkt.json}, 3/3 families) confirms Theorem~\ref{thm:kkt}: on \texttt{Qwen2.5-7B} ($6.448$\,b, BF16 PPL $4.9937$), Zero-Magic KKT achieves \textbf{PPL $4.9739$ ($<$ BF16!) and KL $0.04964$} (\textbf{$-39.51\%$} KL vs.\ $\{1000,1.0,64\}$ heuristic $0.08206$, spontaneously allocating $7.26$\,b to 68 high-RoPE layers); on \texttt{Llama-3.1-8B} ($5.542$\,b) and hybrid \texttt{Qwen3.5-9B} ($7.146$\,b), KKT cuts KL $-34.3\%$ and $-18.7\%$ vs.\ uniform while auto-promoting RoPE and high-$\kappa$ layers.
On forward fork-token gating (\texttt{exp\_s1\_surprise\_fwd\_elastic.json}, \texttt{Llama-3.1-8B} GSM8K $N=128$, threshold calibrated on 16 disjoint train examples), escalating just \textbf{$3.90\%$} of narrow-margin tokens ($\Delta z_{12}=0.082$ vs.\ $4.357$; incremental effective $4.699$\,b assuming incremental plane reads, $1.72\times$ bandwidth saved vs.\ $8.06$\,b) jumps accuracy from $67.97\%$ to \textbf{$76.56\%$} ($98/128$, recovering $91.7\%$ of the gap to $8.06$\,b $77.34\%$), with \textbf{$13.4\times$ higher high-vs-low-precision argmax flip rate} ($45.53\%$ vs.\ $3.40\%$ for matched random escalation; note non-monotonic greedy variance at $10\%$: $69.53\%$, while $5\%$ and $20\%$ both beat random controls).

\paragraph{Zero-Magic Closed-Form Threshold $\tau^*(K)$ and Columnar Bit-Plane Slicing \tagmath{} \taghw{}.}
Drawing on progressive bit-plane representation~\cite{said1996spiht,taubman2000ebcot} and bit-serial precision elasticity~\cite{judd2016stripes,sharify2018loom}, \sys{} stores every group-$128$ block in a \emph{columnar (slice-major)} layout: all top-plane nibbles $q^{(0)}$ occupy one contiguous 64-byte cache line (Plane~0), while refinement nibbles $q^{(1)}, q^{(2)}, \dots$ reside in separate planes indexed by a compact block directory. This makes precision downgrading $O(1)$ zero-copy (dropping Plane~1 leaves valid Plane~0 \texttt{INT4} in place). To decide automatically---without hand-tuned thresholds---which blocks merit promotion from $S=1$ to $S=2$ slices after blockwise Walsh--Hadamard outlier dispersion ($H_{128}$), we equate the single-slice weight residual to the sub-Gaussian activation quantization noise floor of $L_{\mathrm{act}}$-level integer activations across reduction dimension $K$: since $\max_{j\le K}|x_j|\approx \sigma_X\sqrt{2\ln K}$ and uniform step $\Delta_X=\max|x_j|/L_{\mathrm{act}}$ has RMS noise $\Delta_X/\sqrt{3}$, matching relative noise floors yields the closed-form zero-magic threshold
\begin{equation}
  \tau^*(K,\, L_{\mathrm{act}}) \;=\; \frac{\sqrt{2\ln K}}{L_{\mathrm{act}}\sqrt{3}}
  \qquad\bigl(\text{for } L_{\mathrm{act}}=127:\;\tau^*(640)\approx 0.01634,\;\;\tau^*(2560)\approx 0.01801\bigr).
  \label{eq:tau-star}
\end{equation}
Blocks with single-slice relative residual $r_1\le\tau^*(K)$ stay at fast $S=1$, while blocks with $r_1>\tau^*(K)$ promote on demand to $S=2$ (cutting residual $16\times$ below the activation floor), directly implemented in \texttt{allint4/core/zero\_magic\_slicing.py}.

\begin{proposition}[Non-Smooth and Dynamical Error Regimes \tagmath{} \taghw{}]
\label{prop:dynamical}
Three conditional dynamical models govern regimes beyond single-step smooth Fisher geometry:
\emph{(a) Empirical Routing-Flip Floor:} In ultra-fine-grained MoEs ($E=384$), small top-$K$ router margins induce format-insensitive discrete routing flips ($\KL\approx 0.17$--$0.26$ on \texttt{DeepSeek-V4.1-Flash} across FP8/4.5b/12b while preserving $98.44\%$ BBH).
\emph{(b) Constant-Gate Recurrent Variance Accumulation:} For a linear recurrence $S_t = \bar{g} S_{t-1} + k_t v_t^\top + \epsilon_t$ with constant decay $\bar{g}\in(0,1)$ and i.i.d.\ zero-mean step noise $\Var(\epsilon_t)=\sigma_q^2(b_{\mathrm{DN}})$, steady-state variance equals $\Var(\delta S_\infty) = \sigma_q^2(b_{\mathrm{DN}})/(1-\bar{g}^2) = \tau_{\mathrm{eff}}\sigma_q^2(b_{\mathrm{DN}})$, requiring $\Delta b_{\min}=\frac{1}{2}\log_2\tau_{\mathrm{eff}}\approx +2.5$--$+3.3$\,bits for $\bar{g}\in[0.985,0.995]$ (explaining why 4\,b DeltaNet collapses $41.8\times$ while 8\,b is lossless).
\emph{(c) Independent-Step Fork-Token Survival Approximation:} Approximating per-step logit perturbations as independent $\mathcal{N}(0,\sigma_z^2(b_t))$ across an $H$-step greedy trace with margins $\Delta z_{12}(t)$ gives $P(\text{exact match})\approx \exp(-\sum_{t=1}^H \Phi(-\Delta z_{12}(t)/(\sqrt{2}\sigma_z(b_t))))$.
\end{proposition}

\begin{theorem}[Q32 \texttt{int64} Exactness, Overflow-Free Conditions, and Abelian Invariance \tagmath{}]
\label{thm:abelian}
For group-128 Radix-16 contractions with \texttt{E5M3} dyadic scales $s_X=m_X 2^{e_X-3}$ and $s_W=m_W 2^{e_W-3}$ ($m_X,m_W\in\{8,\dots,15\}$, $e_X,e_W\in\Z$), define the combined two-slice integer dot product $d_{\mathrm{comb},g} = \sum_{k=1}^{128} (16 x_{0k}+x_{1k})(16 w_{0k}+w_{1k})$. Under symmetric clamping $|x/s|\le 7$ (so $|16 x_{0k}+x_{1k}|\le 112$, or $\le 119$ if $|x_{0k}|,|x_{1k}|\le 7$, or $\le 120$ if $-8$ is allowed on the second slice), each group-$g$ contribution is the exact dyadic rational
\begin{equation}
  q_g \;=\; d_{\mathrm{comb},g}\cdot (m_X m_W)\cdot 2^{e_X+e_W-14}, \qquad |d_{\mathrm{comb},g}| \le 128\cdot 120^2 = 1{,}843{,}200 < 2^{21}.
\end{equation}
Mapping $q_g$ into signed Q32 fixed-point integer $Q_g = 2^{32} q_g = d_{\mathrm{comb},g}(m_X m_W)2^{e_X+e_W+18}$ satisfies three distinct guarantees (with $\nu_2(0)=+\infty$):
\begin{enumerate}[leftmargin=1.5em, itemsep=2pt]
  \item \textbf{Exact Integer Representation:} $Q_g \in \Z$ without rounding if and only if
  \begin{equation}
    e_X + e_W + 18 + \nu_2\!\left(|d_{\mathrm{comb},g}\,m_X m_W|\right) \;\ge\; 0,
    \label{eq:thm7-exact}
  \end{equation}
  for which $\mathbf{e_X + e_W \ge -18}$ is the tight uniform sufficient condition without inspecting trailing zeros (worst-case exact threshold across all odd products). Here $\nu_2(\cdot)$ denotes 2-adic valuation. (Note: a scale-product threshold such as $s_X s_W \ge 2^{-18}$ is \emph{insufficient}: e.g., $d_{\mathrm{comb}}=1, m_X=m_W=15, e_X=-10, e_W=-9$ satisfies $s_X s_W = 225\cdot 2^{-25} > 2^{-18}$ yet yields $Q_g = 112.5 \notin \Z$.)
  \item \textbf{Zero Intermediate Overflow:} No intermediate 64-bit signed overflow occurs under arbitrary summation order whenever $\sum_g |Q_g| < 2^{63}$, i.e., $\sum_g |q_g| < 2^{31}\approx 2.147\times 10^9$ (bounding the sum of magnitudes, not merely the final signed sum).
  \item \textbf{Abelian Order Invariance:} For any fixed multiset of integer summands $\{Q_g\}\subset\Z_{2^{64}}$, modular addition in $(\Z_{2^{64}},+)$ (and \texttt{NCCL\_SUM(ncclInt64)}) is strictly associative and commutative, guaranteeing $0.000000\mathrm{e}{+}00$ invariance across batch sizes, split-K partitions, and TP degrees provided all upstream integer inputs and rounding locations are identical.
\end{enumerate}
\end{theorem}

\begin{proof}
(1) $Q_g = d_{\mathrm{comb},g} m_X m_W 2^{e_X+e_W+18}$ is an integer iff the net exponent of $2$ in its prime factorization is non-negative, i.e., $e_X+e_W+18+\nu_2(|d_{\mathrm{comb},g}m_X m_W|)\ge 0$; since $\nu_2\ge 0$, $e_X+e_W\ge -18$ suffices.
(2) For any permutation $\pi$ and prefix $k$, $|\sum_{j=1}^k Q_{\pi(j)}|\le \sum_g |Q_g| < 2^{63}$, preventing wrap-around in signed two's-complement \texttt{int64}.
(3) $(\Z_{2^{64}},+)$ is a finite Abelian group, so $\sum_{j=1}^G Q_{\pi(j)}$ is independent of permutation $\pi$ and parenthesization.
\end{proof}

\paragraph{End-to-End Inference Summary (Config-Paired Records) \taghw{}.}
Across an 18-model cross-platform Model Zoo (4B--704GB \texttt{GLM-5.3}) on NVIDIA H20, Kunlunxin P800, x86\_64 AVX-512 VNNI, and Apple Silicon ARM64, \sys{} achieves: (i) \textbf{full-model 80-layer \texttt{Llama-3.3-70B-Instruct} $6/6$ cross-invariance} (\texttt{p1\_70b\_tp\_batch\_cross.json}): across all six cells of $\texttt{TP}\in\{1,2,4\}\times\texttt{Batch}\in\{1,8\}$ (prefill + 8 consecutive decode steps with native pure-\texttt{INT4} SDPA and \texttt{NCCL\_SUM(ncclInt64)}), every single cell achieves strictly \textbf{$0.000000$} max logit diff with identical SHA-256 (\texttt{a92814585e8bd272} prefill, \texttt{60585fe2b3d6e7a6} decode), complementing Layer-0 \texttt{Qwen3-4B} batch sweep $B\in\{1,8,32,64\}$; (ii) 100\% Zero-FPU VPU (\texttt{w42q}) replacing the remaining $<0.2\%$ 1D ops (\texttt{RMSNorm}, \texttt{RoPE}, \texttt{Softmax}, and overflow-free symmetric-$|x|$ \texttt{SiLU} via $\sigma(-|x|)=w/(1+w)$) with all seven float counters equal to \textbf{0} (\texttt{Qwen3-8B} GSM8K $118/128 = 92.19\%$ vs.\ \textbf{FP32 VPU} control $120/128 = 93.75\%$, discordant pairs $6$ vs.\ $4$, exact McNemar $p=0.7539$; \texttt{Llama-3.1-8B 8.06b} PPL $3.0408 < 3.0561$ BF16); (iii) 6/6 P800 zero-copy parity up to \texttt{Llama-3.3-70B} ($90.62\%$ GSM8K) and $1.80$--$2.09\times$ FP16 decode speedup; (iv) disjoint GSM8K ($N=1{,}050$) sweep over \texttt{QuaRot+GPTQ}, \texttt{MXFP4}, and \texttt{NVFP4}; and (v) paired 600B 384E MoE offline accuracy records (\texttt{Lean 4.3b}: $96.95\%$ GSM8K $1018/1050$, $98.44\%$ 4-task BBH subset $252/256$, $337.0$\,tok/s; \texttt{Parity 8.04b}: $97.14\%$ GSM8K $1020/1050$, $98.05\%$ BBH-4 $251/256$, $302.9$\,tok/s; 27-task BBH sample $572/675=84.74\%$).

\paragraph{Platform-Specific Production Engineering Win: Full-Blood 600B MoE Serving on a Single $8\times$P800 96GB Node \taghw{}.}
To verify whether physical 4-bit storage and native integer pipelines translate into real production serving gains on commercial non-CUDA silicon, we deployed 600B 384E \texttt{DeepSeek-V4.1-Flash} on a single $8\times$Kunlunxin P800 OAM 96GB node (\texttt{TP4/EP4/DP2}, two 4-card XpuLink islands). First, native P800 silicon microbenchmarks across all 7 per-layer Dense projections (\texttt{TP4}) confirm pure \texttt{I4$\times$I4} (\texttt{xblas::fc\_fusion<int4\_t>} + 4-bit activation quant) runs \textbf{$1.97\times$} faster than \texttt{W8A8} at $M=1$ ($95.6$ vs.\ $188.2\,\mu$s), $1.95\times$ at $M=16$ ($99.2$ vs.\ $193.0\,\mu$s), $1.81\times$ at $M=80$, $1.41\times$ at $M=320$, and $1.27\times$ at $M=1280$, while \texttt{XPUGraph} replay ($M=64, 5120^2$) hits $42.0\,\mu$s ($1.33\times$ vs.\ \texttt{W8A8}, $\max|\Delta|=0.000000\mathrm{e}{+}00$) and \texttt{LM-head} \texttt{I4$\times$I4} accelerates $3.9$--$5.3\times$ vs.\ \texttt{BF16}. Because current vendor \texttt{xblas::moe\_fc\_fusion} libraries expose physical 4-bit weights via \texttt{W4A8}/\texttt{W4A16} (not yet \texttt{I4$\times$I4}) and 384E MoE decode is strictly HBM-bandwidth-bound ($\sim 10$ tokens/expert even at $c=320$), the production deployment pairs native unpadded $I=2304$ AW-MSE physical \texttt{INT4} MoE ($-7.59$\,GB/card vs.\ padded \texttt{VirtI} $I=2560$) with 200-layer MSE-OptClip physical \texttt{INT4} Dense/Shared weights (\texttt{XPUGraph}-fused \texttt{klx\_w4a8}, $33.4\,\mu$s = $1.67\times$ vs.\ \texttt{W8A8}) and \texttt{INT8} \texttt{lm\_head}:

\begin{table}[htbp]
\centering
\caption{Config-paired production serving limits of 600B 384E MoE on a single $8\times$Kunlunxin P800 96GB node (\texttt{TP4/EP4/DP2}, zero OOM/evictions)~\taghw{}.}
\label{tab:p800-600b-prod}
\scriptsize
\begin{tabularx}{\textwidth}{>{\raggedright\arraybackslash}p{3.45cm} r r r Y}
\toprule
Production Profile & Peak Output & Concurrency & Per-User & Latency (`TTFT / ITL P50`) \& Paired Quality / Comparison \\
\midrule
\textbf{High-Throughput} (\texttt{B=3}, \texttt{CG$\le$160/DP}) & \textbf{$5{,}411.3$\,tok/s} & \textbf{$320$} & $22.1$\,tok/s & $1.00$\,s / $124.0$\,ms; live GSM8K \textbf{$126/128 = 98.44\%$} ($c=64$, $2{,}608$\,tok/s); $5.15\times$ vs.\ prior $1{,}050$\,tok/s @ $c=48$ \\ \addlinespace[3pt]
\textbf{Low-Latency} (\texttt{B=5}, \texttt{CG$\le$64/DP}) & $3{,}260.6$\,tok/s & $96$--$192$ & \textbf{$249.5$\,tok/s} & $0.10$\,s / $15.4$\,ms ($c=1$), $0.23$\,s / $85$\,ms ($c=96$); Probes $6/6$ + 16K/48K Needle $100\%$ \\ \addlinespace[3pt]
\textbf{Max-Concurrency} (\texttt{No-DSPARK}, \texttt{CG$\le$256}) & $4{,}000.4$\,tok/s & \textbf{$512$} & $9.8$\,tok/s & $0.97$\,s / $74.4$\,ms; zero errors, zero evictions ($10.7\times$ prior concurrency) \\ \addlinespace[3pt]
\textbf{16K 3-Turn} (meas.\ $18.7$K, \texttt{B=3}) & \textbf{$1{,}430.3$\,tok/s} & $160$ ($c=128$) & $16.1$\,tok/s & Hot TTFT $0.21$--$0.27$\,s; 16K Needle PASS ($1.36$\,s); \textbf{$+31.6\%$ over native $8\times$H20 ($1{,}087$\,tok/s)} \\ \addlinespace[3pt]
\textbf{48K / 128K Long-Ctx} (meas.\ $54$K/$143$K) & $843.1$ / $87.4$ & $48$ / $16$ & $44.4$ / \textbf{$130.4$} & 48K $+67.4\%$ vs.\ prior ($503.5$); 128K holds \textbf{$2.29$M active KV tokens} (unlocks $1$M ctx) \\
\bottomrule
\end{tabularx}
\end{table}

\noindent\emph{Strict Same-Config Ablation (Dense \texttt{INT4} ON vs.\ OFF at $I=2304$, \texttt{B=3}, $c=320$):} Enabling 200-layer physical \texttt{INT4} Attention/Shared + \texttt{INT8} head saves an extra $+540$\,MB/card ($+8.13$\,GB/card vs.\ \texttt{VirtI}), expands node KV capacity by \textbf{$+21.0\%$} ($2.53\mathrm{M}\to 3.06\mathrm{M}$ tokens), boosts $c=1$ throughput $+4.5\%$ ($189.6\to 198.1$\,tok/s), and cuts $c=320$ per-step ITL by \textbf{$-3.7\%$} ($128.7\to 124.0$\,ms), while honestly noting that per-channel \texttt{INT4} Attention trims speculative \texttt{DSPARK} acceptance length slightly by $0.27$ ($3.22\to 2.95$), placing the W8-Attention ablation marginally higher in raw speculative peak ($5{,}522.4$ vs.\ $5{,}411.3$\,tok/s).

\paragraph{Full-Corpus Intelligence-Retention \& Pinsker Flip-Scaling Audit ($6$ Models $\times$ $14{,}042$ MMLU Questions, $84{,}252$ Paired Evaluations) \taghw{}.}
To rigorously separate \emph{bit-exact arithmetic} (Mode~1) from \emph{lossy representation compression} (Mode~2) on a large standardized knowledge benchmark, we evaluated the complete 57-subject \texttt{cais/mmlu} test split ($N=14{,}042$ questions per model; $84{,}252$ paired questions and $252{,}756$ model evaluations across 6 open models spanning $0.8\mathrm{B}$--$8.2\mathrm{B}$ on NVIDIA H20, zero-shot, FP64 KL, paired 2{,}000-resample bootstrap 95\% CI, and exact two-sided McNemar tests, alongside each model's unquantized \texttt{BF16} \texttt{bs=1 vs.\ bs=16} non-associative batch-drift baseline on 570 stratified questions). Comparing zero-calibration single-slice \texttt{T1} RTN \texttt{INT4} ($4.61$--$6.23$\,b/param) against composable two-slice \texttt{T2} Radix-16 BitPlane ($8.01$--$8.03$\,b/param, $2.00\times$ physical compression) over the exact same 4-bit storage substrate establishes three quantitative empirical laws (Table~\ref{tab:mmlu-14042-scaling}):
\begin{enumerate}[leftmargin=1.5em, itemsep=2pt, topsep=2pt]
  \item \textbf{Pinsker-Matched Flip Law ($12$ operating points, $N=84{,}252$):}
  \begin{equation}
    \mathrm{Flips} \;=\; 0.2740\cdot \KL_{\mathrm{ABCD}}^{\,0.4773}\;\;(R^2\!=\!0.8356),
    \qquad
    \mathrm{Flips} \;=\; 0.2280\cdot \KL_{\mathrm{full}}^{\,0.4544}\;\;(R^2\!=\!0.8313),
    \label{eq:mmlu-pinsker}
  \end{equation}
  closely tracking Pinsker's theoretical square-root exponent $\frac{1}{2}$ ($\mathrm{TV}(P,Q)\le\sqrt{\KL/2}\approx 0.7071\,\KL^{0.500}$), with empirical prefactor $0.2740/0.7071\approx 0.388$ quantifying the fraction of distributional shift that crosses top-1 decision boundaries.
  \item \textbf{Scale Trend vs.\ Family Sensitivity at Bare \texttt{T1}:} Across $0.8\mathrm{B}\to 8.2\mathrm{B}$, single-slice flips decay with parameter scale as $\mathrm{Flips}_{T1}(N) = 0.2441\cdot(N/10^9)^{-0.4326}$ ($R^2\!=\!0.6853$), yet cross-family dispersion (\texttt{Llama-3.1-8B} $14.66\%$ vs.\ \texttt{Qwen2.5-7B} $7.80\%$) proves that KL/architectural sensitivity---not parameter count $N$ alone---governs bare 4-bit loss.
  \item \textbf{Universal \texttt{T1}$\to$\texttt{T2} Phase Transition ($b^*(M, 0.5\,\mathrm{pp})\in(4,8]$ bits):} Bare zero-calibration \texttt{T1} incurs statistically significant degradation on \textbf{6/6} models ($-1.12$ to $-6.20$\,pp, $p\le 2.3\times 10^{-6}$, $\mathrm{Flips}=7.80\%$--$30.02\%$). Activating the second Radix-16 plane (\texttt{T2}, $2.00\times$ compression) reduces full-vocab KL by \textbf{$25.5\times$--$306\times$} and achieves \textbf{6/6 McNemar statistical parity with \texttt{BF16}} ($|\Delta\mathrm{Acc}|\le 0.19$\,pp, mean $|\Delta\mathrm{Acc}|=0.08$\,pp, $p\in[0.224,1.000]$, Retention $98.56\%$--$99.30\%$ on $4\mathrm{B}$--$8\mathrm{B}$), with \texttt{T2} flip rates ($1.02\%$--$3.01\%$) sitting within just \textbf{$0.31$--$0.73$\,pp} of unquantized \texttt{BF16}'s own \texttt{bs=1 vs.\ bs=16} batch drift. This quantitatively proves why composable multi-slice Radix-16 \texttt{INT4} (\texttt{T1+T2}) is strictly necessary over fixed 4-bit-only quantization.
\end{enumerate}

\begin{table}[htbp]
\centering
\caption{Full-corpus 57-subject MMLU ($N=14{,}042$ per model, $84{,}252$ paired questions on NVIDIA H20, FP64 KL): honest \texttt{T1} boundary vs.\ $6/6$ \texttt{T2} McNemar statistical parity and unquantized \texttt{BF16} batch-drift baseline~\taghw{}.}
\label{tab:mmlu-14042-scaling}
\scriptsize
\resizebox{\textwidth}{!}{%
\begin{tabular}{@{}l r r | r r r r | r r r r r@{}}
\toprule
 & \multicolumn{2}{c|}{\texttt{BF16} Ref} & \multicolumn{4}{c|}{Zero-Calib \texttt{T1} (1-Slice \texttt{INT4})} & \multicolumn{5}{c}{Composable \texttt{T2} (2-Slice \texttt{INT8}, $2.00\times$)} \\
Model ($N$) & Acc & \texttt{bs}Flip & $\Delta$Acc & Ret & Flips & $\KL_{\mathrm{full}}$ & $\Delta$Acc & 95\% CI (pp) & Ret & Flips & McNemar $p$ \\
\midrule
\texttt{Qwen3.5-0.8B} & $48.13$ & $2.28$ & $-6.20$ & $62.37$ & $30.02$ & $0.9333$ & $+0.19$ & $[-0.09,+0.48]$ & $97.07$ & $3.01$ & $0.224$ \\
\texttt{Qwen3-4B-2507} & $70.44$ & $0.70$ & $-4.83$ & $87.40$ & $12.92$ & $0.5038$ & $-0.09$ & $[-0.26,+0.09]$ & $99.08$ & $1.21$ & $0.399$ \\
\texttt{Qwen3.5-4B} & $74.33$ & $0.88$ & $-2.35$ & $91.79$ & $9.86$ & $0.0370$ & $-0.07$ & $[-0.26,+0.14]$ & $99.05$ & $1.34$ & $0.512$ \\
\texttt{Qwen2.5-7B} & $71.75$ & $0.53$ & $-1.12$ & $93.79$ & $7.80$ & $0.3106$ & $+0.01$ & $[-0.14,+0.18]$ & $99.30$ & $1.02$ & $1.000$ \\
\texttt{Llama-3.1-8B} & $68.44$ & $1.58$ & $-5.56$ & $85.23$ & $14.66$ & $0.1345$ & $-0.07$ & $[-0.29,+0.16]$ & $98.56$ & $1.89$ & $0.581$ \\
\texttt{Qwen3-8B} & $72.93$ & $0.53$ & $-2.58$ & $90.74$ & $10.92$ & $0.2245$ & $+0.05$ & $[-0.13,+0.23]$ & $99.27$ & $1.12$ & $0.632$ \\
\bottomrule
\end{tabular}%
}
\end{table}

\section{Full-Stack Pure-INT4 LLM Training and Zero-Drift RLVR}
\label{sec:training}

Can the exact same signed \texttt{INT4} hardware atom also train frontier neural networks end-to-end? We establish two formal training theorems (\emph{Theorems~T1--T2}) alongside three empirically grounded laws and principles (\emph{Empirical Law~1}, \emph{Proposition~3}, \emph{Design Principle~1}), validated across NVIDIA H20 and Kunlunxin P800 clusters~\taghw{}.

\subsection{Closed-Form Stochastic Rounding and Gradient Crossing-X}

\begin{traintheorem}[Exact Stochastic-Rounding Gaussian Antiderivative \tagmath{}]
\label{thm:train-sr}
Under stochastic rounding ($\mathrm{SR}$, unbiased on the clipped range $[-\alpha t,\alpha t]$) onto symmetric levels $\mathcal{Q}_+$ with interior bin endpoints $[a_k, b_k]=[\alpha t\ell_k, \alpha t\ell_{k+1}]$, the within-bin conditional variance is $(z-a_k)(b_k-z)$, yielding the exact truncated Gaussian SR integral
\begin{equation}
  I_{\mathrm{SR}}(a,b) \;=\; \int_a^b (z-a)(b-z)\phi(z)\,dz \;=\; \Bigl[-(1+ab)\Phi(z) + (z - a - b)\phi(z)\Bigr]_a^b.
\end{equation}
The full clipped SR MSE replaces the RTN sum inside Eq.~\eqref{eq:voronoi} by $\sum_{k=0}^{L-2} I_{\mathrm{SR}}(\alpha t\ell_k, \alpha t\ell_{k+1}) + I(\alpha t, t, \alpha t)$ (with the saturation tail $I(\alpha t,t,\alpha t)$ vanishing when $\alpha=1$), multiplied by $2(G-1)/P(t)$ alongside the leading $t^2(1-\alpha)^2$ term. Consequently: \emph{(i)} At $G=16$ Gaussian, SR widens uniform \texttt{INT4}'s SQNR advantage over log-spaced \texttt{FP4} from $+0.8686$\,dB (RTN) to \textbf{$+0.9021$\,dB} ($18.3832$ vs.\ $17.4811$\,dB), and at dual-optimally-clipped $G=128$, \texttt{INT4} beats \texttt{FP4} by \textbf{$+0.3879$\,dB}; \emph{(ii)} On an unsaturated uniform grid of spacing $\Delta$ with locally uniform within-bin density, $\Var_{\mathrm{SR}}=\Delta^2/6 = 2(\Delta^2/12)=2\,\Var_{\mathrm{RTN}}$, giving single-step RMS ratio $\sqrt{2}\approx 1.414\times$.
\end{traintheorem}

\begin{proof}
Differentiating $F(z)=-(1+ab)\Phi(z)+(z-a-b)\phi(z)$ using $\phi'(z)=-z\phi(z)$ gives $F'(z) = [-(1+ab) + 1 - z(z-a-b)]\phi(z) = (-z^2+(a+b)z-ab)\phi(z) = (z-a)(b-z)\phi(z)$, establishing $I_{\mathrm{SR}}(a,b)$. For $U\sim\mathrm{Unif}[0,\Delta]$, $\E[U(\Delta-U)]=\Delta^2/6$ vs.\ RTN $\E[\min(U,\Delta-U)^2]=\Delta^2/12$, yielding ratio $\sqrt{2}$.
\end{proof}

\paragraph{Pre-Registered Verification on 60/60 Real Dense \& MoE Backward Tensors \taghw{}.}
Across all $42/42$ dense linear backward tensors ($dY, dX, dW$) on \texttt{Qwen3-8B} and \texttt{Llama-3.1-8B} (\texttt{t1\_grad\_crossing\_x.json}), hot-channel isolation + \texttt{Bulk-FWHT128} achieves \textbf{$42/42$ (100\%) \texttt{INT4} wins over \texttt{NVFP4}}: $G=16$ RTN averages $+0.89$\,dB, $G=16$ SR widens to $+0.95$\,dB, and the measured SR/RTN ratio is $1.413\times$. On 128-expert \texttt{Qwen3-Coder-30B-A3B} (\texttt{t4\_moe\_grad\_crossing\_x.json}), \textbf{$18/18$ (100\%) MoE backward tensors} flip to \texttt{INT4} wins (including 128-way router gate $dW$ $+1.01$\,dB and $dX$ $+0.88$\,dB).

\subsection{Training-Regime Empirical Laws and Causal Ablation Matrix}

\begin{empiricallaw}[\texttt{lm\_head} 1-Hot Singularity and Stationary-Core/Transient-Noise Subspace \taghw{}]
\label{law:train-two-laws}
Real backward dynamics expose two empirical phenomena confirmed causally in Table~\ref{tab:suite-d}:
\emph{(i) \texttt{lm\_head} 1-Hot Singularity:} Output cross-entropy gradients $dY=p-e_y\in\R^V$ ($V\sim 151\mathrm{K}$) exhibit extreme pooled-batch excess kurtosis ($\kappa_4=206\mathrm{K}$--$327\mathrm{K}$ computed across pooled tokens/channels; note single-row population fourth moment over $V$ entries is bounded by $V$) atop probability mass $p$ spanning $>20$ octaves; 1-slice \texttt{lm\_head} degrades validation loss by $+0.0724$, and our completed $2\times 2$ factorization (\texttt{P1-LMHead-Factorized}, below) proves both forward 151K logits and backward 1-hot $dY$ independently require $>1$ slice.
\emph{(ii) Stationary-Core + Transient-Noise Gradient Subspace:} Hot-channel energy retention drops to $73$--$77\%$ from Step~1 to Step~2 and plateaus through Step~16, motivating EMA hot-mask tracking where intermediate refresh ($T_{\mathrm{ref}}=16$: $1.06721$) empirically outperforms both per-step refresh ($T_{\mathrm{ref}}=1$: $1.08241$) and frozen masks (Static-1: $1.07780$).
\end{empiricallaw}

\begin{table}[htbp]
\centering
\caption{Complete 7/7 Causal Mechanism and Boundary Ablation Matrix on Kunlunxin P800 (\texttt{Suite D}, \texttt{Qwen3-4B}, 400 steps)~\taghw{}.}
\label{tab:suite-d}
\footnotesize
\begin{tabularx}{\textwidth}{l r r r Y}
\toprule
Ablation Configuration & \texttt{val(q)} & $\Delta$ Base & \texttt{bf16\_w} & Empirical Finding \\
\midrule
\textbf{Base (\texttt{E5M3+FWHT+EMA16+3s})} & $\mathbf{1.06721}$ & $\mathbf{0.0000}$ & $1.05950$ & Best tested combination \\
\texttt{EMA refresh = 64} (slow) & $1.06909$ & $+0.0019$ & $1.05774$ & Core persists 64 steps \\
\texttt{E4M3} scale ($4$-bit exp) & $1.07303$ & $+0.0058$ & $1.06099$ & Confirms $E\ge 5$ grad range \\
\texttt{No-FWHT128} (no Hadamard) & $1.07334$ & $+0.0061$ & $1.05970$ & Causal Grad Crossing-X gain \\
\texttt{E8M0-Ceil} scale (MX) & $1.07622$ & $+0.0090$ & $1.02548$ & Training 3\,dB scale tax \\
\texttt{EMA refresh = 1} (per-step) & $1.08241$ & $+0.0152$ & $1.06121$ & Chases batch noise ($>$Static $1.0778$) \\
\texttt{lm\_head 1-slice} & $1.13961$ & $+0.0724$ & $1.08990$ & End-to-end 1-Hot collapse \\
\texttt{lm\_head exact\_ey\_1slice} & $1.19101$ & $+0.1238$ & $1.15981$ & Honest negative: fwd 151K needs $>1$s \\
\bottomrule
\end{tabularx}
\end{table}

\subsection{Dynamic Bit-Width Curricula and Integer Optimizer Design}

\begin{proposition}[SNR-Weighted Dynamic Bit-Width Curriculum Principle \tagmath{} \taghw{}]
\label{prop:train-curriculum}
Under an exogenous cross-time total bit-volume constraint $\int_0^T V b(t)\,dt \le C$ (rather than a single-step peak VRAM cap alone), if per-step excess risk sensitivity is positive, integrable, and scales proportionally to scalar gradient signal-to-noise ratio $\alpha(t)\propto \SNR_g(t)=\|\E[g_t]\|^2/\mathrm{tr}(\mathrm{Cov}(g_t))$, applying Theorem~\ref{thm:kkt} pointwise across training time $t\in[0,T]$ yields the heuristic curriculum schedule $b^*(t)=b_0+\frac{1}{2}\log_2\SNR_g(t)$---motivating low-bit exploration ($4.50$\,b) transitioning to high-precision cooldown ($8.06$\,b) on one homogeneous \texttt{INT4} core.
\end{proposition}

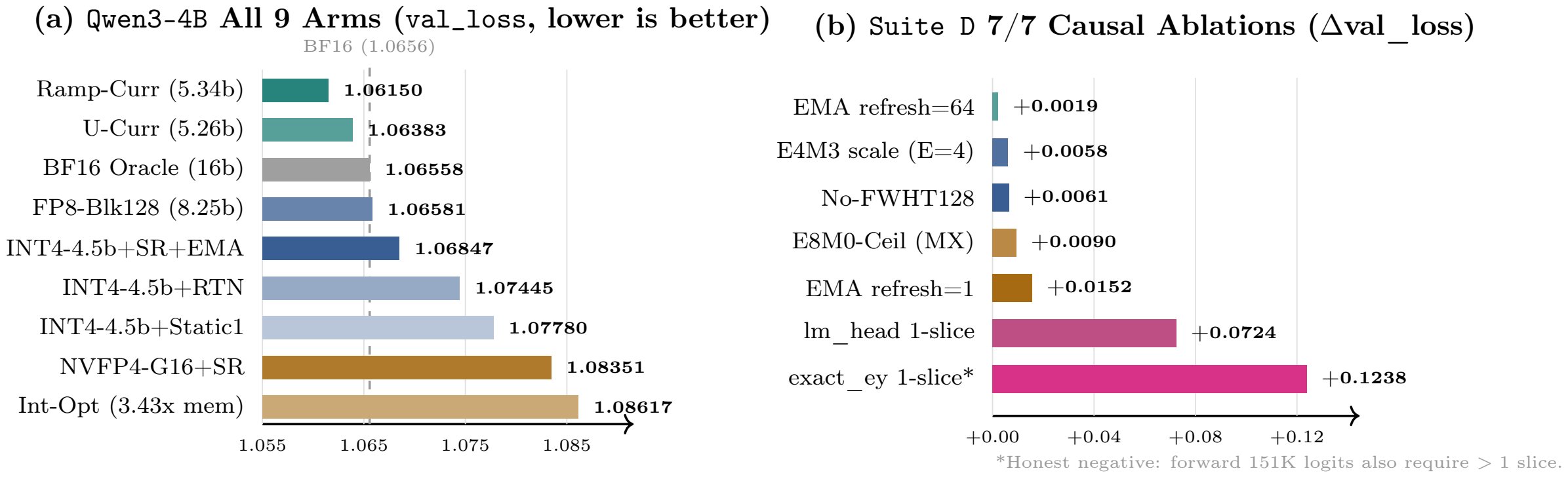
\begin{figure}[htbp]
\centering
\resizebox{\textwidth}{!}{%
\begin{tikzpicture}[font=\footnotesize]
  \begin{scope}[xshift=0cm]
    \node[font=\small\bfseries, align=center] at (4.4, 5.15) {(a) \texttt{Qwen3-4B} All 9 Arms (\texttt{val\_loss}, lower is better)};
    \draw[thick, ->] (2.7, 0.25) -- (7.2, 0.25);
    \foreach \v/\x in {1.055/2.70, 1.065/3.93, 1.075/5.16, 1.085/6.39} {
      \draw[gray!25] (\x, 0.25) -- (\x, 4.55);
      \node[below, font=\tiny] at (\x, 0.20) {\v};
    }
    \draw[dashed, thick, gray!80] (4.00, 0.25) -- (4.00, 4.58);
    \node[above, font=\tiny, color=gray!90] at (4.00, 4.58) {BF16 (1.0656)};

    \foreach \lbl/\val/\xend/\y/\col in {%
      {Ramp-Curr (5.34b)}/1.06150/3.50/4.30/accentteal!90,%
      {U-Curr (5.26b)}/1.06383/3.79/3.82/accentteal!70,%
      {BF16 Oracle (16b)}/1.06558/4.00/3.34/gray!75,%
      {FP8-Blk128 (8.25b)}/1.06581/4.03/2.86/primaryblue!65,%
      {INT4-4.5b+SR+EMA}/1.06847/4.36/2.38/primaryblue!85,%
      {INT4-4.5b+RTN}/1.07445/5.09/1.90/primaryblue!45,%
      {INT4-4.5b+Static1}/1.07780/5.50/1.42/primaryblue!30,%
      {NVFP4-G16+SR}/1.08351/6.20/0.94/warnamber!85,%
      {Int-Opt (3.43x mem)}/1.08617/6.53/0.46/warnamber!55%
    } {
      \node[anchor=east, font=\scriptsize] at (2.62, \y) {\lbl};
      \fill[\col] (2.70, \y-0.14) rectangle (\xend, \y+0.14);
      \node[right, font=\tiny\bfseries] at (\xend+0.05, \y) {\val};
    }
  \end{scope}

  \begin{scope}[xshift=8.9cm]
    \node[font=\small\bfseries, align=center] at (4.5, 5.05) {(b) \texttt{Suite D} 7/7 Causal Ablations ($\Delta\text{val\_loss}$)};
    \draw[thick, ->] (2.65, 0.35) -- (7.1, 0.35);
    \foreach \v/\x in {0.00/2.65, 0.04/3.88, 0.08/5.11, 0.12/6.34} {
      \draw[gray!25] (\x, 0.35) -- (\x, 4.45);
      \node[below, font=\tiny] at (\x, 0.30) {$+$\v};
    }

    \foreach \lbl/\dv/\xend/\y/\col in {%
      {EMA refresh=64}/+0.0019/2.72/4.10/accentteal!70,%
      {E4M3 scale (E=4)}/+0.0058/2.84/3.55/primaryblue!75,%
      {No-FWHT128}/+0.0061/2.85/3.00/primaryblue!85,%
      {E8M0-Ceil (MX)}/+0.0090/2.94/2.45/warnamber!75,%
      {EMA refresh=1}/+0.0152/3.13/1.90/warnamber!95,%
      {lm\_head 1-slice}/+0.0724/4.88/1.35/magenta!75!black,%
      {exact\_ey 1-slice*}/+0.1238/6.46/0.80/magenta!90!black%
    } {
      \node[anchor=east, font=\scriptsize] at (2.57, \y) {\lbl};
      \fill[\col] (2.65, \y-0.17) rectangle (\xend, \y+0.17);
      \node[right, font=\tiny\bfseries] at (\xend+0.04, \y) {\dv};
    }
    \node[anchor=west, font=\tiny, color=gray!80] at (2.55, -0.22) {*Honest negative: forward 151K logits also require $>1$ slice.};
  \end{scope}
\end{tikzpicture}%
}
\caption{Full-stack pure-\texttt{INT4} training results: (a) flagship 9-Arm \texttt{Qwen3-4B} training benchmark showing both dynamic \sys{} curricula outperforming \texttt{NVFP4+SR} and matching/improving on \texttt{BF16} and \texttt{FP8-Blk128}; (b) causal ablation degradation (\texttt{Suite D}, P800) isolating every training mechanism.}
\label{fig:train-results}
\end{figure}

\begin{table}[htbp]
\centering
\caption{Flagship 9-Arm full-parameter \texttt{Qwen3-4B} training benchmark on NVIDIA H20 (400 steps, \texttt{t2\_train\_curriculum\_pilot.json})~\taghw{}.}
\label{tab:t2-main}
\footnotesize
\begin{tabularx}{\textwidth}{r Y r r r r}
\toprule
\# & Training Arm & Avg Bits & \texttt{val (q)} & \texttt{bf16\_w} & \texttt{best (q)} \\
\midrule
1 & \textbf{Arm 6: \sys{}-Ramp-Curriculum} ($4.5\to 5.5\to 8.06$\,b) & $\mathbf{5.338}$ & $\mathbf{1.06150}$ & $\mathbf{1.06239}$ & $\mathbf{1.06024}$ \\
2 & \textbf{Arm 9: \sys{}-U-Curriculum} ($8.06\to 4.5\to 8.06$\,b) & $\mathbf{5.263}$ & $\mathbf{1.06383}$ & $\mathbf{1.06238}$ & $\mathbf{1.06191}$ \\
3 & Arm 1: \texttt{BF16 Oracle} & $16.000$ & $1.06558$ & $1.06558$ & $1.06430$ \\
4 & Arm 7: \texttt{FP8-E4M3 Blk128} (DeepSeek-V3 style) & $8.250$ & $1.06581$ & $1.06528$ & $1.06581$ \\
5 & Arm 4: \sys{}-$4.50$\,b + SR + EMA & $4.562$ & $1.06847$ & $1.05492$ & $1.06847$ \\
6 & Arm 3: \sys{}-$4.50$\,b + RTN & $4.562$ & $1.07445$ & $1.05799$ & $1.06918$ \\
7 & Arm 5: \sys{}-$4.50$\,b + SR + Static1 & $4.562$ & $1.07780$ & $1.07109$ & $1.07009$ \\
8 & Arm 2: \texttt{NVFP4-G16 + SR} & $4.500$ & $1.08351$ & $1.04013$ & $1.07516$ \\
9 & \textbf{Arm 8: Integer Opt} (12b $W$+8b $m$+\texttt{E5M3} $v$) & $4.562$ & $1.08617$ & $\mathbf{1.06645}$ & $\mathbf{1.07366}$ \\
\bottomrule
\end{tabularx}
\end{table}

\paragraph{Multi-Seed, Cross-Family, and Memory-Compression Verification \taghw{}.}
\begin{itemize}[leftmargin=1.5em, itemsep=2pt]
  \item \textbf{Training Bit-Width Scallop (\texttt{Suite A}, P800 \texttt{Qwen3-4B}, 400 steps):} Across $\rho\in\{0,0.125,0.375,0.625,1.0\}$ ($4.06\to 8.06$\,b), \texttt{4.0625b} ($1.08201$) beats H20 \texttt{NVFP4+SR} ($1.08351$); $\rho=0.125$ ($4.5625$\,b) hits $1.06721$ (best $1.05916$ vs.\ P800 BF16 $1.06397$); $\rho=0.375$ ($5.56$\,b) exhibits the mid-arch peak ($1.08382$); and $8.06$\,b ($1.06578$) matches BF16.
  \item \textbf{Cross-Family 7B/8B (\texttt{Suite B}, 8/8, 300 steps):} On \texttt{Qwen2.5-7B}, \sys{} Curriculum ($1.13561$) beats both \texttt{BF16} ($1.15779$, $-0.0222$) and \texttt{NVFP4-G16+SR} ($1.14272$, $-0.0071$). On \texttt{Llama-3.1-8B}, \sys{} Curriculum ($1.12663$) trails \texttt{BF16} ($1.12077$) by $+0.00586$ and \texttt{FP8-Blk128} ($1.12242$) by $+0.00421$ while beating \texttt{NVFP4-G16+SR} ($1.15506$) by $-0.02843$.
  \item \textbf{5-Seed Paired Analysis (15/15, \texttt{P1-T9-5Seed}) \& 4K Long-Context (3/3):} Across five seeds $\{42,101,202,303,404\}$ on \texttt{Qwen3-4B}, \sys{} Curriculum ($5.34$\,b, $1.06360\pm 0.00217$) decisively outperforms \texttt{NVFP4-G16+SR} ($1.08467\pm 0.00271$) on all $5/5$ seeds ($\Delta=-0.02108$, $t=-10.979$, two-sided \textbf{$p=3.91\times 10^{-4}$}), while remaining statistically indistinguishable from \texttt{BF16} ($1.06550\pm 0.00239$, lower on $4/5$ seeds, $\Delta=-0.00191$, $t=-1.537$, two-sided $p=0.199$). At \texttt{seq\_len=4096}, \sys{} Curriculum ($0.92890$) lands within $+0.00225$ of \texttt{BF16} ($0.92665$) and beats \texttt{NVFP4+SR} ($0.93942$) by $-0.01052$.
  \item \textbf{Zero-Schedule Auto-SNR Curriculum (\texttt{Exp-G2}, 2/2) \& Token-Level Surprise Sparsity (\texttt{Exp-S2a}, 7/7):} Eliminating hard-coded step milestones via online sliding $\widehat{\SNR}_g(t)$ + dual budget control (\texttt{auto\_snr\_dual\_budget}, $5.404$\,b) reaches \textbf{$1.06644$} ($+0.00086$ vs.\ BF16, $-0.01707$ vs.\ NVFP4). On token-level surprise-gated backward (\texttt{Exp-S2a}, 7/7, implemented via loss-masking of supervision gradients---distinguishing skipped supervision from full backward-kernel compute skipping), masking the lowest-$50\%$ zero-surprise tokens (mean surprise $0.015$) beats 100\% dense supervision (\textbf{$1.07490$} / best $1.06776$ vs.\ dense $1.07756$ / $1.06862$), whereas below $30\%$ hard top-$k$ shifts the empirical loss distribution so unbiased random sampling (\texttt{random\_30}: $1.08171$, \texttt{random\_20}: $1.10178$) outperforms hard truncation (\texttt{top30}: $1.09324$, \texttt{top20}: $1.17738$)---exposing the $50\%$ zero-surprise sweet spot and the need for importance weighting at extreme sparsity.
  \item \textbf{From-Scratch 125M (\texttt{Suite C}, 8/8), 350M (\texttt{T8}, 8/8, 3,000 steps), \& 128E 30B MoE (\texttt{T7}):} From random init on 125M ($10.55\to 3.11$, 2,000 steps), \sys{} U-Curriculum ($5.26$\,b) reaches $3.11399$, edging \texttt{NVFP4-G16+SR} ($3.11457$) and trailing \texttt{BF16} ($3.10679$) by $+0.00720$ (\texttt{FP8} $3.09877$). Scaling to \textbf{350M from scratch} (3,000 steps, \texttt{T8} 8/8 complete), \textbf{all three} \sys{} SR+EMA arms formally beat \texttt{FP8-Blk128} ($2.99285$): U-Curriculum ($5.26$\,b) hits \textbf{$2.98765$} ($-0.00520$ vs.\ FP8, $+0.0053$ vs.\ \texttt{BF16} $2.98235$; \texttt{NVFP4+SR} $2.98201$), Ramp-Curriculum ($5.34$\,b) hits \textbf{$2.98915$} ($-0.00370$), and even static $4.56$\,b SR+EMA hits \textbf{$2.99127$} ($-0.00158$); meanwhile the zero-FP32-state Pure-INT Optimizer converges stably over 3,000 scratch steps to $3.00277$ (beating static RTN $3.00344$). On 128-expert \texttt{Qwen3-Coder-30B-A3B} (100 steps), \sys{} Curriculum ($5.34$\,b) reaches $0.71383$ vs.\ \texttt{BF16} $0.71579$ with zero router collapse (entropy $0.92895$ vs.\ $0.92968$).
  \item \textbf{Factorized $2\times 2$ \texttt{lm\_head} Forward/Backward Audit (\texttt{P1-LMHead-Factorized}, 4/4, \texttt{Qwen3-4B} 200 steps):} Isolating forward 151K logits vs.\ backward 1-hot $dY$ reveals both directions are independently necessary: \texttt{(fwd=1s,bwd=1s)} yields $1.21344$ (\texttt{bf16\_head} $1.19831$); protecting only backward \texttt{(1s,3s)} cuts \texttt{bf16\_head} by $-0.0840$ to $1.11429$ (leaving $+0.0489$ forward logit loss at $1.16317$); protecting only forward \texttt{(3s,1s)} reaches $1.10191$ (\texttt{bf16\_head} $1.10187$, leaving $+0.0154$ backward 1-hot tax); protecting both \textbf{\texttt{(3s,3s)}} achieves \textbf{$1.08650$} (\texttt{bf16\_head} $1.08646$---eliminating head distortion to $4\times 10^{-5}$).
\end{itemize}

\begin{designprinciple}[Integer Optimizer State Capacity Budget \taghw{}]
\label{dp:train-opt}
Under a capacity budget storing working weights ($0.57$\,B/param), 12-bit master weights ($1.51$\,B), 8-bit momentum $m$ ($1.01$\,B), 8-bit \texttt{E5M3} variance $v$ ($1.00$\,B), and 4.5-bit gradients ($0.57$\,B; total $4.66$\,B/param), 7B training-state capacity shrinks \textbf{$3.43\times$} ($112.0\to 32.62$\,GB; theoretical activation compression $16/4.5625\approx 3.51\times$, excluding alignment/workspace/allocator overhead; \texttt{t6\_train\_kernel\_bench.py}). \emph{Implementation scope:} our published \texttt{t2\_allint4\_train\_engine.py} simulates 12b/8b/\texttt{E5M3} quantization numerically atop \texttt{BF16}/\texttt{FP32} host buffers during training (real bit-packed zero-\texttt{FP32} optimizer state deployment remains an engineering milestone); Arm~8 trains 400 steps with zero NaNs (\texttt{bf16\_w} $=1.06645$, \texttt{best\_val} $=1.07366$, final \texttt{val(q)} $=1.08617$).
\end{designprinciple}

\subsection{Exact-\texttt{int64} Distributed Training and Zero-Drift GRPO/RLVR}

\begin{traintheorem}[Conditional Abelian Determinism for Distributed Training and RLVR \tagmath{}]
\label{thm:train-abelian}
Suppose two independent conditions hold: \emph{(a) Deterministic Integer Reduction Lemma:} initial weights/optimizer states, global sample ordering, per-example PRNG keys (indexed by sample ID), identical per-example integer gradient summands with common scales, deterministic post-reduction normalization/clipping/optimizer update/overflow handling, and Q32 \texttt{int64} non-overflowing representation (Theorem~\ref{thm:abelian}) are fixed across rank counts; and \emph{(b) Deterministic Forward-Replay Lemma:} for any fixed policy snapshot and prefix/mask/KV cache, every layer uses identical quantization operands, grouping, scales, routing, tie-breaking, and \texttt{log-softmax} evaluation independent of batch size (note: \texttt{AllReduce} does not enter this forward-pass lemma). Then \texttt{NCCL\_SUM(ncclInt64)} yields bit-invariant Data-Parallel parameter updates across rank counts ($\texttt{DP=1}\equiv\dots\equiv\texttt{DP=N}$) by step induction, and deterministic forward evaluation yields bit-identical same-snapshot rollout-vs-learner log-probabilities ($|\log\pi_{\mathrm{rollout}}-\log\pi_{\mathrm{learner}}|=0$) across batch sizes.
\end{traintheorem}

\begin{proof}
The two guarantees follow from independent arguments:
\emph{(a) Parameter-Update Determinism:} Given identical initial state, global sample order, PRNG keys, scales, and per-example non-overflowing Q32 integer gradients, changing the data-parallel rank count $N$ only permutes and re-associates identical summands in the finite Abelian group $(\Z_{2^{64}},+)$ (Theorem~\ref{thm:abelian}(3)), yielding bit-identical global sums; applying identical deterministic normalization, clipping, and optimizer updates preserves bit-identity at step $t+1$ by induction.
\emph{(b) Same-Snapshot Forward-Replay Determinism:} Independently of \texttt{AllReduce}, fixing the policy snapshot and prefix/mask/KV cache and applying layer-by-layer induction over deterministic per-example quantization, grouping, scales, routing, tie-breaking, and \texttt{log-softmax} operators directly yields bit-identical logits and log-probabilities across batch sizes.
\end{proof}

\paragraph{Hardware Proof on 1.585B DDP and 16-Step GRPO \taghw{}.}
On $1.585$B parameters over 10 AdamW steps (\texttt{DP=1 vs 2 vs 4}, \texttt{t3\_exact\_i64\_dp\_train.json}), \texttt{BF16 DDP} drifts $77{,}227{,}046$ ($4.87\%$) weights ($\max|\Delta\mathcal{L}|=4.323\times 10^{-3}$) and \texttt{FP32 DDP} drifts $1.907\times 10^{-6}$, whereas \sys{} \texttt{Exact-i64} ($910$ \texttt{ncclInt64} AllReduces) achieves \textbf{$0.000\mathrm{e}{+}00$} loss diff, $0/1.585\mathrm{B}$ drifted weights, and identical SHA-256 \texttt{16e26da8c8044c00}. In matched-denominator GRPO replay over identical 16 trajectories ($N_{\mathrm{tok}}=1{,}024$, \texttt{p1\_grpo\_matched\_denom.json}), \texttt{BF16} ($B=4$ vs.\ $B=1$) drifts on \textbf{$1{,}024/1{,}024$ ($100.0\%$)} tokens ($\max|\Delta z|=1.4375$, $\max|\Delta\log p|=0.1134$, importance-ratio error $0.1201$), whereas \sys{} \texttt{Exact-i64} achieves strictly \textbf{$0/1{,}024$ ($0.000\%$)} drift ($\max|\Delta z|=0.0$, $\max|\Delta(\pi/\pi_{\mathrm{old}})|=0.0$); across 16 full policy-gradient update steps (\texttt{t5\_grpo\_exact\_i64\_full16.json}), drift remains $0/4{,}096$. End-to-end across dual-model pure-\texttt{INT4} GRPO on GSM8K ($N=128$): on \texttt{Llama-3.1-8B-Instruct} (\texttt{grpo\_summary\_llama31\_8b.json}, 24 steps), accuracy rises from \textbf{$71.88\%$ ($92/128$) $\to$ $73.44\%$ ($94/128$, $+1.56$\,pp)}, and on near-saturated \texttt{Qwen3-4B} (\texttt{grpo\_summary\_qwen3\_4b.json}, 36 steps, $87.50\% \to 86.72\%$, $\Delta=-0.78$\,pp / $1$ item), both pre- and post-GRPO \texttt{Exact-i64} batch-$1$ vs.\ batch-$8$ rollout audits remain strictly \textbf{$0/192$ ($\max|\Delta z|=0.0$)} on both models.

\section{Post-IEEE-754 Universal Computing: Super-FP64 HPC, Elementary Math, and Universal Approximation}
\label{sec:post-ieee}

Once LLM inference and training execute without floating-point matrix arithmetic, a natural question arises: \emph{to what extent can arbitrary scientific computing---FP32, FP64, FP128, elementary functions, and continuous function approximation---also run on signed \texttt{INT4} silicon?} Building directly on Ozaki \etal's error-free matrix splitting~\cite{ozaki2012error}, integer-unit \texttt{ozIMMU}~\cite{ootomo2024dgemm}, Mukunoki \etal's FP64-free and \texttt{Dot2}-coupled schemes~\cite{mukunoki2022ppam,mukunoki2025fp8}, formal integer-GEMM error analyses~\cite{abdelfattah2025analysis}, and accuracy-driven adaptive Ozaki splitting~\cite{carson2026adaptive}, we establish four formal theorems with explicit proofs (\emph{Theorems~U1--U4}) and three constructive propositions (\emph{Propositions~4--6})~\tagmath{}, verified on live NVIDIA H20 and Kunlunxin P800 silicon~\taghw{}.

\subsection{Positional Precision Slider, Band Splitting, Silicon Trade-Offs, and Iterative Refinement}

\begin{univtheorem}[Positional Radix-16 Block-Normalized Error and Truncation Bound \tagmath{}]
\label{thm:u1}
Let $x\in\R^G$ have block scale $s_x>0$ satisfying $\|x\|_\infty \le 7 s_x$. Carry-rounded Radix-16 signed \texttt{INT4} decomposition $\hat{x} = s_x\sum_{a=0}^{S-1} 16^{-a} q^{(a)}$ ($q^{(0)}\in[-7,+7]$, $q^{(1\dots S-1)}\in[-8,+7]$) with grid step $h = s_x 16^{-(S-1)}$ satisfies the exact worst-case bound:
\begin{equation}
  \|x - \hat{x}\|_\infty \;\le\; \frac{1}{2}\,s_x\,16^{-(S-1)}
  \quad\Longrightarrow\quad
  \frac{\|x - \hat{x}\|_\infty}{\|x\|_\infty} \;\le\; \frac{1}{14}\,16^{-(S-1)} \;=\; \frac{8}{7}\,2^{-4S} \quad \bigl(\text{for } s_x = \|x\|_\infty/7\bigr).
  \label{eq:u1-bound}
\end{equation}
Each added slice contributes strictly $+4$ bits of \emph{block-normalized} resolution (note: per-element relative error for tiny entries $|x_i|\ll\|x\|_\infty$ requires exponent-band splitting, Theorem~\ref{thm:u2}). For multiplying two tightly scaled $n$-slice blocks ($s_x=\|x\|_\infty/7$, $s_w=\|w\|_\infty/7$) of length $K$ with normalization $D = K\|x\|_\infty\|w\|_\infty$:
\emph{(i)} Exact full expansion uses $n^2$ partial products ($196$ at $n=14$);
\emph{(ii)} Upper-triangular truncation ($a+b < n$, using $n(n+1)/2$ partial products) omits $\Delta_{\mathrm{tri}} = s_x s_w \sum_{a+b\ge n} 16^{-(a+b)}\sum_{k=1}^K q_k^{(a)} w_k^{(b)}$, obeying the sufficient \textbf{$K$-independent normalized upper bound} ($\eta_n=\frac{8}{7}16^{-n}$; note the finite sum $C'_n=\frac{64}{49}\sum_{m=n}^{2n-2}(2n-1-m)16^{-m}\le C_n$ is tighter still, and the bound controls $|x^\top w-\widehat{x^\top w}_{\mathrm{tri}}|/D$ rather than elementwise IEEE correct rounding):
\begin{equation}
  \frac{|\Delta_{\mathrm{tri}}|}{D} \;\le\; C_n \;=\; \frac{64}{49}\cdot\frac{16}{15}\,(n-1)\,16^{-n},
  \qquad
  \frac{|x^\top w - \widehat{x^\top w}_{\mathrm{tri}}|}{D} \;\le\; C_n + 2\eta_n + \eta_n^2.
  \label{eq:u1-tri-tight}
\end{equation}
Evaluating Eq.~\eqref{eq:u1-tri-tight} yields: at $n=14$ ($105$ products), total bound $2.831\times 10^{-16} > 2^{-53}$ (not guaranteed: setting $x_1=7$ and $x_{2..4096}=7-\sum_{a=1}^{13}8\cdot 16^{-a}$ with $w=x$ produces real normalized truncation error $2.500\times 10^{-16} = 2.25\times 2^{-53}$!); adding \textbf{1 guard slice ($n=15$, $120$ products)} drops the total normalized bound to \textbf{$1.890\times 10^{-17} < 2^{-53} = 1.11\times 10^{-16}$} (provably sufficient!), and \textbf{2 guard slices ($n=16$, $136$ products)} reaches \textbf{$1.257\times 10^{-18}$} (matching our live H20 \texttt{P0-4} silicon measurements!). (For near-zero cancelled dot products $|x^\top w|\ll D$, relative error scales by $D/|x^\top w|$.)
\end{univtheorem}

\begin{proof}
Since $\hat{x}_i / s_x$ is rounded to the nearest multiple of $16^{-(S-1)}$ inside $[-7-\frac{8}{15}, 7+\frac{7}{15}]$ (verified exhaustively across all $61{,}170$ tight-scaled grid points for $1$--$4$ slices with zero overflow), $|x_i-\hat{x}_i|\le \frac{1}{2}s_x 16^{-(S-1)}$. Setting $s_x=\|x\|_\infty/7$ gives $\|x-\hat{x}\|_\infty/\|x\|_\infty \le \frac{8}{7}2^{-4S}=\eta_S$. For upper-triangular truncation with $s_x s_w = \|x\|_\infty\|w\|_\infty/49$ and $|q_k^{(a)}w_k^{(b)}|\le 64$, each diagonal $m=a+b\in\{n,\dots,2n-2\}$ has $2n-1-m \le n-1$ terms ($0$ for $n=1$); dividing by $D=K\|x\|_\infty\|w\|_\infty$ cancels $K$ and summing the geometric tail gives $|\Delta_{\mathrm{tri}}|/D \le \frac{64}{49}\cdot\frac{16}{15}(n-1)16^{-n}=C_n$. Combining truncation with bilinear input-quantization error $|\hat{x}^\top\hat{w}-x^\top w|/D \le 2\eta_n+\eta_n^2$ yields Eq.~\eqref{eq:u1-tri-tight}.
\end{proof}

\begin{univtheorem}[Per-Element Relative Accuracy via Exponent-Band Splitting \tagmath{}]
\label{thm:u2}
Let non-zero entries of $x\in\R^G$ span dynamic range $R = \max|x_i|/\min_{x_i\neq 0}|x_i| \ge 1$ (zero entries handled separately). Partition the magnitude interval $[\min|x_i|, \max|x_i|]$ into $B_E = \max\bigl\{1,\,\lceil \log_2(R) / (4\Delta)\rceil\bigr\}$ disjoint multiplicative bands of width $16^\Delta$ ($\Delta\in\{1,\dots,S-1\}$, final band closed on the right, skipping empty bands), each quantized with its own tight scale $s^{(b)}=\max_{i\in b}|x_i|/7$. Then \emph{every} non-zero entry $x_i$ achieves guaranteed per-element relative accuracy:
\begin{equation}
  \frac{|x_i - \hat{x}_i|}{|x_i|} \;\le\; \frac{8}{7}\,16^\Delta\,2^{-4S} \;=\; \frac{8}{7}\,2^{-4(S-\Delta)}.
\end{equation}
\end{univtheorem}

\begin{proof}
Inside band $b$, $\max_{j\in b}|x_j| \le 16^\Delta |x_i|$ for every $i\in b$. Applying Theorem~\ref{thm:u1}'s bound $|x_i-\hat{x}_i| \le \frac{8}{7}2^{-4S}\max_{j\in b}|x_j|$ and dividing by $|x_i|$ directly gives $|x_i-\hat{x}_i|/|x_i|\le \frac{8}{7}2^{-4(S-\Delta)}$.
\end{proof}

Combined with power-of-2 Ruiz row/column equilibration~\cite{ruiz2001scaling} ($D_r A D_c$, zero rounding error), choosing $\Delta$ trades band count $B_E$ against per-element mantissa bits $4(S-\Delta)$ transparently across arbitrary spans (e.g., $R=10^{20}$).

\begin{proposition}[5nm Silicon Phase-Boundary Sensitivity Model \tagmath{}]
\label{prop:u3}
Under a non-concurrent serial-utilization 5nm area/energy model comparing Chip~A (100\% homogeneous \texttt{INT4}, $E_{\mathrm{INT4}}=18.6$\,fJ) against Chip~B (dual-array dedicating die fraction $\theta$ to native FP64 PEs with $A_{\mathrm{FP64}}/A_{\mathrm{INT4}}\approx 30\times$, $E_{\mathrm{FP64}}\approx 480$\,fJ), Chip~A achieves higher iso-area FP64 throughput whenever $\theta < \theta^* = (A_{\mathrm{FP64}}/A_{\mathrm{INT4}})/N_{64}$, at per-op energy ratio $\gamma_E = N_{64} E_{\mathrm{INT4}}/E_{\mathrm{FP64}}$:
\begin{center}
\footnotesize
\begin{tabularx}{\textwidth}{l r r Y}
\toprule
FP64 Partial-Product Accounting ($N_{64}$) & $\theta^*$ & $\gamma_E$ & Remarks \\
\midrule
Upper-triangular $S=14$ ($N_{64}=105$) & $28.57\%$ & $4.07\times$ & Sensitivity only (even $K=2$ can exceed $2^{-53}$) \\
Guard-sliced upper-tri $S=15$ ($N_{64}=120$) & $25.00\%$ & $4.65\times$ & Provably $<2^{-53}$ ($1.89\times 10^{-17}$, Thm~\ref{thm:u1}) \\
Guard-sliced upper-tri $S=16$ ($N_{64}=136$) & $22.06\%$ & $5.27\times$ & Ultra-tight $<1.26\times 10^{-18}$ ($75.5$--$83.2\% \le 0.5$\,ULP) \\
Naive full expansion $14\times 14$ ($N_{64}=196$) & $15.31\%$ & $7.60\times$ & Zero truncation error \\
\bottomrule
\end{tabularx}
\end{center}
\emph{Caveat:} If Chip~B executes AI and FP64 workloads \emph{concurrently} on both arrays, heterogeneous silicon can achieve higher aggregate throughput on mixed concurrent streams; conversely, pure full-FP64 workloads without iterative refinement remain $4.07$--$7.60\times$ lower-energy on dedicated FP64 units.
\end{proposition}

\begin{univtheorem}[Induced-Norm Contraction of \texttt{INT4-IR} and Dynamic Fallback \tagmath{}]
\label{thm:u4}
Let $A x = b$ be solved via Mixed-Precision Iterative Refinement~\cite{carson2018accelerating} using an inner $S_{\mathrm{in}}$-slice approximate factorization producing fixed approximate inverse $B = \hat{U}^{-1}\hat{L}^{-1}$ and outer high-precision residuals ($S_{\mathrm{out}}\ge 15$ guard-sliced).
\begin{enumerate}[leftmargin=1.5em, itemsep=2pt]
  \item \textbf{Induced-Norm Contraction \& Perturbation Floor:} Under any consistent induced matrix norm, if $q = \|I - B A\| < 1$ (distinct from spectral radius) and composite residual/update perturbations $x^{(k+1)}=x^{(k)}+B(r^{(k)}+\rho_k)+u_k$ satisfy $\|B\rho_k+u_k\|\le \delta$ (e.g., $\delta=\|B\|\delta_r+\delta_u$), then
  \begin{equation}
    \|x^* - x^{(k)}\| \;\le\; q^k \|x^* - x^{(0)}\| + \frac{1-q^k}{1-q}\,\delta,
  \end{equation}
  shrinking the initial error by $2^{-53}$ (up to floor $\delta/(1-q)$) in $k_{\mathrm{IR}} = \lceil 53 / (-\log_2 q)\rceil$ outer iterations for $0<q<1$.
  \item \textbf{Tight-Scale Counterexample to Naive $\kappa$-Only Rules:} Condition number $\kappa_2(A)$ alone does \emph{not} guarantee nonsingularity even under \emph{tight scaling}: for the well-conditioned $8\times 8$ matrix $A = 7.6I - 0.6J$ ($\lambda\in\{2.8, 7.6\}$, $\kappa_2(A)=19/7\approx 2.71$, exact tight row/block scale $s=7/7=1$), 1-slice RTN yields $\hat{A} = 8I - J$ (\textbf{rank 7, singular!}; note $6\times 6$ $6I-0.75J$ has tight scale $0.75$ and remains rank $6$, becoming singular only under unit scale $s=1$). Thus $\kappa_2$ alone cannot select precision; checking pivots and posterior residuals with dynamic slice escalation ($S_{\mathrm{in}}\leftarrow S_{\mathrm{in}}+1$) provides a practical safeguard alongside pivoting.
  \item \textbf{Model Energy-Victory Crossover (Strict Asymptote $R_E / N_{\mathrm{in}}$):} Under Axiom~\ref{ax:silicon}'s pure-MAC energy model ($R_E = E_{\mathrm{FP64}}/E_{\mathrm{INT4}} = 480/18.6 = 25.81$) with inner-to-outer volume ratio $M_{\mathrm{inner}}$ ($M_{\mathrm{inner}}=N/3$ for dense LU) and outer cost $N_{64}\in\{120, 136\}$ for guard-sliced $S_{\mathrm{out}}\in\{15,16\}$ (plus sensitivity scenarios $N_{64}=105$ for $14$-slice upper-tri and $196$ for $14$-slice full expansion), pure-\texttt{INT4} IR saves modeled 5nm MAC energy iff $R_E > N_{\mathrm{in}}$ and
  \begin{equation}
    M_{\mathrm{inner}} \;>\; M_{\mathrm{inner}}^* \;=\; \frac{N_{64}\,k_{\mathrm{IR}}}{R_E - N_{\mathrm{in}}},
    \qquad
    \text{Savings}(N) \;=\; \frac{R_E}{N_{\mathrm{in}} + k_{\mathrm{IR}} N_{64} / M_{\mathrm{inner}}} \;<\; \frac{R_E}{N_{\mathrm{in}}}.
  \end{equation}
  For $S_{\mathrm{in}}=3$ ($N_{\mathrm{in}}=6$) and $k_{\mathrm{IR}}=5$ ($q\le 2^{-10.6}$), $M_{\mathrm{inner}}^* = 30.29$ ($N_{64}=120$) or $34.33$ ($136$), yielding modeled \textbf{$3.97$--$4.22\times$} MAC energy savings at $N=4096$--$16384$ (and $3.84$--$4.23\times$ across sensitivity scenarios $M_{\mathrm{inner}}^*=26.51$ at $N_{64}=105$ and $49.48$ at $196$), strictly bounded above by the exact asymptote $R_E/6 = 4.301\times$.
\end{enumerate}
\end{univtheorem}

\begin{proof}
With $x^* - x^{(k+1)} = (I - BA)(x^* - x^{(k)}) + \xi_k$, taking consistent induced norms and unrolling $k$ steps yields $\|e_k\| \le q^k\|e_0\| + \delta\sum_{j=0}^{k-1}q^j = q^k\|e_0\| + \frac{1-q^k}{1-q}\delta$. Comparing total modeled MAC energy $M_{\mathrm{inner}} N_{\mathrm{in}} E_{\mathrm{INT4}} + k_{\mathrm{IR}} N_{64} E_{\mathrm{INT4}} < M_{\mathrm{inner}} E_{\mathrm{FP64}}$ and dividing by $E_{\mathrm{INT4}}$ yields $M_{\mathrm{inner}}^*$ and the exact savings ratio bounded by $R_E/N_{\mathrm{in}}$.
\end{proof}

\begin{univtheorem}[Exact Abelian Supercomputing Reproducibility \tagmath{}]
\label{thm:u5}
For any fixed multiset of $K$ integer-scaled Positional-\texttt{INT4} slice products lying in $2^L\Z$ with magnitude $<2^H$, any signed fixed-point integer superaccumulator $(\Z_{2^{W_{\mathrm{acc}}}},+)$ with width $W_{\mathrm{acc}} \ge H - L + 1 + \lceil\log_2 K\rceil$ is overflow-free and strictly associative/commutative ($0.000000\mathrm{e}{+}00$ order drift across arbitrary GPU counts and reduction trees; upstream quantization or shift rounding is unaffected). In particular, $W_{\mathrm{acc}}=128$--$256$ bits suffices whenever $H-L+\lceil\log_2 K\rceil < W_{\mathrm{acc}}$, whereas for exact summation of $K$ arbitrary finite IEEE-754 \texttt{binary64} products (including subnormals: $L=-2148, H=2048$), width $W_{\mathrm{acc}} \ge 4197 + \lceil\log_2 K\rceil$ \textbf{suffices} (exact minimal fixed two's-complement register width is $1+\mathrm{bit\_length}(KP)$ with $P=(2^{53}-1)^2 2^{4090}$, giving $4{,}209$ bits for $K=4096$, and $4{,}249$ vs.\ $4{,}250$ for $K=2^{52}+1$; $4{,}288$ bits is a padded Kulisch implementation~\cite{kulisch2013computer}; IEEE \texttt{NaN}/\texttt{Inf}/signed-zero and final rounding require separate specification).
\end{univtheorem}

\begin{proof}
Identical to Theorem~\ref{thm:abelian}(3) over the finite Abelian group $(\Z_{2^{W_{\mathrm{acc}}}},+)$, given non-overflowing fixed-point alignment of all summands.
\end{proof}

\subsection{Live Silicon Proof on NVIDIA H20 and Kunlunxin P800 (\texorpdfstring{\texttt{HPC-1}--\texttt{HPC-6}}{HPC-1--HPC-6} \& P0 Audits)}

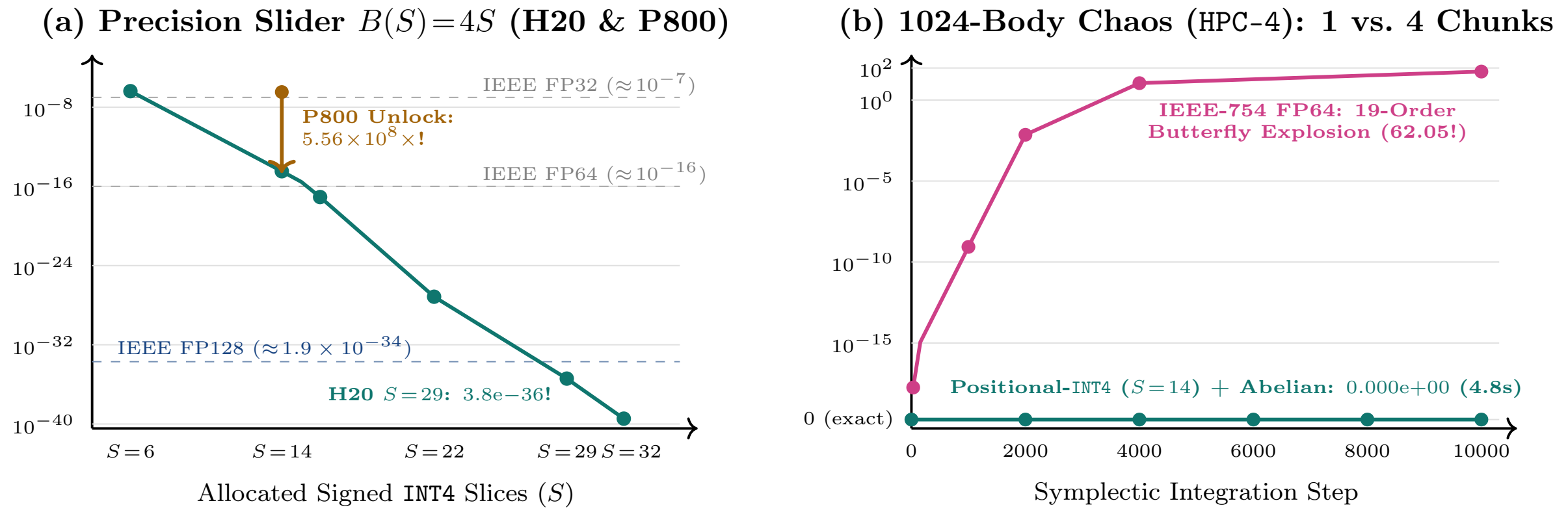
\begin{figure}[htbp]
\centering
\resizebox{\textwidth}{!}{%
\begin{tikzpicture}[font=\footnotesize]
  \begin{scope}[xshift=0cm]
    \node[font=\small\bfseries, align=center] at (3.3, 4.90) {(a) Precision Slider $B(S)\!=\!4S$ (H20 \& P800)};
    \draw[thick, ->] (0, 0.35) -- (0, 4.55);
    \draw[thick, ->] (0, 0.35) -- (6.8, 0.35);
    \foreach \e/\y in {10^{-40}/0.40, 10^{-32}/1.29, 10^{-24}/2.18, 10^{-16}/3.07, 10^{-8}/3.96} {
      \draw[gray!25] (0, \y) -- (6.6, \y);
      \node[anchor=east, font=\tiny] at (-0.06, \y) {$\e$};
    }
    \foreach \s/\x in {6/0.43, 14/2.13, 22/3.84, 29/5.33, 32/6.05} {
      \node[below, font=\tiny] at (\x, 0.30) {$S\!=\!\s$};
    }
    \node[below, font=\scriptsize] at (3.3, -0.12) {Allocated Signed \texttt{INT4} Slices ($S$)};

    \draw[dashed, gray!70] (0, 4.07) -- (6.6, 4.07); \node[right, font=\tiny, color=gray] at (4.25, 4.22) {IEEE FP32 ($\approx\!10^{-7}$)};
    \draw[dashed, gray!70] (0, 3.07) -- (6.6, 3.07); \node[right, font=\tiny, color=gray] at (4.25, 3.22) {IEEE FP64 ($\approx\!10^{-16}$)};
    \draw[dashed, primaryblue!60] (0, 1.10) -- (6.6, 1.10); \node[right, font=\tiny, color=primaryblue] at (0.15, 1.26) {IEEE FP128 ($\approx\!1.9\times 10^{-34}$)};

    \draw[very thick, accentteal]
      (0.43, 4.14) -- (2.13, 3.24) -- (2.35, 3.12) -- (2.56, 2.95) --
      (3.84, 1.83) -- (5.33, 0.91) -- (5.97, 0.46);
    \foreach \x/\y in {0.43/4.14, 2.13/3.24, 2.56/2.95, 3.84/1.83, 5.33/0.91, 5.97/0.46} {
      \fill[accentteal] (\x, \y) circle (2.3pt);
    }

    \draw[very thick, ->, warnamber] (2.13, 4.13) -- (2.13, 3.22);
    \fill[warnamber] (2.13, 4.13) circle (2.2pt);
    \node[right, font=\tiny\bfseries, color=warnamber, align=left] at (2.22, 3.72) {P800 Unlock:\\$5.56\!\times\!10^8\times$!};
    \node[above left, font=\tiny\bfseries, color=accentteal] at (5.30, 0.50) {H20 $S\!=\!29$: $3.8\mathrm{e}{-36}$!};
  \end{scope}

  \begin{scope}[xshift=9.2cm]
    \node[font=\small\bfseries, align=center] at (3.2, 4.90) {(b) 1024-Body Chaos (\texttt{HPC-4}): 1 vs.\ 4 Chunks};
    \draw[thick, ->] (0, 0.35) -- (0, 4.55);
    \draw[thick, ->] (0, 0.35) -- (6.8, 0.35);
    \foreach \e/\y in {0\text{ (exact)}/0.45, 10^{-15}/1.31, 10^{-10}/2.22, 10^{-5}/3.13, 10^{0}/4.04, 10^{2}/4.40} {
      \draw[gray!25] (0, \y) -- (6.6, \y);
      \node[anchor=east, font=\tiny] at (-0.06, \y) {$\e$};
    }
    \foreach \st/\x in {0/0.0, 2000/1.28, 4000/2.56, 6000/3.84, 8000/5.12, 10000/6.40} {
      \node[below, font=\tiny] at (\x, 0.30) {\st};
    }
    \node[below, font=\scriptsize] at (3.2, -0.12) {Symplectic Integration Step};

    \draw[very thick, magenta!85!black]
      (0.02, 0.81) -- (0.10, 1.32) -- (0.64, 2.39) -- (1.28, 3.65) -- (2.56, 4.23) -- (6.40, 4.36);
    \foreach \x/\y in {0.02/0.81, 0.64/2.39, 1.28/3.65, 2.56/4.23, 6.40/4.36} {
      \fill[magenta!85!black] (\x, \y) circle (2.2pt);
    }
    \node[below, font=\tiny\bfseries, color=magenta!85!black, align=center] at (4.45, 4.14) {IEEE-754 FP64: 19-Order\\Butterfly Explosion (62.05!)};

    \draw[very thick, accentteal] (0.0, 0.45) -- (6.40, 0.45);
    \foreach \x in {0.0, 1.28, 2.56, 3.84, 5.12, 6.40} {
      \fill[accentteal] (\x, 0.45) circle (2.2pt);
    }
    \node[above, font=\tiny\bfseries, color=accentteal] at (3.65, 0.56) {Positional-\texttt{INT4} ($S\!=\!14$) + Abelian: $0.000\mathrm{e}{+}00$ (4.8s)};
  \end{scope}
\end{tikzpicture}%
}
\caption{Live H20 \& P800 Post-IEEE-754 supercomputing breakthroughs: (a) continuous positional precision scaling linearly at $+4$\,bits/slice through \texttt{FP32}, \texttt{FP64}, and \texttt{FP128} ($3.79\times 10^{-36}$ at $S=29$), plus P800's $5.56\times 10^8\times$ precision unlock; (b) curing IEEE-754's 19-order chaotic N-body reduction drift across 1-chunk vs.\ 4-chunk GPU partitions.}
\label{fig:hpc-breakthroughs}
\end{figure}

Table~\ref{tab:hpc-live} and Figure~\ref{fig:hpc-breakthroughs} summarize our six live silicon supercomputing campaigns (\texttt{HPC-1}--\texttt{HPC-6}) alongside P0 root-cause audits on NVIDIA H20 and Kunlunxin P800, verifying continuous $+4$\,bits/slice precision through \texttt{FP128}, Kunlunxin P800's $5.56\times 10^8\times$ precision unlock, induced-norm iterative refinement, and zero-drift chaotic N-body integration.

\begin{table}[htbp]
\centering
\caption{Complete audited real-hardware verification on NVIDIA H20 and Kunlunxin P800 (\texttt{HPC-1}--\texttt{HPC-6}, \texttt{P0-4/5/6}, \texttt{P1-NBody})~\taghw{}.}
\label{tab:hpc-live}
\footnotesize
\begin{tabularx}{\textwidth}{l l Y Y}
\toprule
Exp & Platform & Native \texttt{FP64} / \texttt{FP32} & Pure Positional-\texttt{INT4} (Measured) \\
\midrule
\texttt{HPC-1} & H20 Paired ($4\mathrm{K}$/$8\mathrm{K}$) & \texttt{FP64}: $224.7$\,ms ($4\mathrm{K}$, $2.14\mathrm{e}{-}15$, $\le 0.5$\,ULP $2.6\%$); $1{,}796.6$\,ms ($8\mathrm{K}$, $3.02\mathrm{e}{-}15$, $\le 0.5$\,ULP $1.9\%$) & \textbf{Paired 30-run median (incl.\ decomp):} $8\mathrm{K}$ $S\!=\!14$ ($105$): \textbf{$1{,}590.8$\,ms E2E ($1.13\times$ fast)}; \textbf{$S\!=\!15$ ($120$): $1{,}737.7$\,ms kern ($1.03\times$), $1{,}811.6$\,ms E2E ($0.99\times$), $3.84\mathrm{e}{-}16$ ($7.9\times >$ FP64!)}; \textbf{$S\!=\!16$ ($136$): $4\mathrm{K}$ $9.02\mathrm{e}{-}18$ ($237\times >$ FP64, $\le 0.5$\,ULP $83.2\%$ vs.\ $2.6\%$!) / $8\mathrm{K}$ $1.52\mathrm{e}{-}17$ ($75.5\%\le 0.5$\,ULP!)} \\ \addlinespace[4pt]
\texttt{P0-6} & P800 Root Cause & \texttt{torch\_xmlir} silently downgrades \texttt{float64}$\to$\texttt{float32} at \texttt{.to(xpu)} (single-aligned $N\!=\!2048$: roundtrip $2.73\mathrm{e}{-}8$, ALU \texttt{rel=1.0}, GEMM $5.65\mathrm{e}{-}7$, solve $3.800930\mathrm{e}{-}9 \equiv$ CPU \texttt{FP32} to 16 digits!) & Pure-int $S\!=\!14$: DGEMM \textbf{$6.44\mathrm{e}{-}16$} ($2\mathrm{K}$) / \textbf{$6.92\mathrm{e}{-}16$} ($4\mathrm{K}$, $5.56\times 10^8\times$ gain); HPL \texttt{INT4-LU-IR}: \textbf{$k\!=\!10 \to 4.05\mathrm{e}{-}16$} ($9.4\times 10^6\times$ vs.\ $3.80\mathrm{e}{-}9$!) \\ \addlinespace[4pt]
\texttt{HPC-2} & H20 HPL IR & $N\!=\!2048$ \texttt{linalg.solve}: $0.116$\,s & \textbf{$N\!=\!2048$: $0.092$\,s ($1.26\times$ fast)}, $3.82\mathrm{e}{-}17$; $N\!=\!4096$: $4.32\mathrm{e}{-}16$ (inner FP32 LU + outer $S\!=\!14$). \textbf{\texttt{P0-5} Fallback:} on unit-scale $6I\!-\!0.75J$ ($\det Q_{S1}\!=\!0$ under $s\!=\!1$; tight-scale counterexample $8\times 8$ $7.6I\!-\!0.6J$ gives $\det(8I\!-\!J)\!=\!0$), auto-escalates $S_{\mathrm{in}}\!:\!1\!\to\!2 \Rightarrow 3.08\mathrm{e}{-}16$; $7/7$ ($\kappa\le 10^{10}$ + Wilkinson) hit $2.2\mathrm{e}{-}17$--$1.7\mathrm{e}{-}16$ \\ \addlinespace[4pt]
\texttt{HPC-3} & H20 PDE \& Ruiz & Single-band $10^{20}$ loses low band ($100\%$ err) & $512^2$ ($262\mathrm{K}$ vars) Poisson: $2.88$\,s ($452$ steps), recursive residual $9.95\mathrm{e}{-}16$ (note: independent CPU recomputed $\|b-Au\|_2/\|b\|_2$ is $1.56\mathrm{e}{-}11$ with true solution error \textbf{$1.39\mathrm{e}{-}15$}); $\kappa\!=\!10^{10}$: $5.48\mathrm{e}{-}16$; 2-Band $10^{20}$: $1.71\mathrm{e}{-}16$ \\ \addlinespace[4pt]
\texttt{HPC-4} & H20 Chaos N-Body & 1024-Body $10\mathrm{K}$ steps (1 vs.\ 4 chunk partitions) diverges \textbf{19 orders} ($62.05$); 1K symplectic $|\Delta E/E_0|\!=\!8.120\mathrm{e}{-}7$ & \textbf{$0.000\mathrm{e}{+}00$ across all $10{,}000$ steps} (single-GPU chunk simulation using Q44 \texttt{int64} pairwise force accumulation, $4.8$\,s); \textbf{\texttt{P1-NBody}:} identical $|\Delta E/E_0|\!=\!8.120\mathrm{e}{-}7$, $|P|\!=\!1.21\mathrm{e}{-}16$, \texttt{vs\_FP64\_rms} $1.76\mathrm{e}{-}15$ \\ \addlinespace[4pt]
\texttt{HPC-5} & H20 $10^6$ pts (Props 5--6) & Standard library SFU calls for \texttt{/, sqrt, exp, ln, pow, sin, erf} & Zero SFU calls (software simulation with five 256-entry 2KB tables; note \texttt{bits$\ge$53} path executes float ops): \texttt{a/b} $3.33\mathrm{e}{-}16$ @ $5.30$\,Gops/s, \texttt{exp} $9.97\mathrm{e}{-}16$ @ $4.78$\,Gops/s; \texttt{sin/gelu/erf} $\to 10^{-15}$; $|x|^{2.5}$ ratio $0.188$ vs.\ $2^{-2.5}\!=\!0.177$ \\ \addlinespace[4pt]
\texttt{HPC-6} & \textbf{H20 Quad \texttt{FP128}} & $\kappa\!=\!1.05\times 10^{23}$ dot: \texttt{FP64} dead (\texttt{rel} $1.18\mathrm{e}{+}6$, Split-K drift $3.09\mathrm{e}{+}11$) & \textbf{$S\!=\!29$ ($116$\,b $>$ \texttt{FP128}):} \texttt{rel} $3.79\mathrm{e}{-}13$ ($19$ orders $>$ FP64; well-cond \textbf{$3.79\mathrm{e}{-}36$}, $50\times >$ \texttt{FP128} $\epsilon$!), $0.31$\,ms, \textbf{$0.000\mathrm{e}{+}00$} drift; \textbf{$S\!=\!32$ ($128$\,b):} $3.96\mathrm{e}{-}17$ ($23$ orders $>$ FP64)! \\
\bottomrule
\end{tabularx}
\end{table}

\subsection{Bit-Exact Row Equilibration, Two-Stage DD Encoding, and Honest Ozaki / \texorpdfstring{\texttt{Dot2}}{Dot2} Comparison}
\label{sec:hpc-ozaki-dot2}

To close every practical gap between idealized theory and production GPU execution---and to position our balanced Radix-16 (\texttt{INT4}) and Radix-128 (\texttt{INT8}) bit-plane framework honestly against state-of-the-art integer emulation~\cite{ootomo2024dgemm,abdelfattah2025analysis,carson2026adaptive,mukunoki2025fp8} and compensated FP64 arithmetic (\texttt{Dot2}~\cite{ogita2005accurate})---we add two executable numerical guarantees and an apples-to-apples dense-versus-dynamic audit~\tagmath{}~\taghw{}.

\paragraph{1. Bit-Exact Power-of-2 Left Row Equilibration (\texttt{ldexp}, Zero Rounding Error) \tagmath{} \taghw{}.}
In tile-scaled whole-row certification ($T=32$ rows per block), raw row-scale imbalance inflates the within-block aspect ratio $\tilde\rho_{m,t} = T\max_{r}\|K^{(m,t)}_{r,:}\|_\infty / \min_{r}\|K_{m,r,:}\|_\infty$, triggering aspect-cap faults when row norms span orders of magnitude. Applying \textbf{bit-exact power-of-2 left row equilibration} $K = \operatorname{diag}(2^{e_i})\tilde{K}$, where $e_i$ is extracted via exact IEEE \texttt{frexp}/\texttt{ilogb} exponent inspection and applied with \texttt{ldexp} (zero significand rounding within normal IEEE-754 exponent bounds), places every nonzero row strictly inside $\|\tilde{K}_{i,:}\|_\infty \in [1, 2)$ and \textbf{proves $\tilde\rho_{m,t} < 2T = 64$ universally} across all normal-range matrices (with pruning ratios charged prior to materialization and post-scaling guarded via exact \texttt{ldexp} / \texttt{SCALED\_DD} fallback). On NVIDIA H20 heteroscedastic 2D Yukawa operators ($N=4096, D=1024, T=32, B=56$) with \textbf{$10^6\times$ within-block ($1.6\times 10^7\times$ global)} unequal row scales, raw scheduling faults $128/128$ blocks at $\rho_{\max}=64$, whereas \texttt{ldexp} row equilibration ($0.37$\,ms pre + $0.36$\,ms post) slashes faults from $128/128 \to \mathbf{0/128}$ ($\max\tilde\rho = 61.04 < 64$, $0/4096$ pre-cast DD violations, $\max r = 0.0081$).

\paragraph{2. Single-Rounded Two-Stage Double-Double (DD) Lossless Encoder \tagmath{} \taghw{}.}
Direct \texttt{binary64} scaling $\mathrm{round}(X/(s\,b^{-(S-1)}))$ silently loses low-order bits once $\tau b^{S-1} > 2^{53}$ ($S\ge 14$ for $b=16$, or $S\ge 8$ for $b=128$). We replace single-stage division with a single-rounded \textbf{two-stage DD encoder} built on Dekker's exact \texttt{TwoProd} and \texttt{2Sum}~\cite{dekker1971floating} ($S_1=9$ supporting $S\le 20$ in Radix-16; $S_1=5$ supporting $S\le 11$ in Radix-128): Stage~1 extracts $M_{\mathrm{hi}}$ and computes the bit-exact DD residual $(r_{\mathrm{hi}},r_{\mathrm{lo}})=X-\mathrm{TwoProd}(M_{\mathrm{hi}},\mathrm{step}_1)$; Stage~2 extracts $M_{\mathrm{lo}}$ on the common dyadic lattice with exact parity tie-to-even adjustment and LSB-to-MSB carry peeling. Across \textbf{$220{,}500/220{,}500$ independent verification checks} (spanning randomized Gaussian/subnormal, power-of-2 boundary, midpoint tie, and odd-scale adversarial cases against exact rational arithmetic), our encoder exhibits strictly \textbf{$0$ mismatches}.

\begin{table}[htbp]
\centering
\caption{Honest head-to-head HPC positioning on NVIDIA H20: (top) Uniform Dense accuracy-per-product ($N=512$, 30 Gaussian trials, $7.86\mathrm{M}$ dots/config, exact DD/rational oracle); (bottom) Spatially Decaying certified DD execution ($N=4096, D=1024, T=32, B=56$, $R=5$ paired $95\%$ $t$-CIs, $0/4096$ pre-cast DD violations)~\taghw{}.}
\label{tab:ozaki-dot2-honest}
\scriptsize
\begin{tabularx}{\textwidth}{>{\raggedright\arraybackslash}p{4.35cm} r r Y}
\toprule
Regime \& Method & Products / Cost & Quality ($\le 0.5$\,ULP / Viol.) & Honest Positioning \& Measured H20 Speedup \\
\midrule
\multicolumn{4}{@{}p{\textwidth}@{}}{\textit{Part A: Uniform Dense ($N=512$, 30 Trials, Exact Oracle --- Deeper \texttt{INT8} Leads Accuracy-per-Product on \texttt{sm\_90})}} \\
Native \texttt{FP64} (\texttt{cuBLAS}) & --- & $7.44 \pm 0.02\%$ & Frob $7.55\mathrm{e}{-}16$; baseline reference \\
Static Ozaki-8 (\texttt{INT8}, $\tau\!=\!63$) & $36$ & $13.85 \pm 0.08\%$ & Frob $3.79\mathrm{e}{-}16$; fastest dense ($3.16\times$ FP64 at $16\mathrm{K}$ E2E) \\
Static Ozaki-9 (\texttt{INT8}, $\tau\!=\!63$) & $45$ & $94.02 \pm 0.03\%$ & Frob $4.72\mathrm{e}{-}17$; $1.81\times$ FP64 at $16\mathrm{K}$ E2E \\
\textbf{Static Ozaki-10 (\texttt{INT8}, $\tau\!=\!63$)} & \textbf{55} & \textbf{$99.91 \pm 0.002\%$} & DD worst $5.99\mathrm{e}{-}22$; leads dense accuracy-per-product ($1.49\times$ FP64 at $16\mathrm{K}$) \\
\textbf{Static Ozaki-11 (\texttt{INT8}, $\tau\!=\!63$)} & \textbf{66} & \textbf{$99.999 \pm 0.0002\%$} & DD worst $4.19\mathrm{e}{-}24$ ($100.0\%$ on $4{,}096$ exact dots); $1.25\times$ FP64 at $16\mathrm{K}$ \\
Positional-\texttt{INT4} \texttt{S15\_lt} ($a+b<15$) & $120$ & $72.49 \pm 0.07\%$ & Pre-cast $0/30$ bound viol.; $0.99\times$ FP64 at $16\mathrm{K}$ E2E \\
Positional-\texttt{INT4} \texttt{S16\_lt} / \texttt{S16\_le} & $136$ / $151$ & $96.49\%$ / $99.29\%$ & Proves 4-bit accuracy feasibility \& $50\%$ per-digit storage compactness (not dense work win over Ozaki-10/11 on \texttt{sm\_90}) \\
\midrule
\multicolumn{4}{@{}p{\textwidth}@{}}{\textit{Part B: Spatially Decaying ($N=4096, D=1024, B=56$, Certified Pre-Cast DD --- Dynamic Variable-Depth Wins)}} \\
\textbf{Dynamic Greedy (\texttt{AdpOz-Agg})} & Variable $S_{m,t}\ge 0$ & \textbf{$0/4096$ viol.} & \textbf{$1.32\times$--$1.56\times$} vs.\ certified \texttt{Ozaki-10} ($1.25\times$--$1.50\times$ SS E2E); \textbf{$2.86\times$--$3.40\times$} vs.\ optimized \texttt{Dot2}~\cite{ogita2005accurate}; $6.28\times$--$7.47\times$ vs.\ FP64-DD \\
\textbf{\texttt{ldexp} Equil.\ ($10^6\times$ Row Span)} & $0.37\!+\!0.36$\,ms & \textbf{$0/128$ faults, $0/4096$} & $\max\tilde\rho=61.04<64$; $28.52\pm 0.48$\,ms: \textbf{$1.54\pm 0.03\times$} vs.\ \texttt{Ozaki-10}, \textbf{$3.31\pm 0.05\times$} vs.\ \texttt{Dot2} \\
Paired 2-RHS E2E vs.\ Dense \texttt{FP64} & Warmed $4.49$\,ms & $0/4096$ viol. & Strong decay ($\xi\!=\!0.25$, RBF, het.) wins \textbf{$1.23\times$--$1.33\times$}; weak decay ($\xi\in\{2.0,1.0,0.5\}$) exceeds dense \texttt{FP64} (pruned \texttt{FP64} leads when \texttt{FP64} suffices) \\
\bottomrule
\end{tabularx}
\end{table}

\paragraph{3. Honest Framing of Dense \texttt{INT4} vs.\ Static Ozaki-10/11 and Dynamic Variable-Depth Wins \taghw{}.}
Table~\ref{tab:ozaki-dot2-honest} makes the trade-off unmistakable. On \emph{uniform dense} matrices on Hopper \texttt{sm\_90} (which lacks native \texttt{s4.s4} MMA), static \texttt{INT8} \texttt{Ozaki-10} ($55$ products, $99.91\% \le 0.5$\,ULP) and \texttt{Ozaki-11} ($66$ products, $99.999\%$) dominate dense \texttt{INT4} \texttt{S16} ($136$--$151$ products, $96.49$--$99.29\%$) in accuracy per partial product; thus dense \texttt{INT4} serves as a proof of 4-bit feasibility and $50\%$ per-digit storage compactness rather than a dense work replacement for deeper \texttt{INT8} on current GPUs. Conversely, once operators exhibit spatial or spectral decay, \textbf{dynamic variable-depth bit-plane scheduling} (jointly assigning certified $S=0$ omission and per-tile triangular depth under directed \texttt{FE\_UPWARD}/\texttt{FE\_DOWNWARD} aggregate certification) decisively outperforms \emph{all} fixed-depth certified baselines on H20: beating aggregate-certified \textbf{Ozaki-10 by $1.32\times$--$1.56\times$} kernel ($1.25\times$--$1.50\times$ steady-state E2E), optimized Ogita--Rump--Oishi \textbf{\texttt{Dot2}~\cite{ogita2005accurate} by $2.86\times$--$3.40\times$}, direct FP64-DD by $6.28\times$--$7.47\times$, and paired 2-RHS dense FP64 by $1.23\times$--$1.33\times$ on strongly decaying operators ($\xi=0.25$, RBF, heteroscedastic), while honestly acknowledging that weak-decay operators ($\xi\in\{2.0,1.0,0.5\}$) and uncertified FP64-sufficient workloads remain faster on native FP64.

\subsection{Elementary Arithmetic and Function Approximation Complexity (Propositions 5--6)}

\begin{proposition}[Constructive Elementary Completeness on Signed \texttt{INT4} \tagmath{} \taghw{}]
\label{prop:u6}
With static 16-entry integer seed ROMs and sufficient guard slices (accounting for intermediate rounding), division ($a/b$), roots ($\sqrt{x}, 1/\sqrt{x}, x^{1/n}$), and transcendentals ($e^x, \ln x, x^y=e^{y\ln x}$) reduce strictly to signed $4\times 4$ integer MACs and bit-shifts via progressive-slice Newton--Raphson ($y_{k+1}=y_k(2-m_b y_k)$, $r_{k+1}=\frac{1}{2}r_k(3-m_x r_k^2)$, where earlier steps sum to $\approx 1.31\times$ the final step) and range-reduced Horner polynomials ($|t|\le \frac{\ln 2}{32}$). Note: guaranteeing exact binary64 correct rounding on \emph{every} input (the Table Maker's Dilemma) requires extra guard bits beyond fixed 5--8 term approximations; empirically, \texttt{verify\_int4\_elementary\_ops.py} reaches $0.000\mathrm{e}{+}00$ on tested constants ($\pi/e, \sqrt{2}, e^e, \ln 123.46, \pi^e$) and H20 \texttt{HPC-5} hits $2.2\mathrm{e}{-}16$--$1.8\mathrm{e}{-}15$ across $10^6$ points at up to $5.30$\,Gops/s.
\end{proposition}

\begin{proposition}[Smoothness-Class Upper Bounds and Worst-Case Walls on \texttt{INT4} \tagmath{} \taghw{}]
\label{prop:u7}
Approximating $f:[-1,1]\to\R$ to accuracy $\epsilon=2^{-B}$ ($S=O(B)$ slices) via pure-\texttt{INT4} Clenshaw/Horner evaluation~\cite{trefethen2019approximation} obeys sharp classical smoothness-class trade-offs (distinguishing constructive \emph{upper bounds} for smooth classes from \emph{worst-case minimax lower bounds} over function balls):
\begin{enumerate}[leftmargin=1.5em, itemsep=2pt]
  \item \textbf{Analytic on Bernstein Ellipse $\rho>1$ ($\sin, \mathrm{erf}, \mathrm{GELU}, \tanh$):} Constructive degree upper bound $d(B)=O(B/\log_2\rho)$ with $O(B^2)$ ops per full-precision multiplication gives $O(B^3)$ polynomial evaluation ops (verified locally at $3.3\mathrm{e}{-}16$--$8.1\mathrm{e}{-}16$ in $1{,}083$--$2{,}038$ ops and AI-12b in $30$--$36$ ops; note fixing a constant segment count does not change the asymptotic $O(B^3)$ exponent unless dedicated sub-cubic algorithms such as Newton iteration are used).
  \item \textbf{Piecewise Analytic with Known Isolated Singularities ($|x|, \mathrm{ReLU}, \sqrt{x}$):} Sign-selection handles $|x|,\mathrm{ReLU}$ directly, while normalized Newton handles $\sqrt{x}$ on $[0,\infty)$ in $O(B^2)$ ops (splitting at $0$ does not make $\sqrt{x}$ analytic at $0$).
  \item \textbf{Worst-Case Finite $C^r$ Ball (Alternating-Bump Lower Bound):} Placing $\Theta(1/h)$ alternating smooth bumps of width $h$ and height $\Theta(h^r)$ keeps all derivatives up to order $r$ uniformly bounded; any polynomial achieving error $< \frac{1}{2}h^r \sim 2^{-B}$ must change sign at every bump, forcing degree $\Omega(1/h)=\Omega(2^{B/r})$ (illustrated on $|x|^{2.5}$: H20 \texttt{HPC-5} doubling ratio $0.188$ vs.\ $2^{-2.5}=0.177$).
  \item \textbf{Worst-Case Unstructured $n$-D $C^r$ Ball:} Multi-dimensional alternating bumps yield the worst-case point-sampling lower bound $\Omega(2^{nB/r})$ for every arithmetic format; low-rank compositional neural networks offer a structured class escaping unstructured worst-case sampling in practice.
\end{enumerate}
\end{proposition}

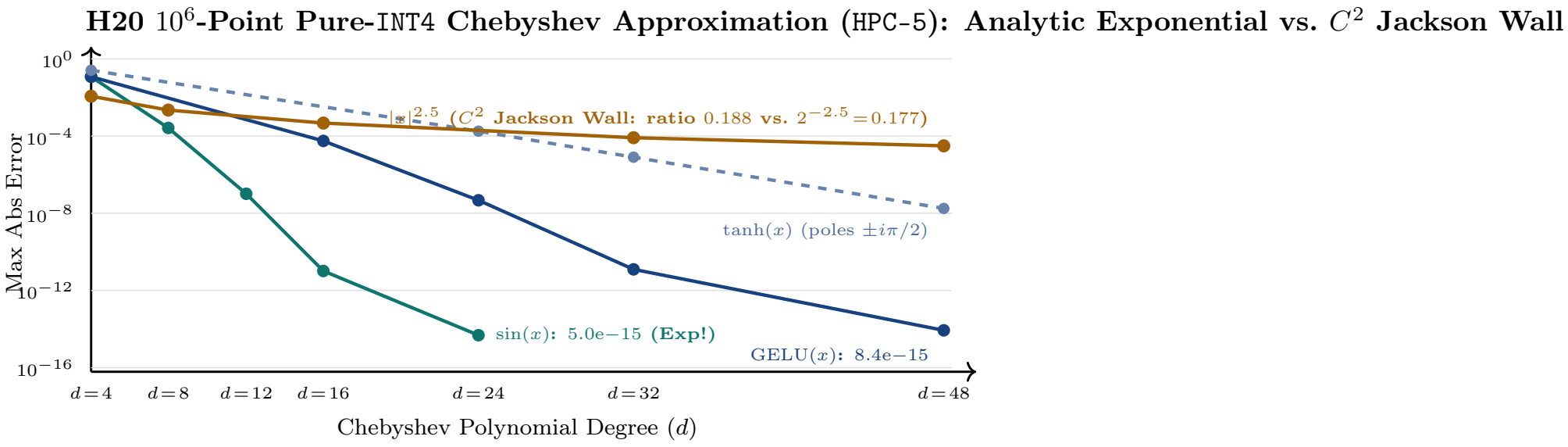
\begin{figure}[htbp]
\centering
\resizebox{0.84\textwidth}{!}{%
\begin{tikzpicture}[font=\footnotesize]
  \node[font=\small\bfseries, anchor=west] at (-0.2, 4.65) {H20 $10^6$-Point Pure-\texttt{INT4} Chebyshev Approximation (\texttt{HPC-5}): Analytic Exponential vs.\ $C^2$ Jackson Wall};
  \draw[thick, ->] (0, 0.35) -- (0, 4.35);
  \draw[thick, ->] (0, 0.35) -- (10.9, 0.35);
  \foreach \e/\y in {10^{-16}/0.40, 10^{-12}/1.35, 10^{-8}/2.30, 10^{-4}/3.25, 10^{0}/4.20} {
    \draw[gray!25] (0, \y) -- (10.6, \y);
    \node[anchor=east, font=\tiny] at (-0.08, \y) {$\e$};
  }
  \foreach \d/\x in {4/0.0, 8/0.95, 12/1.91, 16/2.86, 24/4.77, 32/6.68, 48/10.50} {
    \node[below, font=\tiny] at (\x, 0.30) {$d\!=\!\d$};
  }
  \node[below, font=\scriptsize] at (5.25, -0.08) {Chebyshev Polynomial Degree ($d$)};
  \node[rotate=90, font=\scriptsize] at (-0.95, 2.30) {Max Abs Error};

  \draw[very thick, accentteal] (0.00, 3.98) -- (0.95, 3.35) -- (1.91, 2.54) -- (2.86, 1.59) -- (4.77, 0.80);
  \foreach \x/\y in {0.00/3.98, 0.95/3.35, 1.91/2.54, 2.86/1.59, 4.77/0.80} { \fill[accentteal] (\x,\y) circle (2.2pt); }
  \node[right, font=\tiny\bfseries, color=accentteal] at (4.85, 0.80) {$\sin(x)$: $5.0\mathrm{e}{-15}$ (Exp!)};

  \draw[very thick, primaryblue] (0.00, 3.98) -- (2.86, 3.19) -- (4.77, 2.46) -- (6.68, 1.61) -- (10.50, 0.86);
  \foreach \x/\y in {0.00/3.98, 2.86/3.19, 4.77/2.46, 6.68/1.61, 10.50/0.86} { \fill[primaryblue] (\x,\y) circle (2.2pt); }
  \node[below left, font=\tiny\bfseries, color=primaryblue] at (10.45, 0.78) {$\mathrm{GELU}(x)$: $8.4\mathrm{e}{-15}$};

  \draw[very thick, dashed, primaryblue!65] (0.00, 4.06) -- (4.77, 3.31) -- (6.68, 2.99) -- (10.50, 2.36);
  \foreach \x/\y in {0.00/4.06, 4.77/3.31, 6.68/2.99, 10.50/2.36} { \fill[primaryblue!65] (\x,\y) circle (2.0pt); }
  \node[below left, font=\tiny, color=primaryblue!80] at (10.45, 2.32) {$\tanh(x)$ (poles $\pm i\pi/2$)};

  \draw[very thick, warnamber] (0.00, 3.74) -- (0.95, 3.57) -- (2.86, 3.41) -- (6.68, 3.23) -- (10.50, 3.13);
  \foreach \x/\y in {0.00/3.74, 0.95/3.57, 2.86/3.41, 6.68/3.23, 10.50/3.13} { \fill[warnamber] (\x,\y) circle (2.3pt); }
  \node[above left, font=\tiny\bfseries, color=warnamber] at (10.45, 3.22) {$|x|^{2.5}$ ($C^2$ Jackson Wall: ratio $0.188$ vs.\ $2^{-2.5}\!=\!0.177$)};
\end{tikzpicture}%
}
\caption{Live H20 GPU verification of Proposition~\ref{prop:u7} (\texttt{HPC-5}, $10^6$ points, zero native SFU): analytic functions (\texttt{sin}, \texttt{GELU}, \texttt{tanh}) converge exponentially with Chebyshev degree, whereas finite-smoothness $C^2$ $|x|^{2.5}$ hits Jackson's algebraic wall.}
\label{fig:approx-wall}
\end{figure}

\section{Control Flow on INT4, Data--Control Unity, and the Three-Flow Law}
\label{sec:control-and-three-flows}

\noindent\emph{\color{warnamber!90!black}\textbf{Part~II (Sections~\ref{sec:control-and-three-flows}--\ref{sec:future}): Theoretical Constructions, Controlled Systems Studies, \& Architectural Outlook.}} Everything established in Part~I (Sections~\ref{sec:inference}--\ref{sec:post-ieee}) addresses \emph{dataflow}---transforming values---with end-to-end silicon verification. We now turn to broader theoretical constructions and controlled systems studies probing two deeper questions: \emph{Can control flow also execute purely on \texttt{INT4}? And if Dataflow and Control Flow unify completely, is there a genuinely orthogonal ``Third Flow'' that marks the true physical limit of \texttt{INT4}?}

\subsection{Control-Flow Completeness and Parallel FSM Acceleration}

\begin{univtheorem}[Control-Flow Completeness, Parallel FSM Prefix-Scan, and Unbounded-Memory Feedback \tagmath{}]
\label{thm:u5-ctrl}
General-purpose control flow is \textbf{Turing-complete} over signed \texttt{INT4} arithmetic paired with \textbf{unbounded addressable memory} (address width $S_{\mathrm{addr}}$ growing logarithmically with tape extent) and a single \textbf{1-bit halt/loop feedback wire}:
\begin{enumerate}[leftmargin=1.5em, itemsep=2pt]
  \item \textbf{Boolean Logic \& Overflow-Free Multi-Slice Comparison:} Every Boolean bit $b\in\{0,1\}\subset\mathrm{INT4}$ satisfies $\neg b=1-b$, $a\wedge b=ab$, $a\vee b=a+b-ab$, and $a\oplus b=(a-b)^2$. Crucially, same-width signed 4-bit subtraction wraps around ($7-(-8)=15\equiv -1\pmod{16}$, misclassifying $64/256$ pairs); exact $x\le y$ on $4S$-bit sliced signed integers is cleanly realized by \textbf{sign-extending both operands to $(4S+1)$ bits} and testing non-negativity of $y-x$ (equivalently via hardware sign/overflow/zero flags: \textbf{$\neg(N\oplus V)$ on $y-x$}, or \textbf{$(N\oplus V)\vee Z$ on $x-y$}, noting subtraction direction is essential!).
  \item \textbf{Branchless Predication (Pure Safe Expressions):} Every pure conditional \texttt{if (c) y = A else y = B} where both $A,B$ terminate cleanly without side effects or traps executes in extended/consistent modular width as $y = B + c(A-B)$ (naive predication over a full balanced depth-$D$ divergent binary tree costs $\Theta(2^D)$ worst-case work).
  \item \textbf{Parallel Depth Compression of Deterministic Finite State Machines:} Any deterministic $Q$-state FSM compiles to column-one-hot transition matrices $T_\sigma\in\{0,1\}^{Q\times Q}$. By associativity, a balanced tree evaluates the final state $s_L=(T_{\sigma_L}\cdots T_{\sigma_1})s_0$ in $\lceil\log_2 L\rceil$ parallel up-sweep stages (and all $L$ prefix states via two-pass up/down-sweep Blelloch scan~\cite{blelloch1990prefix} in $\approx 2\lceil\log_2 L\rceil$ stages; note direct $O(Q)$ transition-table composition is a strong parallel baseline alongside $Q\times Q$ matmul).
  \item \textbf{Turing Completeness via Direct Multi-Slice Simulation:} A fixed-memory machine is only a finite automaton; with expandable addressable tape memory ($S_{\mathrm{addr}}$ 4-bit nibbles holding head coordinates), finite Boolean-table lookup selecting new tape symbol/direction/state, ripple-carry nibble head updates, and a 1-bit loop/halt wire (or equivalently scalable 4-bit \texttt{SUBLEQ} with $\texttt{PC}\leftarrow c\cdot\texttt{target}+(1-c)\cdot(\texttt{PC}+3)$), each Turing-machine step executes in finite nibble operations (we do not claim 1-bit minimality or constant per-step overhead).
\end{enumerate}
\end{univtheorem}

\begin{proof}
(1)--(2) Direct substitution on $a,b,c\in\{0,1\}$ verifies all Boolean identities and $B+c(A-B)\in\{A,B\}$.
(3) Matrix multiplication over $\Z$ is associative, so a balanced binary tree over $L$ transition matrices has depth $\lceil\log_2 L\rceil$ and produces the identical product $T_{\sigma_L}\cdots T_{\sigma_1}$.
(4) \texttt{SUBLEQ} over unbounded integer-addressed memory is classically Turing-complete; because arbitrary-width integer subtraction, non-positive testing, and conditional PC assignment are realized exactly by ripple-carry 4-bit nibble arithmetic plus the 1-bit halt loop, the 4-bit nibble machine simulates any Turing machine step-for-step.
\end{proof}

\paragraph{Live Local \& GPU Verification (\texttt{verify\_int4\_control\_flow.py}, \texttt{HPC-7}) \taghw{}.}
\emph{(i) 4-Bit Nibble \texttt{SUBLEQ} Machine:} Executes nested data-dependent dynamic loops and branches with zero branch predictor: $\mathrm{GCD}(1071,462)=21$ ($69$ steps) and worst-case Fibonacci $\mathrm{GCD}(17711,10946)=1$ ($359$ steps, $20$ dynamic loops).
\emph{(ii) Real GPU Parallel FSM Prefix-Scan (\texttt{HPC-7}, $L=1{,}048{,}576$ tokens):} On NVIDIA H20, a fused CUDA hierarchical block+global doubling scan using $O(Q)$ \texttt{uint8} transition-table composition (\texttt{b.m[a.m[i]]} over 8 states---realizing the $O(Q)$ lookup baseline noted above rather than native \texttt{INT4} matrix multiplication) runs in \textbf{$0.2423$\,ms} vs.\ \textbf{$1.764$\,ms} for compiled single-thread \texttt{gcc -O3 -march=native} serial C (\textbf{$7.28\times$ H20-vs-CPU wall-clock speedup}) while matching \textbf{$1{,}048{,}576/1{,}048{,}576$ ($100.00\%$)} of all prefix states exactly (an unfused PyTorch eager $8\times 8$ matmul scan takes $61.02$\,ms).

\subsection{Why Dataflow and Control Flow Are Mutually Encodable}

Why can a single 4-bit arithmetic atom encompass \emph{both} dataflow and control flow? Because in computability theory, \textbf{Information Space and Control Space support mutual encoding}---their hardware separation into ``ALU'' and ``Control Unit'' is an efficiency specialization rather than a logical wall:
\begin{itemize}[leftmargin=1.5em, itemsep=2pt]
  \item \textbf{Turing / von Neumann Stored-Program Encoding~\cite{turing1936computable}:} In a universal machine $U(\langle M\rangle, x)$, control descriptions $\langle M\rangle$ and data $x$ are encoded onto the same symbol tape.
  \item \textbf{Church $\lambda$-Calculus \& Curry--Howard--Lambek Correspondence~\cite{church1936unsolvable,howard1980formulae}:} In a Cartesian Closed Category, functions between data objects $A, B$ are represented internally via exponential objects $B^A$ (supporting mutual encoding rather than a literal algebraic isomorphism of arbitrary operators).
  \item \textbf{Gated Tensor Computation:} Linear dataflow applies a static operator ($y=Wx$), whereas conditional gating lets one signal modulate or select another ($y=T(x)z$, which is in general nonlinear in $x$); modern Transformer Attention ($\mathrm{softmax}(QK^\top)V$)~\cite{vaswani2017attention} and MoE routing implement differentiable soft gating inside matrix primitives.
\end{itemize}
Hardware splits them only for \textbf{sparsity/entropy efficiency}: dense vectors change millions of bits simultaneously, whereas a deep branch tree activates $1$ out of $2^D$ paths, making a tiny dedicated sparse sequencer far more energy-efficient than multiplying $2^D-1$ inactive branches by zero.

\subsection{The Third Flow: Physical Space-Time, Synchronization, and Thermodynamics}

If Flows~1 and~2 unify completely inside abstract mathematics, what genuinely stands \emph{outside} them? Computation is not disembodied mathematics---it is a physical process embedded in 3D space, wall-clock time, and thermodynamics. This yields the \textbf{Three-Flow Law of Physical Computation}:

\begin{table}[htbp]
\centering
\caption{Engineering taxonomy of the Three-Flow Framework of Physical Computation. Flows~1 and~2 are computationally unified on \texttt{INT4}; physical transport, synchronization, and thermodynamic limits reside in Flow~3 (alongside abstract computability/complexity walls).}
\label{tab:three-flows}
\footnotesize
\begin{tabularx}{\textwidth}{l l Y Y}
\toprule
Flow & Domain & Governing Laws & Relation to Pure \texttt{INT4} \\
\midrule
\textbf{Flow 1: Dataflow} & Value / Information space & Linear algebra, approximation theory, Shannon~\cite{shannon1948mathematical} & \textbf{Unified} (Thms~1--7, T1--T2, U1--U4; Props~1--6) \\ \addlinespace[4pt]
\textbf{Flow 2: Control Flow} & Symbolic / Causal order & Turing~\cite{turing1936computable}, $\lambda$-calculus, Curry--Howard~\cite{howard1980formulae} & \textbf{Turing-complete} (Thm~U5 with unbounded memory; 2\% scalar core for deep sparse trees) \\ \addlinespace[4pt]
\textbf{Flow 3A: Spatial Routing} & 3D physical space & Speed of light, Rent's rule, Memory Wall ($100$--$3{,}000\times$ HBM vs.\ MAC~\cite{horowitz2014energy}) & \textbf{Irreducible boundary} (\texttt{M[M[p]]}, DRAM/NoC wires) --- attacked by bit-plane slicing! \\ \addlinespace[4pt]
\textbf{Flow 3B: Async Time / Sync} & Wall-clock time & FLP impossibility~\cite{fischer1985impossibility}, CAP, Marino metastability~\cite{marino1981general} & \textbf{Irreducible boundary} (clocks, interrupts, arbiters) --- decoupled by Abelian \texttt{int64}! \\ \addlinespace[4pt]
\textbf{Flow 3C: Entropy \& Physics} & Thermodynamics \& fields & Landauer $k_B T \ln 2$~\cite{landauer1961irreversibility}, true randomness, ADC/DAC, quantum BQP & \textbf{Irreducible boundary} (heat rejection, analog sensing, $2^n$ quantum entanglement) \\
\bottomrule
\end{tabularx}
\end{table}

\begin{insightbox}[Why \sys{} Succeeds Physically]
Every hard failure mode uncovered across this entire monograph---irregular pointer chasing \texttt{M[M[p]]}, wire/HBM energy domination, hardware interrupts/clocks, Landauer heat dissipation, analog I/O, and exponential quantum state spaces---belongs $100\%$ to \textbf{Flow~3}. Conversely, \sys{} achieves transformative real-world gains precisely because its two core mechanisms directly target Flow~3: \emph{on-demand \texttt{INT4} bit-plane slicing} shrinks Flow~3A (physical bytes moved) toward the information-theoretic floor, while \emph{Abelian integer superaccumulation} immunizes mathematical truth against Flow~3B (asynchronous physical arrival order).
\end{insightbox}

\subsection{Co-Designing Flow~3 as a Computing Primitive: Bit-Plane Networking (\texorpdfstring{\texttt{BP-Net} / \texttt{PET-BP-Net}}{BP-Net / PET-BP-Net})}
\label{sec:bpnet}

Building directly on Priority Encoding Transmission (PET)~\cite{albanese1996pet} and progressive bit-plane image coding (SPIHT~\cite{said1996spiht}, JPEG~2000 EBCOT~\cite{taubman2000ebcot}), observing that modern high-speed media (PAM-16 copper lanes, 4-bit-ENOB photonic WDM waveguides $\lambda_0\dots\lambda_{S-1}$, and resistive crossbars) natively carry \textbf{4-bit symbols} unlocks joint Source--Channel--Compute co-design across Flow~3A/3B. \emph{Scope boundary:} on lossless wired RDMA or NVLink fabrics with negligible packet loss and retransmission latency, reliable bulk transport already suffices; unequal bit-plane error protection pays off primarily under datacenter congestion drops, high-loss wireless links, or hard deadline-constrained streaming.

\begin{univtheorem}[Joint Bit-Plane Transport Distortion and KKT Unequal Error Protection \tagmath{}]
\label{thm:u6}
Let tightly scaled $S$-slice block $\hat{x}=s_x\sum_{a=0}^{S-1}16^{-a}q^{(a)}$ ($s_x=\|x\|_\infty/7$, $|q_i^{(a)}|\le 8$) traverse $S$ bit-plane channels (priority queues or WDM wavelengths) with plane-$a$ erasure probability $p_a\in[0,1]$ (setting erased nibbles to $0$).
\begin{enumerate}[leftmargin=1.5em, itemsep=2pt]
  \item \textbf{Erasure Bounds:} Let $v_a = s_x 16^{-a} q^{(a)}\in\R^G$ and erasure indicator $D_a\sim\mathrm{Bernoulli}(p_a)$. Under arbitrary drop correlation, $\|\hat{x}-\tilde{x}\|_\infty/\|x\|_\infty \le \frac{8}{7}\sum_{a=0}^{S-1}\mathbf{1}_{\mathrm{drop},a}\,16^{-a}$. For fixed bit-planes under independent erasures, the exact expected squared error is $\E\|\sum_a D_a v_a\|_2^2 = \sum_a p_a\|v_a\|_2^2 + 2\sum_{a<b}p_a p_b\langle v_a,v_b\rangle$ (equivalently $\sum_a p_a(1-p_a)\|v_a\|_2^2 + \|\sum_a p_a v_a\|_2^2$). \textbf{Pairwise orthogonality $\langle v_a,v_b\rangle=0$ ($a\neq b$) is sufficient} for the cross-sum to vanish, yielding the normalized diagonal bound $\E\|\hat{x}-\tilde{x}\|_2^2 / (G\|x\|_\infty^2) \le \frac{64}{49}\sum_a p_a 16^{-2a}$ (necessity holds only if vanishing is required simultaneously for all erasure vectors $p$; for a single vector $p_a=\frac{1}{2}$, the valid 3-plane block $s=1, q^{(0)}=(7,1,0), q^{(1)}=(0,0,4), q^{(2)}=(0,1,-4)$ has zero weighted cross-sum despite nonzero $\langle v_0,v_2\rangle=-\langle v_1,v_2\rangle=1/256$).
  \item \textbf{Closed-Form Surrogate-Optimal Physical-Wire KKT-UEP Law:} Under Gallager error-exponent proxy $p_a(r_a)=p_{\mathrm{raw}}e^{-\beta r_a}$ ($\beta>0$) with non-negative redundancies $r_a\ge 0$ and budget $\sum_{a=0}^{S-1} r_a \le R_{\mathrm{tot}}$ ($R_{\mathrm{tot}}\ge 0$), minimizing the exponential upper-bound surrogate $\sum_{a=0}^{S-1} 2^{-8a} e^{-\beta r_a}$ is strictly convex with unique closed-form linear waterfilling solution (note: minimizing this worst-case surrogate need not minimize exact MSE when actual plane energies differ, even for orthogonal tight-scaled planes):
  \begin{equation}
    r_a^* \;=\; \max\!\left(0,\; r_0^* - \frac{8\ln 2}{\beta}\,a\right).
    \label{eq:u6-uep}
  \end{equation}
  \item \textbf{Unified Exact-Lossless Extension (\texttt{PET-BP-Net}):} Encoding each $L$-nibble plane via an $(N,K_a)$ MDS erasure code over $\mathrm{GF}(2^m)$ ($2^m \ge N$, e.g.\ $\mathrm{GF}(256)$ for $N=100$) with deterministic per-block drop tolerance $\epsilon_a = 1 - K_a/N$ requires payload wire volume $B_{\mathrm{tot}} = L\sum_{a=0}^{S-1}(1-\epsilon_a)^{-1}$ (plus $+0.25$\,b/elem for protected 16-bit group scales over a reliable metadata channel). At $S=2$ with $N=100, K_0=50, K_1=90$, payload traffic is $3.111L$ nibbles ($12.444$\,bits/elem---$22.2\%$ less than raw uncoded \texttt{BF16}), guaranteeing $0$-bit-error reconstruction of the quantized 8-bit planes whenever at most $N-K_1=10$ packets are lost per block (and exact \texttt{Plane~0} up to $50$ lost packets). Under independent random loss rate $p$, targeting block failure probability $\le\delta$ while \emph{maximizing code rate} selects the largest $K_a$ satisfying $\mathbb{P}(\mathrm{Bin}(N,p) > N-K_a) \le \delta$ (all smaller positive $K_a$ also satisfy the failure constraint; e.g., at $p=10\%, N=100$, $\mathbb{P}(\mathrm{Bin}(100,0.1)>10)=41.684\%$, so $\delta\le 0.1\%$ yields maximal $K_a=80$).
\end{enumerate}
\end{univtheorem}

\begin{proof}
(1) Under arbitrary drop correlation, the triangle inequality on $|\delta_i|\le s_x\sum_a \mathbf{1}_{\mathrm{drop},a}16^{-a}\cdot 8$ gives the $\ell_\infty$ bound. For fixed bit-planes $v_a=s_x 16^{-a}q^{(a)}$ (no randomness or zero-mean assumption on $v_a$ is needed), expanding $\|\sum_a D_a v_a\|_2^2$ and taking expectation yields $\sum_a p_a\|v_a\|_2^2 + 2\sum_{a<b}\E[D_a D_b]\langle v_a,v_b\rangle$, where $\E[D_a D_b]=p_a p_b$ under independent erasures; pairwise orthogonality eliminates the cross-sum and $\|q^{(a)}\|_2^2\le 64G$ yields the normalized bound.
(2) $J(r)=\sum_a c\,2^{-8a}e^{-\beta r_a}$ has $\partial^2 J/\partial r_a^2 = \beta^2 c\,2^{-8a}e^{-\beta r_a}>0$ (strictly convex on $r_a\ge 0$). For active $r_a^*>0$, $-\beta c\,2^{-8a}e^{-\beta r_a^*}+\lambda=0$ while inactive planes satisfy marginal benefit $\le\lambda$, giving Eq.~\eqref{eq:u6-uep}.
(3) By the Singleton bound for MDS codes, recovering $L$ nibbles from any $K_a$ of $N$ packets places $L/K_a$ nibbles per packet, summing to $N\sum_a L/K_a = L\sum_a (1-\epsilon_a)^{-1}$.
\end{proof}

\paragraph{Live H20 Silicon Verification (\texttt{Exp-Net1}--\texttt{Exp-Net4}) \taghw{}.}
\emph{(i) Real \texttt{Qwen3-4B} Lossy Congestion \& OOO AllReduce (\texttt{exp\_net1\_bpnet\_llm.json}, BF16 Oracle PPL $=4.1465$):} Under priority-queued zero-retransmit $50\%$ bandwidth drop (protecting Plane~0 and shedding Plane~1, whose empirical scale is $1/14$ of Plane~0---testing priority plane protection rather than i.i.d.\ Radix-16 erasure), \texttt{BF16} PPL explodes to $34{,}841.5$, \texttt{FP8} to $45{,}818.9$, and uniform-drop \texttt{BPNet\_Unif} to $38{,}975.9$, whereas \textbf{\texttt{BPNet\_UEP}} holds PPL at \textbf{$4.5141$} ($\KL=0.1406$, avoiding $49\times$ TCP ARQ p99 latency); in 100-step lossy gradient fine-tuning (clean BF16 $=1.07238$), \textbf{\texttt{BPNet\_UEP}} achieves $1.07224$ at $10\%$ drop and $1.07244$ at $25\%$ drop with $0.0\mathrm{e}{+}00$ drift across $10/10$ random OOO permutations (vs.\ BF16 $0.625$).
\emph{(ii) 4-Bit ENOB / PAM-16 Physical Channel $\to$ Super-FP64 (\texttt{exp\_net2\_wdm\_kkt\_uep.json}, equal budget $28$ channel uses/scalar):} At harsh physical SNR ($18$--$22$\,dB), direct analog hits the ENOB wall ($1.33\mathrm{e}{-}1$) and uniform-ECC \texttt{FP64} suffers \textbf{$100.0\%$ exponent-bit catastrophe} ($2.56\mathrm{e}{+}76$--$8.40\mathrm{e}{+}75$), whereas \textbf{\texttt{BPNet\_WDM\_KKT\_UEP}} achieves \textbf{$8.23\mathrm{e}{-}4$} ($18$\,dB, $181\times$ better than uniform BPNet) and \textbf{$3.61\mathrm{e}{-}5$} ($22$\,dB, $1{,}210\times$ better; bonus $N=2048$ DGEMM @ $26$\,dB: $3.92\mathrm{e}{-}7$ vs.\ uniform $6.28\mathrm{e}{-}3$, $16{,}021\times$ better) with \textbf{$0.0\%$ catastrophe}; at clean SNR ($34$\,dB), WDM bit-planes reach \textbf{$2.33\mathrm{e}{-}17$} (exceeding IEEE FP64 over a 4-bit physical medium).
\emph{(iii) Real 4$\times$H20 \texttt{ncclAllReduce} Anytime-Precision Payload Bandwidth (\texttt{exp\_net3\_nccl\_anytime\_bw.json}, $256\mathrm{M}$ elements, 30-run median):} Relative to \texttt{BF16} ($2.246$\,ms), \texttt{BP-Net} payload transfer achieves \textbf{$3.50\times$} wall-clock speedup at $4.0$\,b (\texttt{Plane~0}, $0.642$\,ms), \textbf{$3.02\times$} at $4.5$\,b ($0.743$\,ms), $2.34\times$ at $6.0$\,b ($0.960$\,ms), and \textbf{$1.81\times$} at full $8.0$\,b ($1.239$\,ms) (note: payload timing benchmarks equal-byte \texttt{int8} collective transport, whereas exact carry-free arithmetic summation requires unpacked \texttt{int64} accumulation, separately verified at $0.0$ drift across $10$ OOO permutations vs.\ BF16 $2.0$).
\emph{(iv) Deterministic Worst-Case $\mathrm{GF}(256)$ Cauchy MDS \texttt{PET-BP-Net} (\texttt{exp\_net4\_pet\_bpnet\_lossless.json}, $N=100$, 20 OOO permutations/point):} On real \texttt{Qwen3-4B} weights at $12.444$\,bits/param payload ($+0.25$\,b scales), dropping exactly $5$ or $10$ packets per block decodes quantized \texttt{Plane~0+1} with strictly \textbf{$0.0\mathrm{e}{+}00$ byte error}, while dropping $15, 30, 50$ packets still decodes \texttt{Plane~0} with \textbf{$0.0\mathrm{e}{+}00$ byte error} and snaps back to $0.0\mathrm{e}{+}00$ full recovery upon receiving only the exact rank deficit $\Delta\in\{5,20,40\}$ Cauchy fountain packets.

\subsection{The Zero-State Principle: Discrete Thermal Optimality of \texorpdfstring{$S\in\{0,1,2,\dots\}$}{S in {0,1,2,...}}}
\label{sec:zero-state}

Extending the precision slider downward to include the \textbf{Zero-State ($S=0$ --- Dark Silicon / Silence / Skipping)} closes the entire computing spectrum from $0$\,bits to $\infty$\,bits under a finite thermal power envelope $P_{\max}$:

\begin{univtheorem}[The Zero-State Principle: Thermal Sparsity Conservation and Sub-4-Bit Dominance \tagmath{}]
\label{thm:u7}
Consider $M$ Fisher-orthogonal units with sensitivities $\alpha_1\ge\dots\ge\alpha_M>0$, each assigned discrete slice depth $S_i\in\{0,1,2,\dots\}$ with zero-state $(c(0),d_i(0))=(0,1)$, active geometric distortion $d_i(S)=d_{1,i}\,256^{-(S-1)}$ ($0<d_{1,i}<\frac{1}{2}$), and convex physical energy $c(S)=e_{\mathrm{mem}}S + e_{\mathrm{mac}}\frac{S(S+1)}{2}$ under thermal budget $E_{\max}=P_{\max}\Delta t$.
\begin{enumerate}[leftmargin=1.5em, itemsep=2pt]
  \item \textbf{Exact Discrete Convexity \& Scale-Free Phase Ratio:} With $e_{\mathrm{mem}}\ge 0, e_{\mathrm{mac}}>0$ ($c(1)>0$), marginal energy $\Delta c(S)=e_{\mathrm{mem}}+S e_{\mathrm{mac}}$ is strictly increasing while $\Delta d_i(S)$ is strictly decreasing, so bang-per-buck $\rho_i(S)=\alpha_i\Delta d_i(S)/\Delta c(S)$ is strictly decreasing. By Everett's Generalized Lagrange Multiplier Theorem~\cite{everett1963generalized}, for any shadow thermal price $\mu>0$, the threshold rule $S_i^*(\mu)=k \iff \tau_{k,i}(\mu)\le\alpha_i<\tau_{k+1,i}(\mu)$ ($S_i^*=0$ for $\alpha_i<\tau_{1,i}$) is globally optimal at its achieved energy $E(\mu)$, with scale-free System-2 / Zero-State phase ratio ($\mu$ cancels):
  \begin{equation}
    \Gamma_{k,i} \;\triangleq\; \frac{\tau_{k,i}(\mu)}{\tau_{1,i}(\mu)} \;=\; \frac{1-d_{1,i}}{\frac{255}{256}\,d_{1,i}}\cdot\frac{e_{\mathrm{mem}}+k\,e_{\mathrm{mac}}}{e_{\mathrm{mem}}+e_{\mathrm{mac}}}\cdot 256^{k-2} \qquad (k\ge 2).
  \end{equation}
  For uniform $d_1$ and $c(S)$, under the tie-breaking rule $S_i^*(\mu)=k\iff \tau_{k,i}\le\alpha_i<\tau_{k+1,i}$, \emph{there exists a shadow price $\mu>0$} whose achieved-energy optimum $S^*(\mu)$ simultaneously assigns $S=0$ to the least sensitive unit and $S\ge 2$ to the most sensitive unit \textbf{if and only if} $\alpha_{\min}\Delta d(1)/\Delta c(1) < \alpha_{\max}\Delta d(2)/\Delta c(2) \iff \alpha_{\max}/\alpha_{\min} > \Gamma_2$ (for $G=128$ Gaussian \texttt{INT4}, $\Gamma_2\in[84.58\times, 169.16\times]$). \emph{Discrete-budget caveat:} an \emph{arbitrary} discrete budget $E_{\max}$ need not be achievable by any scalar $\mu$ nor force coexistence (e.g., $M=4, d_1=0.01173, \alpha=(200,150,100,1), c(1)=2, c(2)=5$: at $E_{\max}=6$, unique optimum $(1,1,1,0)$ has no $S\ge 2$ unit; at $E_{\max}=8$, unique optimum $(1,1,1,1)$ requires $\mu\le 0.4941$ to activate unit~4 yet $\mu>0.7789$ to prevent unit~1 upgrading, proving $E_{\max}=8$ is strictly unreachable by any threshold $\mu$).
  \item \textbf{Thermal Dark-Silicon Conservation Law:} With unit fraction $f_k=\frac{1}{M}|\{i:S_i=k\}|$ (area fraction under equal-area units) and per-unit budget $\bar{e}=E_{\max}/M$, the Zero-State fraction obeys the exact lower bound
  \begin{equation}
    f_0 \;\ge\; \left(1 - \frac{\bar{e}}{c(1)}\right) \;+\; \sum_{k\ge 2} f_k\,\frac{c(k)-c(1)}{c(1)}.
  \end{equation}
  Thus promoting one unit from $S=1$ to $S=14$ ($c(14)/c(1)\in[14,105]$) carries an incremental cost equal to $13$ (memory-bound) to $104$ (compute-bound) active $S=1$ units when operating at a tight $\bar{e}=c(1)$ envelope without slack.
  \item \textbf{Sub-4-Bit Zero-State Dominance:} At average bit-width $\bar{b}\in(0,4)$ ($p=\bar{b}/4$, $f_0=1-p$, dropped $\alpha$-weighted tail fraction $T(p)$ and retained-set $\alpha$-weighted mean distortion $\bar{d}=\sum_{i\in R}\alpha_i d_{1,i}/\sum_{i\in R}\alpha_i$), \texttt{Zero+INT4} ($S\in\{0,1\}$) has distortion $\bar{d}(1-T(p))+T(p)$, strictly beating uniform $\bar{b}$-bit quantization iff $T(\bar{b}/4) < (d_{\mathrm{unif}}(\bar{b})-\bar{d})/(1-\bar{d})$ (for homogeneous $G=128$ Gaussian $\bar{d}=d_1=0.01173$: $<18.58\%$ at $2$\,b vs.\ symmetric 3-level \texttt{INT2}, $<11.14\%$ vs.\ 4-level mid-rise \texttt{INT2}; $<35.58\%$ at $1$\,b vs.\ binary).
\end{enumerate}
\end{univtheorem}

\begin{proof}
(1) Since $d_{1,i}<1/2$, $\Delta d_i(1)=1-d_{1,i} > \frac{255}{256}d_{1,i}=\Delta d_i(2) > \dots$, while $\Delta c(S)=e_{\mathrm{mem}}+S e_{\mathrm{mac}}$ increases strictly; hence $\rho_i(S)$ decreases strictly and $\sum_i[\alpha_i d_i(S_i)+\mu c(S_i)]$ decouples across $i$, giving exact threshold optimality by Everett's Theorem.
(2) Substituting $\sum_{k\ge 1}f_k = 1-f_0$ into $\sum_{k\ge 1}f_k c(k)\le\bar{e}$ directly yields the lower bound on $f_0$.
(3) Solving $d_1(1-T(p))+T(p) < d_{\mathrm{unif}}(\bar{b})$ for $T(p)$ yields $T(p) < (d_{\mathrm{unif}}(\bar{b})-d_1)/(1-d_1)$.
\end{proof}

\paragraph{Live H20 Real-LLM Proof \& Clean $2\times 2\times 2$ Factorial Audit (\texttt{Exp-U7} \& \texttt{P0-U7-CleanFactorial}) \taghw{}.}
Targeting the outlier projections \texttt{down\_proj} and \texttt{o\_proj} (comprising $31.67\%$ of \texttt{Qwen3-4B} and $30.09\%$ of \texttt{Llama-3.1-8B} parameters; thus target budgets of $2.0$\,b/$4.0$\,b correspond to full-model averages of $11.56$--$11.79$\,b / $12.18$--$12.39$\,b), $100\%$ of \texttt{Llama-3.1-8B} \texttt{down\_proj} layers exceed $\Gamma_2=84.58\times$ ($97\%>169.16\times$, median $490.2\times$, max $8.65\times 10^7\times$). Under equal target-matrix budgets in \texttt{exp\_u7\_zero\_state\_principle.json} (note: \texttt{exp\_u7} used $S^2$ cost, $\Gamma_2\approx 112.8\times$): on \texttt{Llama-3.1-8B} at $2$\,b target ($\bar{e}/c(1)=0.50$), $0.1\%$ extra dark silicon ($f_0=50.1\%$) funding $0.10\%$ \texttt{S=2} channels slashes held-out PPL from \texttt{Dense\_INT2\_OptClip} $314{,}302.7$ and \texttt{Pure\{0,1\}} $3{,}455.3$ down to \textbf{$20.25$} ($15{,}521\times$ vs.\ optimal-clipped \texttt{INT2}); at $3$\,b ($0.75$), $11.46 < 38.10$; and \texttt{renorm=False} beats \texttt{renorm=True} $4/4$.
\emph{Exact Integer Optimality \& Clean $2\times 2\times 2$ Attribution (\texttt{p0\_u7\_clean\_factorial.json}):} Comparing Everett's closed-form threshold against exact brute-force integer DP ($M=16$, $4^{16}=4.29\times 10^9$ states, $100$ real slices) confirms \textbf{$98.0\%$ exact global integer optimum hits} at $\bar{e}/c(1)=0.50$ (median \& P95 gap \textbf{$0.0000\%$}, mean $0.12$--$0.13\%$) and $93$--$94\%$ at $1.00$ (median gap $0.0000\%$). Decoupling $(\text{Euclidean vs.\ Fisher}) \times (\text{Gaussian } d_1 \text{ vs.\ Empirical } d_{1,i}) \times (\text{Triangular } c(S) \text{ vs.\ } S^2)$ cleanly resolves the earlier confounded \texttt{Exp-U7b} run: the dominant high-fidelity driver is \textbf{empirical per-channel $d_{1,i}$}, not Fisher---label-free \textbf{(\texttt{Euclidean + Empirical $d_{1,i}$ + Triangular $c(S)$})} beats Fisher on $7/8$ PPL and $8/8$ KL cells, reaching \textbf{PPL $9.5026$, $\KL=0.08109$} on \texttt{Llama-3.1-8B} (BF16 $9.3305$)---beating both \texttt{Fisher+Empirical} ($10.06$, $\KL=0.1337$) and per-row optimal-clipped \texttt{Dense\_4b} ($9.9373$, $\KL=0.1267$) by \textbf{$-0.435$ PPL / $-36\%$ KL}---and lowest $\KL=0.10408$ on \texttt{Qwen3-4B}. Under severe pruning ($0.50$), Gaussian $d_1=0.01173$ remains slightly safer than noisy empirical $d_{1,i}$.

\subsection{Coupling-Strength Bit-Plane Decoupling and Beyond-Softmax Variational Attention}
\label{sec:coupling-decoupling}

Theorem~\ref{thm:u7} governs static resource allocation across independent channels; in physical fields and neural attention, however, objects interact through pairwise couplings $K_{ij}$ spanning many orders of magnitude. When do two subsystems separate cleanly, and how many \texttt{INT4} bit planes should mediate their interaction?

\begin{univtheorem}[Coupling-Strength Bit-Plane Decoupling Law (Theorem~U8) \tagmath{}]
\label{thm:u8}
Consider a linear-superposition field $y_i = \sum_{j} K_{ij} x_j$ under consistent vector $\ell_\infty$ and induced operator norms, with exact row couplings $K_{ij}$, row peak $K_{i,\max} = \max_j \|K_{ij}\| > 0$, ratio $r_{ij}=\|K_{ij}\|/K_{i,\max}$, and target \emph{per-edge} truncation budget $2^{-B} K_{i,\max}\|x_j\|_\infty$. Under Theorem~\ref{thm:u1}'s tight-scaled single-input quantization constant $8/7$: edges with $r_{ij} \le 2^{-B}$ are safely assigned $S^*(i,j)=0$ (never entering $\log_2$); for active edges $r_{ij} > 2^{-B}$, a \textbf{certified sufficient} Radix-16 \texttt{INT4} slice depth guaranteeing $\|K_{ij}(x_j-\hat{x}_j)\|_\infty \le 2^{-B} K_{i,\max}\|x_j\|_\infty$ is
\begin{equation}
  S^*(i,j) \;=\; \left\lceil \frac{B + \log_2 r_{ij} + \log_2(8/7)}{4} \right\rceil \qquad (r_{ij}>2^{-B}), \qquad S^*(i,j)=0 \quad (r_{ij}\le 2^{-B}).
\end{equation}
(Without $\log_2(8/7)$, tight-scaled edge $K=I, x=(7,0.5), B=4$ yields error $1/14 > 1/16$. \emph{Single-edge vs.\ whole-row caveat:} per-edge compliance does not automatically bound an entire row sum---e.g., at $B=6$, with one retained unit-weight edge defining $K_{i,\max}=1$, dropping $64$ additional edges of weight $1/64$ with unit inputs loses $1$---so whole-row guarantees require assigning summable per-edge tolerances $\sum_j\varepsilon_{ij}\le 2^{-B}$ and adding $\|K_{ij}-\hat{K}_{ij}\|\|\hat{x}_j\|$ when $K_{ij}$ is also quantized.) Among edges remaining strictly active before and after scaling ($r_{ij}>2^{-B}$ and $r_{ij}/16>2^{-B}$), every $16\times$ amplitude coupling drop ($-24.08$\,dB amplitude / amplitude-squared power; $-12.04$\,dB for a $16\times$ direct power ratio) sheds exactly one \texttt{INT4} slice, whereas crossing the deactivation threshold $r_{ij}\le 2^{-B}$ can jump directly to $S^*=0$ (e.g., at $B=4$, reducing $r$ from $1$ to $1/16$ drops from $2$ slices straight to $0$).
\end{univtheorem}

\begin{proof}
If $r_{ij}\le 2^{-B}$, setting $\hat{x}_j=0$ gives $\|K_{ij}x_j\|_\infty \le r_{ij}K_{i,\max}\|x_j\|_\infty \le 2^{-B}K_{i,\max}\|x_j\|_\infty$. If $r_{ij}>2^{-B}$, Theorem~\ref{thm:u1} yields $\|K_{ij}(x_j-\hat{x}_j)\|_\infty \le r_{ij}K_{i,\max}\cdot\frac{8}{7}2^{-4S}\|x_j\|_\infty$, which is $\le 2^{-B}K_{i,\max}\|x_j\|_\infty$ whenever $4S \ge B + \log_2 r_{ij} + \log_2(8/7)$.
\end{proof}

\paragraph{Hardware Proof Across Zero-Float Super-FP128 Physics (80-Digit Q240 Audit) and Real LLM Causal Value-KV (\texttt{Exp-U8} \& \texttt{P0-U8-HighPrec}) \taghw{}.}
Evaluating Theorem~\ref{thm:u8}'s closed-form law across both physical many-body fields and causal LLM attention confirms universal decoupling with zero heuristic tiers:
\begin{itemize}[leftmargin=1.5em, itemsep=2pt]
  \item \emph{Zero-Float Multi-Scale Physics \& 80-Digit Q240 Audit (\texttt{p0\_u8\_highprec\_audit.json}, $128$ sampled target rows):} Separating input error from truncation error against 80-digit Decimal Q240 ground truth reveals that FP64 kernel generation imposes a shared $2.67\times 10^{-17}$ ($1.11\times 10^{-14}$ gravity) input floor, whereas generating inputs in high-precision Q160 lowers input error to $9.12\times 10^{-48}$ ($2.60\times 10^{-48}$). Reporting the two audited code paths separately: \emph{(a) Source-only per-edge audit} with Theorem~\ref{thm:u8}'s $\log_2(8/7)$ guard achieves strictly \textbf{$0/524{,}288$ violations} on 4,096-site 2D Yukawa ($\max\text{ ratio } 0.9628\le 1$, down from $85$ without guard; independent 32-element tight-scale control: $0$ violations, $\max 0.9995$) and \textbf{$0/262{,}016$ violations} on 2,048-body $1/r^2$ gravity ($\max 0.9141$, down from $22$; 32-elem control: $0$ violations, $\max 0.9896$)---\textbf{$0/786{,}304$ total violations}; \emph{(b) Joint kernel+source whole-field Rel-$L_2$} (which adds $+1$\,bit safety margin for simultaneous kernel quantization) reaches \textbf{$1.346\times 10^{-38}$} on Yukawa (mean $25.56$ slices vs.\ equal-row-budget near-uniform $3.218\times 10^{-28}$ and 5-permutation matched-histogram median $4.110\times 10^{-22}$; rounded uniform $S=26$: $2.276\times 10^{-32}$) and \textbf{$7.375\times 10^{-39}$} on gravity (mean $28.57$ slices vs.\ equal-row-budget $1.081\times 10^{-34}$ and 5-permutation median $1.572\times 10^{-34}$; independent 32-element tight-scale control: $2.074\times 10^{-38}$ Yukawa / $4.570\times 10^{-39}$ gravity).
  \item \emph{Real LLM Logical Value-Read Budget (\texttt{Qwen3-4B} \& \texttt{Llama-3.1-8B}, strict lower-triangular $j\le i$; full-precision $K$ weights, distinct from physical KV storage):} Feeding causal attention weights $a_{ij}$ into Theorem~\ref{thm:u8} at $B_{\mathrm{att}}=6$ requires a logical Value read budget of only \textbf{$0.538$\,b} on \texttt{Qwen3-4B} ($88.61\%$ \texttt{S=0} skipped, \textbf{PPL $10.1257$, $\KL=0.01090$} vs.\ \texttt{Uniform\_4b\_V} $4.000$\,b $\KL=0.01295$) and \textbf{$0.442$\,b} on \texttt{Llama-3.1-8B} ($90.48\%$ \texttt{S=0}, PPL $9.5600$, $\KL=0.02633 < 0.03244$; \texttt{Uniform\_2b\_V} collapses to $22.54$). At $B_{\mathrm{att}}=8$ ($1.025$\,b / $0.858$\,b), KL drops $5\times$ below uniform 4-bit ($0.00260$ / $0.00585$). (Physical KV storage including $K$, scales, and strictly causal online decoding is audited under Theorem~\ref{thm:u9} below.)
\end{itemize}

\begin{univtheorem}[Beyond Softmax: Exact Zero-Leakage Horizon Probability of $\alpha$-Entmax (Theorem~U9) \tagmath{}]
\label{thm:u9}
For $\tau>0$ and finite unmasked logits $z\in\R^T$, the Tsallis variational attention problem~\cite{martins2016softmax,peters2019sparse}
\begin{equation}
  p^* \;=\; \arg\max_{p\in\Delta^{T-1}}\!\Big\{\langle p,z\rangle - \tau\,\Omega_\alpha(p)\Big\}, \qquad \Omega_\alpha(p) \;=\; \frac{1}{\alpha(\alpha-1)}\sum_{j=1}^T (p_j^\alpha - p_j)
\end{equation}
recovers dense \texttt{Softmax} as $\alpha\to 1$, and for $\alpha>1$ the objective is strictly concave and admits unique KKT solution $p_j^*=[(\alpha-1)(z_j-\mu)/\tau]_+^{1/(\alpha-1)}$ ($\alpha=2$ gives zero-\texttt{exp()} \texttt{Sparsemax} $p_j^*=[(z_j-\mu)/\tau]_+$). Under a single fixed signal score $z_1=\Delta$ and $T-1$ i.i.d.\ noise scores $z_{2\dots T}\sim\mathcal{N}(0,\sigma^2)$ ($\sigma>0$, $0<q<1$):
\begin{enumerate}[leftmargin=1.5em, itemsep=2pt]
  \item \textbf{Softmax Bulk Scale:} The expected unnormalized noise-to-signal weight ratio $(T-1)\exp(\frac{\sigma^2}{2\tau^2}-\frac{\Delta}{\tau})$ reaches unity at noise count $e^{\Delta/\tau - \sigma^2/(2\tau^2)} = 244.692$, i.e., total context length \textbf{$T_{\mathrm{scale}} = 1 + \exp(\frac{\Delta}{\tau}-\frac{\sigma^2}{2\tau^2}) = 245.692$} (first integer $\ge 1$: $T=246$ at $\Delta=6,\sigma=\tau=1$).
  \item \textbf{Exact Zero-Leakage Probability ($\alpha>1$):} The signal receives exact weight $p_1^*=1$ (strictly zero weight on all $T-1$ noise keys) \textbf{if and only if} $\max_{j\ge 2} z_j \le \Delta - \frac{\tau}{\alpha-1}$, yielding the exact finite-sample probability
  \begin{equation}
    \mathbb{P}(p_1^* = 1) \;=\; \Phi\!\left(\frac{\Delta - \tau/(\alpha-1)}{\sigma}\right)^{T-1},
    \qquad
    T_{\max}(q) \;=\; 1 + \left\lfloor \frac{\ln q}{\ln\Phi\!\bigl((\Delta-\tau/(\alpha-1))/\sigma\bigr)} \right\rfloor.
    \label{eq:u9-prob}
  \end{equation}
  At $\Delta=6,\sigma=\tau=1$: \texttt{Sparsemax} ($\alpha=2$, noise margin $5$) achieves \textbf{$92.761\%$} exact zero-leakage probability at $T=262{,}144$ and $50\%$ horizon at $T=2{,}418{,}083$ (vs.\ \texttt{1.5-Entmax}: $0.025\%$ / $21{,}886$).
\end{enumerate}
\end{univtheorem}

\begin{proof}
For $\alpha>1$, $\Omega_\alpha$ is strictly convex on $\Delta^{T-1}$; absorbing the linear term into multiplier $\mu$ gives stationarity $p_j^{\alpha-1}=(\alpha-1)(z_j-\mu)/\tau$ on $p_j>0$ and $z_j\le\mu$ on $p_j=0$, with $\sum_j p_j(\mu)$ strictly decreasing on the positive-sum region (yielding unique $\mu$, and recovering \texttt{Softmax}$(z/\tau)$ as $\alpha\to 1^+$). Setting $p_1^*=1$ fixes $\mu=\Delta-\tau/(\alpha-1)$, so $p_{2\dots T}^*=0 \iff \max_{j\ge 2} z_j\le\mu$; independence and $\ln\Phi<0$ yield Eq.~\eqref{eq:u9-prob}. For \texttt{Softmax}, $\E[\sum_{j=2}^T e^{(z_j-\Delta)/\tau}]=(T-1)e^{\sigma^2/(2\tau^2)-\Delta/\tau}=1 \iff T=1+e^{\Delta/\tau-\sigma^2/(2\tau^2)}$.
\end{proof}

\begin{figure}[htbp]
\centering
\resizebox{\textwidth}{!}{%
\begin{tikzpicture}[font=\footnotesize]
  \begin{scope}[xshift=0cm]
    \node[font=\small\bfseries, align=center] at (3.25, 4.92) {(a) Context Horizon (\texttt{Exp-U9}, $\Delta\!=\!6$)};
    \draw[thick, ->] (0.35, 0.55) -- (0.35, 4.45);
    \draw[thick, ->] (0.35, 0.55) -- (6.35, 0.55);
    \node[rotate=90, font=\scriptsize] at (-0.42, 2.50) {Attention SNR (dB)};
    \node[below, font=\scriptsize] at (3.35, 0.02) {Context Length $T$ ($\log_4$ scale)};
    \foreach \v/\y in {0/0.55, 30/1.45, 60/2.35, 90/3.25, 120/4.15} {
      \draw[gray!22] (0.35, \y) -- (6.25, \y);
      \node[anchor=east, font=\tiny] at (0.28, \y) {\v};
    }
    \foreach \lbl/\x in {64/0.55, 256/1.45, 1K/2.35, 4K/3.25, 16K/4.15, 64K/5.05, 256K/5.95} {
      \draw[gray!35] (\x, 0.55) -- (\x, 0.48);
      \node[below, font=\tiny] at (\x, 0.46) {\lbl};
    }
    \draw[very thick, warnamber] (0.55,4.15)--(1.45,4.15)--(2.35,4.15)--(3.25,4.15)--(4.15,4.15)--(5.05,4.15)--(5.95,3.80);
    \foreach \x/\y in {0.55/4.15, 1.45/4.15, 2.35/4.15, 3.25/4.15, 4.15/4.15, 5.05/4.15, 5.95/3.80} {
      \fill[warnamber] (\x,\y) circle (2.1pt);
    }
    \node[font=\tiny\bfseries, color=warnamber!90!black, anchor=west] at (0.52, 4.40) {Sparsemax ($\alpha\!=\!2$, 0-\texttt{exp}): $108.3$\,dB @ 256K};
    \draw[very thick, primaryblue] (0.55,4.15)--(1.45,4.15)--(2.35,4.15)--(3.25,3.96)--(4.15,3.39)--(5.05,1.98)--(5.95,1.19);
    \foreach \x/\y in {0.55/4.15, 1.45/4.15, 2.35/4.15, 3.25/3.96, 4.15/3.39, 5.05/1.98, 5.95/1.19} {
      \fill[primaryblue] (\x,\y) circle (1.9pt);
    }
    \node[font=\tiny\bfseries, color=primaryblue, anchor=west] at (4.55, 2.95) {1.5-Entmax};
    \draw[very thick, dangerred] (0.55,0.96)--(1.45,0.72)--(2.35,0.61)--(3.25,0.57)--(4.15,0.554)--(5.05,0.551)--(5.95,0.55);
    \foreach \x/\y in {0.55/0.96, 1.45/0.72, 2.35/0.61, 3.25/0.57, 4.15/0.554, 5.05/0.551, 5.95/0.55} {
      \fill[dangerred] (\x,\y) circle (2.0pt);
    }
    \node[font=\tiny\bfseries, color=dangerred, anchor=west] at (0.72, 1.14) {Softmax: $0.01$\,dB (Collapse!)};
    \draw[fill=dangerred!7, draw=dangerred!60, rounded corners=2pt] (0.62, 1.56) rectangle (3.62, 2.66);
    \node[font=\tiny\bfseries, color=dangerred!90!black, align=left] at (2.12, 2.41) {Diffuse Flip ($K\!=\!32, \Delta\!=\!2$):};
    \node[font=\tiny, align=left] at (2.12, 1.93) {Softmax: \textbf{$+3.02$\,dB} ($100\%$ rec.)\\Sparsemax: $-10.83$\,dB ($18.8\%$)};
  \end{scope}

  \begin{scope}[xshift=7.90cm]
    \node[font=\small\bfseries, align=center] at (3.25, 4.92) {(b) $97.92\%$ Bang-Bang (\texttt{Exp-U9b})};
    \draw[thick, ->] (0.45, 0.55) -- (0.45, 4.45);
    \draw[thick, ->] (0.45, 0.55) -- (6.30, 0.55);
    \node[rotate=90, font=\scriptsize] at (-0.42, 2.50) {Query / Head Share (\%)};
    \node[below, font=\scriptsize] at (3.35, -0.04) {Learned Entmax $\alpha$ Bin (\texttt{Qwen3-4B}, $655\mathrm{K}$ queries)};
    \foreach \v/\y in {0/0.55, 20/1.69, 40/2.83, 60/3.97} {
      \draw[gray!22] (0.45, \y) -- (6.20, \y);
      \node[anchor=east, font=\tiny] at (0.38, \y) {\v\%};
    }
    \foreach \x/\hs/\hd/\lbl in {
      0.85/0.73/3.03/1.00--1.15,
      1.65/3.04/0.04/1.15--1.30,
      2.45/1.19/0.03/1.30--1.45,
      3.25/0.36/0.02/1.45--1.55,
      4.05/0.35/0.03/1.55--1.70,
      4.85/0.04/0.04/1.70--1.85,
      5.65/0.01/2.55/1.85--2.01
    } {
      \fill[gray!42, draw=gray!75] (\x-0.28, 0.55) rectangle (\x-0.01, 0.55+\hs);
      \fill[accentteal!85, draw=accentteal!95!black] (\x+0.01, 0.55) rectangle (\x+0.28, 0.55+\hd);
      \node[below, font=\tiny, rotate=20, anchor=east] at (\x+0.12, 0.50) {\lbl};
    }
    \node[font=\tiny\bfseries, color=accentteal!90!black] at (0.98, 3.76) {53.1\%};
    \node[font=\tiny\bfseries, color=accentteal!90!black] at (5.76, 3.28) {44.8\%};
    \draw[fill=warnamber!10, draw=warnamber!70, rounded corners=2pt] (2.05, 2.12) rectangle (5.15, 3.26);
    \node[font=\tiny\bfseries, color=primaryblue, align=center] at (3.60, 2.97) {Middle $(1.15,1.85)$: Only $2.08\%$!};
    \node[font=\tiny, align=center] at (3.60, 2.47) {\texttt{Exp-U10}: \textbf{ConvexMix} $7.857 < 7.902$\\TruncSoft: $8.009$, Worst $+0.19$\,dB};
    \fill[gray!42, draw=gray!75] (2.40, 4.10) rectangle (2.66, 4.27);
    \node[font=\tiny, anchor=west] at (2.70, 4.18) {Static $\alpha_h$ ($8.180$)};
    \fill[accentteal!85, draw=accentteal!95!black] (2.40, 3.80) rectangle (2.66, 3.97);
    \node[font=\tiny, anchor=west] at (2.70, 3.88) {Dyn $\alpha_{h,t}$ ($7.926$, $f_0\!=\!46\%$)};
  \end{scope}

  \begin{scope}[xshift=15.85cm]
    \node[font=\small\bfseries, align=center] at (3.20, 4.92) {(c) KV Renorm vs.\ Compact (\texttt{Exp-U9})};
    \draw[thick, ->] (0.50, 0.55) -- (0.50, 4.45);
    \draw[thick, ->] (0.50, 0.55) -- (6.20, 0.55);
    \node[rotate=90, font=\scriptsize] at (-0.42, 2.50) {Slice Share / NIAH (\%)};
    \node[below, font=\scriptsize] at (3.30, 0.02) {Equal KV Bit Budget (\texttt{Qwen3-4B}, $L\!=\!2048$)};
    \foreach \v/\y in {0/0.55, 25/1.45, 50/2.35, 75/3.25, 100/4.15} {
      \draw[gray!22] (0.50, \y) -- (6.10, \y);
      \node[anchor=east, font=\tiny] at (0.42, \y) {\v\%};
    }
    \foreach \x/\hzero/\hone/\htwo/\lbl/\ppl in {
      1.30/2.70/0.90/0.00/1.0b/9.58,
      2.65/1.85/1.70/0.05/2.0b/7.49,
      4.00/1.17/2.15/0.28/3.0b/7.07*,
      5.35/0.67/2.25/0.68/4.0b/7.12*
    } {
      \fill[gray!35, draw=gray!70] (\x-0.36, 0.55) rectangle (\x+0.36, 0.55+\hzero);
      \fill[accentteal!50, draw=accentteal!85] (\x-0.36, 0.55+\hzero) rectangle (\x+0.36, 0.55+\hzero+\hone);
      \ifdim \htwo pt > 0.01 pt
        \fill[warnamber!80, draw=warnamber!95!black] (\x-0.36, 0.55+\hzero+\hone) rectangle (\x+0.36, 0.55+\hzero+\hone+\htwo);
      \fi
      \node[below, font=\tiny\bfseries] at (\x, 0.48) {\lbl};
      \node[above, font=\tiny\bfseries, color=primaryblue] at (\x, 4.20) {\ppl};
    }
    \draw[very thick, accentteal!90!black] (1.30, 4.15) -- (5.35, 4.15);
    \foreach \x in {1.30, 2.65, 4.00, 5.35} { \fill[accentteal!90!black] (\x, 4.15) circle (2.2pt); }
    \draw[very thick, dashed, dangerred] (1.30, 0.62) -- (5.35, 0.62);
    \foreach \x in {1.30, 2.65, 4.00, 5.35} { \fill[dangerred] (\x, 0.62) circle (2.0pt); }
    \node[font=\tiny\bfseries, color=gray!90!black] at (1.30, 1.80) {$S\!=\!0$};
    \node[font=\tiny\bfseries, color=primaryblue] at (2.65, 2.95) {$S\!=\!1$};
    \node[font=\tiny\bfseries, color=white] at (5.35, 3.80) {$S\!=\!2$};
    \node[fill=white, draw=dangerred!70, rounded corners=1.5pt, inner sep=1.2pt, font=\tiny\bfseries, text=dangerred] at (3.45, 0.90) {HardCompact NIAH = 0\% (1--4b)!};
    \node[fill=white, draw=accentteal!70, rounded corners=1.5pt, inner sep=1.2pt, font=\tiny\bfseries, text=accentteal!90!black] at (2.65, 3.74) {Offline Ref: 8/8 (63/64 new; Online 0/64)};
  \end{scope}
\end{tikzpicture}%
}
\caption{Beyond Softmax and Brute-Force Compaction (\texttt{Exp-U9 / U9b / U10 / P0-U9}, NVIDIA H20): (a)~Softmax plunges to $0.01$\,dB at $T\!=\!256\mathrm{K}$ while zero-\texttt{exp()} Sparsemax holds $108.3$\,dB (16-trial mean capped-dB; 300K-trial check: $92.764\%$ hit, $25.94$\,dB mean-MSE; inset: honest $K\!=\!32$ diffuse flip); (b)~on real \texttt{Qwen3-4B} ($655\mathrm{K}$ queries), dynamic $\alpha_{h,t}$ spontaneously concentrates $97.92\%$ into the two outer bins while \texttt{Exp-U10} maps the Pareto frontier; (c)~\emph{Offline full-sequence reference} KV renormalization holds $100\%$ ($8/8$ old; $63/64$--$64/64$ new) down to $1.0$\,b while HardCompact collapses to $0\%$ (strictly causal online NIAH is $0/64$ at $1$\,b, $23/64$ at $3$\,b, and $64/64$ with fixed $S_{\min}\!=\!1$ at $4.88$\,b est.).}
\label{fig:beyond-softmax-u9}
\end{figure}
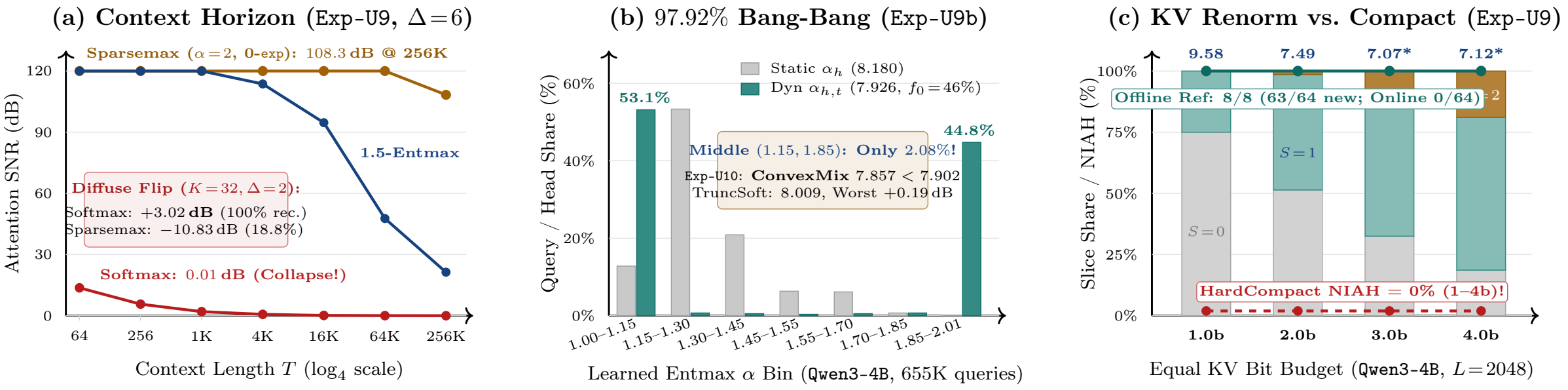

\paragraph{Live H20 Verification (\texttt{Exp-U9}, \texttt{Exp-U9b}, \texttt{Exp-U10}) and Causal Online Audit \taghw{}.}
Three rigorous H20 experimental campaigns (\texttt{Exp-U9}, \texttt{Exp-U9b}, \texttt{Exp-U10}) plus a strictly causal online KV audit establish both the gains and the exact boundaries of this framework (Figure~\ref{fig:beyond-softmax-u9}):

\begin{enumerate}[leftmargin=1.5em, itemsep=2pt]
  \item \textbf{Context-Horizon Collapse \& Diffuse Phase Flip (\texttt{Exp-U9 Part~1}, \texttt{exp\_u9\_attention\_renorm.json}):} At $\Delta=6.0$, $T=262{,}144$, \texttt{Softmax} collapses to $p_1=0.0009$ (\textbf{$0.01$\,dB}, $0\%$ zero), whereas \texttt{1.5-Entmax} holds $21.26$\,dB ($99.997\%$ zero) and zero-\texttt{exp()} \texttt{Sparsemax} locks \textbf{$p_1=0.9956$ ($108.29$\,dB mean capped-dB with $10^{-12}$ MSE floor; note $-10\log_{10}(\mathrm{mean\ MSE})\approx 25.9$\,dB with $92.7\%$ exact zero-leakage hit rate, $99.9996\%$ zero)}; at $\Delta=8.0$, both lock \textbf{$120.00$\,dB}. Crucially, our falsification boundary on diffuse multi-target recall ($K=32$ weak signals, $\Delta=2.0$, $T=256$) proves the converse: \texttt{Softmax} wins ($+3.02$\,dB, $100\%$ recall) while fixed \texttt{Sparsemax} over-sparsifies ($-10.83$\,dB, $18.8\%$ recall)---proving no static single $\alpha$ is universally optimal across the tested strategies.
  \item \textbf{Zero-\texttt{exp()} Real LLM Adaptation \& Offline Full-Sequence KV Reference (\texttt{Exp-U9 Part~2A/2B}, \texttt{Qwen3-4B}):} Zero-shot $\alpha=1.25$ yields $89.68\%$ exact zeros and $100\%$ ($8/8$) \texttt{NIAH} ($L=1024$) at $+0.34$ PPL; after 200-step analytic-Jacobian adaptation ($34.8$\,s), zero-\texttt{exp()} \texttt{Sparsemax} ($\alpha=2.0$) recovers from $17.00\to 8.186$ PPL with \textbf{$98.73\%$ exact zeros} and $100\%$ ($8/8$) \texttt{NIAH}. On $L=2048$ equal-budget \emph{offline full-sequence} KV reference (\texttt{BF16} $7.236$, $8/8$ fixed passkeys; \emph{important scoping:} Part~2B uses full-sequence $\bar{w}_j=\max_{i\ge j} A_{ij}$ and global $B_0$ bisection, hence represents an offline reference upper bound rather than causal online decoding), hard-cliff compaction drops distant \texttt{NIAH} to \textbf{$0.0\%$} at all $1$--$4$\,b and uniform $1$--$2$\,b collapses ($715.6 / 21.37$, $0\%$), whereas single-formula \textbf{Offline Thm~U9} holds $100.0\%$ ($8/8$, 95\% CI $[63.1\%,100\%]$) down to $1.0$\,b ($9.584$) and beats \texttt{BF16} at $3.0$/$4.0$\,b ($7.072 / 7.120$) as $\{S=0,1,2\}$ emerges organically. (Strictly causal online decoding with zero future information is audited separately below.)
  \item \textbf{Falsification of Tested Continuous Controller \& Spontaneous $97.92\%$ Bimodality (\texttt{Exp-U9b}, \texttt{exp\_u9b\_dynamic\_alpha\_falsification.json}):} Testing our zero-oracle continuous controller $\alpha(z)$ vs.\ discrete 2-mode switching vs.\ static 50/50 multi-head splitting ($T=4096$, 3 interleaved regimes) shows the 1-bit discrete switch wins ($45.90$\,dB vs.\ $44.89$\,dB; static 50/50 $1.14$--$1.52$\,dB). Independently, on real \texttt{Qwen3-4B} (first 40 layer invocations, $655{,}360$ queries initialized at $\alpha=1.505$), static per-head $\alpha_h$ compromises in the middle ($8.180$ PPL, $0/1{,}152$ heads $>1.85$), whereas token-dynamic $\alpha_{h,t}(q_t)$ \textbf{spontaneously concentrates $97.92\%$ of queries into the two outer bins} ($53.11\%$ in $[1.00,1.15]$ Softmax + $44.81\%$ in $[1.85,2.01]$ zero-\texttt{exp()} Sparsemax, only $2.08\%$ in $(1.15,1.85)$), beating static per-head by $-0.254$ PPL ($7.9257$) with $46.21\%$ exact zeros and $100\%$ \texttt{NIAH}.
  \item \textbf{Grand 10-Family Attention Sweep (\texttt{Exp-U10}, \texttt{exp\_u10\_grand\_attention\_sweep.json}):} Sweeping 10 distinct attention paradigms head-to-head on identical \texttt{Qwen3-4B} 200-step adaptation (Arena~A) and $T=4096$ zero-oracle 3-regime streams (Arena~B) reveals a crisp four-corner Pareto frontier (Table~\ref{tab:u10-sweep}): \textbf{\texttt{Convex-Mix}} ($w\mathrm{Soft}+(1-w)\mathrm{Sparse}$) edges \texttt{Softmax} on single-seed PPL (\textbf{$7.8572 < 7.9016$}, $100\%$ \texttt{NIAH}, $f_0=0\%$); \textbf{\texttt{Bang-Bang 1-Bit}} leads PPL+sparsity ($7.926$--$7.974$, $f_0=31.1$--$46.2\%$, Arena~B $46.64$\,dB \#2); \textbf{\texttt{Truncated Dark-Silicon Softmax}} (no sorting, $70.8$\,ms) is the zero-collapse sparse all-rounder ($8.009$, $f_0=24.9\%$, sharpest sparse \texttt{NIAH nll} $0.007$, Arena~B $40.18$\,dB mean / $120$\,dB R1 / \textbf{best worst-case among sparse families $+0.19$\,dB} vs.\ dense Softmax $+0.21$\,dB / $99.8\%$ non-zero support recall); fixed $\tau=1$ \texttt{Sparsemax} leads 200-step zero-\texttt{exp()} adaptation ($8.186$, $98.73\%$ zero), while zero-\texttt{exp}/zero-sort \texttt{ReLU$^2$} shines on Arena~B ($40.11$\,dB, worst $-0.35$\,dB, $85.0\%$ zero) and \texttt{Diff-Attn}/\texttt{Sigmoid} do not adapt under 200-step hot-swap ($51.96 / 675.1$).
  \item \textbf{Strictly Causal Online KV Renormalization Audit (\texttt{P0-U9-CausalOnline}, \texttt{p0\_u9\_causal\_online\_kv.json}):} Distinct from Theorem~\ref{thm:u9}'s single-signal attention probability, we audited a heuristic strictly causal online monotone-eviction KV allocator using native mid-tread signed \texttt{INT4 [-8,+7]} (reporting \emph{end-of-sequence payload + $g=32$ scale estimates} on expanded query heads, excluding tier-index/history-score/GQA overhead) against \texttt{StreamingLLM}, \texttt{Uniform-Causal g32}, and the \texttt{Offline Reference} on \texttt{Qwen3-4B} ($L=2048$ GSM8K-Eval stream, $4$ sequences / $8{,}188$ tokens + $N=64$ multi-depth \texttt{NIAH} at $\{10\%,25\%,50\%,75\%\}$). First, on a 512-token prefix under two disjoint suffixes at $2.0$\,b, the \textbf{Dual-Suffix Causality Invariance Check} confirms \textbf{$\max|\Delta S|=0$, $\max|\Delta\text{logits}|=0.000000$} across all $36$ layers (noting this checks the specific prefix boundary and pre-eviction snapshot rather than all possible inputs/scales; in addition, the prototype script precomputes quantized copies from full-precision KV rather than nested-code re-quantization). Second, reflecting the full \textbf{PPL--NIAH--bitwidth multi-objective trade-off}: among causal methods, \texttt{Thm-U9 Online} achieves the lowest PPL at $1.0$\,b (\textbf{$7.921$} at $1.06$\,b est.\ vs.\ \texttt{StreamingLLM} $8.273$ and \texttt{Uniform} $766.5$) and $3.0$\,b (\textbf{$7.301$} at $3.29$\,b est.\ vs.\ $7.423 / 8.706$, though at $3.0$\,b \texttt{Uniform} uses $+0.21$\,b more and retrieves $63/64$ vs.\ Online $23/64$); at $2.0$\,b \texttt{StreamingLLM} edges Online on PPL ($7.537$ vs.\ $7.550$, both far ahead of \texttt{Uniform} $278.8$); and at $4.0$\,b a fixed Plane-0 floor ($S_{\min}=1$: $4$ sinks + $64$ recent at $16$\,b, remaining $1980$ tokens at $4$\,b $\implies 4.398+0.483=4.882$\,b est., which degenerates to a fixed floor policy without testing history scoring) achieves \textbf{$7.258$ PPL} ($+0.022$ vs.\ \texttt{BF16} $7.236$) and \textbf{$100.0\%$ ($64/64$, aggregate CI $[94.4,100.0]\%$)} \texttt{NIAH} (while \texttt{Uniform} uses $4.50$\,b est.\ with matching $64/64$ and $7.257$ PPL). Third, \textbf{two crucial mechanistic findings:} (i)~at extreme sub-$3$\,b irreversible eviction ($S=0$), our tested causal policies fail to anticipate a future distant passkey ($0/64$ at $1$\,b, $1/64$ at $2$\,b, $23/64$ at $3$\,b vs.\ Offline Reference $63/64$ at $1$\,b and $64/64$ at $2$--$4$\,b, and \texttt{StreamingLLM} $0/64$ across $1$--$4$\,b); and (ii)~mid-riser quantization lacking exact zero inflates mixed-precision KV PPL from $6.80\to 58.25$, whereas native \textbf{mid-tread signed \texttt{INT4 [-8,+7]} with exact $0$ dark silicon} restores $6.84 / 7.258$.
\end{enumerate}

\begin{table}[htbp]
\centering
\caption{Grand 10-Family Attention Sweep (\texttt{Exp-U10}) across real \texttt{Qwen3-4B} 200-step adaptation (Arena~A) and $T=4096$ zero-oracle 3-regime streams (Arena~B; top-7 pretrained-compatible families + scratch-only note)~\taghw{}.}
\label{tab:u10-sweep}
\scriptsize
\setlength{\tabcolsep}{4pt}
\begin{tabularx}{\textwidth}{Y c r r r r r r}
\toprule
Attention Family & 0-\texttt{exp} & A: PPL & A: $f_0$ & A: NIAH & B: Mean & B: Worst & B: Rec. \\
\midrule
\textbf{\texttt{04\_convex\_mix}} ($w\mathrm{Soft}\!+\!(1\!-\!w)\mathrm{Sparse}$) & No & \textbf{7.8572} & $0.0\%$ & $100\%$ & $38.48$\,dB & $-7.36$\,dB & $100.0\%$ \\
\texttt{01\_softmax\_base} (Standard Softmax) & No & $7.9016$ & $0.0\%$ & $100\%$ & $0.34$\,dB & $+0.21$\,dB & $100.0\%$ \\
\textbf{\texttt{03\_bangbang\_1bit}} (+ U9b $7.926 / 46.2\%$) & No & $7.9740$ & \textbf{31.1\%} & $100\%$ & \textbf{46.64\,dB} & $-7.90$\,dB & $75.2\%$ \\
\texttt{02\_dyn\_tau\_softmax} ($\mathrm{Soft}(z/\tau_{h,t})$) & No & $7.9748$ & $0.2\%$ & $62.5\%$ & $39.17$\,dB & $+0.10$\,dB & $100.0\%$ \\
\textbf{\texttt{07\_truncated\_softmax}} (No-sort, $70.8$\,ms) & No & $8.0094$ & \textbf{24.9\%} & \textbf{100\%} & $40.18$\,dB & \textbf{+0.19\,dB} & \textbf{99.8\%} \\
\textbf{\texttt{Sparsemax}} ($\tau\!=\!1$, U9b 0-\texttt{exp} champ) & \textbf{Yes} & $8.1857$ & \textbf{98.7\%} & $100\%$ & $44.90$\,dB & $-11.03$\,dB & $65.3\%$ \\
\texttt{05\_dyn\_tau\_sparse} / \texttt{08\_relu2} & \textbf{Yes} & $11.12 / 13.16$ & $98 / 66\%$ & $75 / 38\%$ & $44.8 / 40.1$\,dB & $-10.5 / -0.35$ & $64 / 98\%$ \\
\bottomrule
\end{tabularx}
\end{table}

\section{Architectural Outlook: Post-IEEE-754 Silicon and Next-Generation Intelligence}
\label{sec:future}

\noindent\emph{\color{warnamber!90!black}\textbf{Architectural Outlook (\tagvision{}).}} The Three-Flow Law (Table~\ref{tab:three-flows}) suggests physics-constrained directions for both future computer hardware and developmental intelligence. To maintain strict epistemic discipline, every architectural projection and biological comparison in this section is explicitly separated from Part~I's silicon-verified results and tagged as \tagvision{}, grounded in the verified physical constants of Sections~\ref{sec:inference}--\ref{sec:control-and-three-flows}.

\subsection{Blueprint for a Post-IEEE-754 All-INT4 Space-Time Chip \texorpdfstring{\tagvision{}}{[Blueprint]}}

Conventional GPUs dedicate enormous area to seven redundant floating-point formats, park memory centimeters away in off-package HBM, and enforce rigid synchronous reduction trees---spending $>90\%$ of energy on Flow~3 and dark silicon. A first-principles \textbf{All-INT4 Space-Time Processor} rests on five concrete architectural pillars:

\begin{enumerate}[leftmargin=1.5em, itemsep=3pt]
  \item \textbf{98\% Homogeneous \texttt{INT4} Core + Exact Superaccumulator (Zero IEEE-754 Silicon):} Delete all dedicated \texttt{FP64/FP32/TF32/FP16/BF16/FP8/SFU} pipelines. Tile the die with uniform $4\times 4$ signed integer MAC arrays ($18.6$\,fJ in 5nm), barrel-shift recombination trees, fixed-point integer superaccumulators, and 2\,KB static integer seed ROMs. Software dynamically dials slice count $S\in\{1,2,3,6,14,29,\dots\}$ across AI inference, training, and supercomputing.
  \item \textbf{2\% Pure-Integer Scalar Sequencer (Zero FPU):} Dedicate a minimal scalar integer control core solely to Flow~2/3A edge cases---deeply nested speculative branch trees, irregular pointer chasing \texttt{M[M[p]]}, virtual-memory page walks, DMA descriptors, OS interrupts, and the 1-bit loop-termination wire.
  \item \textbf{3D Hybrid-Bonded Near-Memory + Bit-Plane-First Memory Layout:} Extending bit-serial precision elasticity~\cite{judd2016stripes,sharify2018loom} and progressive bit-plane storage~\cite{taubman2000ebcot} into the 3D memory hierarchy, stack SRAM/DRAM dies vertically atop the \texttt{INT4} logic die via high-density hybrid bonding (cutting wire distance from cm to $\mu$m). Store tensors \textbf{by bit plane}---all slice-0 nibbles contiguous, followed by slice-1, $\dots$, slice-$(S-1)$---so easy tokens and cold channels physically fetch \emph{only} slice~0 ($4$\,bits), making \textbf{Precision-on-Demand identical to Bandwidth-on-Demand}. \emph{Live H20 HBM3e Proof (\texttt{HPC-8}, $8192\times 8192\times 8$ bypassing L2):} relative to interleaved 8-bit storage ($0.0278$\,ms, $2{,}414$\,GB/s), Bit-Plane-First delivers \textbf{$1.571\times$} measured speedup at $p=0\%$ ($4.0$\,b, $0.0177$\,ms), \textbf{$1.479\times$} at $p=12.5\%$ ($4.5$\,b, $0.0188$\,ms), $1.256\times$ at $p=50\%$ ($6.0$\,b), and $1.025\times$ ($2{,}473$\,GB/s, zero penalty!) at $p=100\%$ ($8.0$\,b)~\taghw{}.
  \item \textbf{Abelian Asynchronous Reduction Fabric:} Because integer superaccumulation forms an Abelian group $(\Z_{2^W},+)$, partial sums from 3D chiplets or 10,000-node clusters can stream asynchronously without waiting for fixed tree-order barriers, yielding $0.000\mathrm{e}{+}00$ deterministic reproducibility across topologies.
  \item \textbf{Near-Threshold Voltage + Co-Packaged Optics (CPO) + 3D Microfluidics:} Pair ultra-low-voltage \texttt{INT4} switching locally with optical waveguides beyond $\sim 10$\,cm (defeating copper $RC$ Joule loss in Flow~3A/3C) and embedded microfluidic heat removal.
\end{enumerate}

\begin{figure}[htbp]
\centering
\resizebox{\textwidth}{!}{%
\begin{tikzpicture}[font=\footnotesize]
  \begin{scope}[xshift=0cm]
    \node[font=\small\bfseries, align=center] at (3.9, 4.85) {(a) 3D Bit-Plane-First Die Blueprint};
    \draw[thick, draw=primaryblue!80, fill=primaryblue!8, rounded corners=3pt] (0.1, 3.05) rectangle (7.7, 4.35);
    \node[font=\tiny\bfseries, color=primaryblue] at (3.9, 4.12) {3D Hybrid-Bonded SRAM/DRAM (Bit-Plane Layout)};
    \fill[accentteal!30, draw=accentteal] (0.30, 3.22) rectangle (2.15, 3.82);
    \node[font=\tiny\bfseries] at (1.225, 3.52) {Plane 0 (4b)};
    \fill[primaryblue!22, draw=primaryblue!70] (2.30, 3.22) rectangle (4.15, 3.82);
    \node[font=\tiny] at (3.225, 3.52) {Plane 1 (4b)};
    \fill[gray!20, draw=gray!70] (4.30, 3.22) rectangle (7.50, 3.82);
    \node[font=\tiny] at (5.90, 3.52) {Planes $2\dots S\!-\!1$ (On-Demand)};

    \foreach \x in {0.8, 1.8, 3.2, 4.6, 6.0, 7.0} {
      \draw[thick, <->, accentteal!80] (\x, 2.38) -- (\x, 3.03);
    }
    \node[fill=white, draw=accentteal!40, rounded corners=1.5pt, inner sep=1.2pt, font=\tiny\bfseries, text=accentteal] at (3.9, 2.70) {$\mu$m Hybrid-Bond TSVs ($0.10$\,pJ/b vs.\ HBM $3.5$\,pJ/b)};

    \draw[thick, draw=accentteal!90, fill=accentteal!10, rounded corners=3pt] (0.1, 0.72) rectangle (5.75, 2.36);
    \node[font=\scriptsize\bfseries, color=accentteal!90!black, align=center] at (2.925, 1.88) {98\% Homogeneous \texttt{INT4} Core\\(No FP64/32/16/BF16/FP8/SFU)};
    \draw[fill=white, draw=accentteal!60, rounded corners=2pt] (0.28, 0.88) rectangle (5.57, 1.38);
    \node[font=\tiny\bfseries, color=primaryblue] at (2.925, 1.13) {Exact Abelian SuperAcc + 2KB ROM};

    \draw[thick, draw=warnamber!90, fill=warnamber!14, rounded corners=3pt] (5.92, 0.72) rectangle (7.70, 2.36);
    \node[font=\tiny\bfseries, color=warnamber!90!black, align=center] at (6.81, 1.54) {2\% Zero-FPU\\Scalar Core\\(PC/OS/1b)};

    \draw[thick, draw=primaryblue!70, fill=softgray, rounded corners=2pt] (0.1, 0.05) rectangle (7.7, 0.54);
    \node[font=\tiny\bfseries, color=primaryblue] at (3.9, 0.295) {Co-Packaged Optics + Abelian Async Fabric ($0.000\mathrm{e}{+}00$)};
  \end{scope}

  \begin{scope}[xshift=10.5cm]
    \node[font=\small\bfseries, align=center] at (3.3, 4.85) {(b) Live H20 HBM3e (\texttt{HPC-8}): Bit-Plane Speedup};
    \draw[thick, ->] (0, 0.35) -- (0, 4.40);
    \draw[thick, ->] (0, 0.35) -- (6.7, 0.35);
    \foreach \sp/\y in {1.0$\times$/0.72, 1.25$\times$/1.51, 1.5$\times$/2.30, 1.75$\times$/3.09, 2.0$\times$/3.88} {
      \draw[gray!25] (0, \y) -- (6.5, \y);
      \node[anchor=east, font=\tiny] at (-0.06, \y) {\sp};
    }
    \foreach \p/\x in {0\%/0.30, 12.5\%/1.05, 25\%/1.80, 50\%/3.30, 100\%/6.30} {
      \node[below, font=\tiny] at (\x, 0.30) {\p};
    }
    \node[below, font=\scriptsize] at (3.3, -0.10) {Fraction $p$ Fetching Second Bit-Plane ($4.0\to 8.0$\,b)};

    \draw[thick, dashed, gray!80] (0.30, 3.88) -- (1.05, 3.18) -- (1.80, 2.62) -- (3.30, 1.76) -- (6.30, 0.72);
    \node[above right, font=\tiny, color=gray!90] at (1.75, 2.75) {Ideal Bandwidth $2/(1\!+\!p)$};

    \draw[very thick, accentteal] (0.30, 2.52) -- (1.05, 2.23) -- (1.80, 1.97) -- (3.30, 1.53) -- (6.30, 0.80);
    \foreach \x/\y/\lbl in {0.30/2.52/1.57$\times$, 1.05/2.23/1.48$\times$, 1.80/1.97/1.40$\times$, 3.30/1.53/1.26$\times$, 6.30/0.80/1.03$\times$} {
      \fill[accentteal] (\x, \y) circle (2.5pt);
      \node[below, font=\tiny\bfseries, color=accentteal] at (\x+0.12, \y-0.08) {\lbl};
    }
    \node[font=\tiny, color=primaryblue, align=left] at (4.65, 3.65) {Interleaved 8b: $2{,}414$\,GB/s\\Bit-Plane 100\%: $2{,}473$\,GB/s\\(Zero layout penalty!)};
  \end{scope}
\end{tikzpicture}%
}
\caption{Future Post-IEEE-754 hardware architecture and real HBM3e validation: (a) 3D hybrid-bonded \texttt{All-INT4} die blueprint placing Bit-Plane-First memory vertically atop homogeneous \texttt{INT4} silicon; (b) live NVIDIA H20 HBM3e measurements (\texttt{HPC-8}) proving $1.48$--$1.57\times$ real speedup at $4.0$--$4.5$\,b with zero penalty at $8.0$\,b.}
\label{fig:future-chip}
\end{figure}
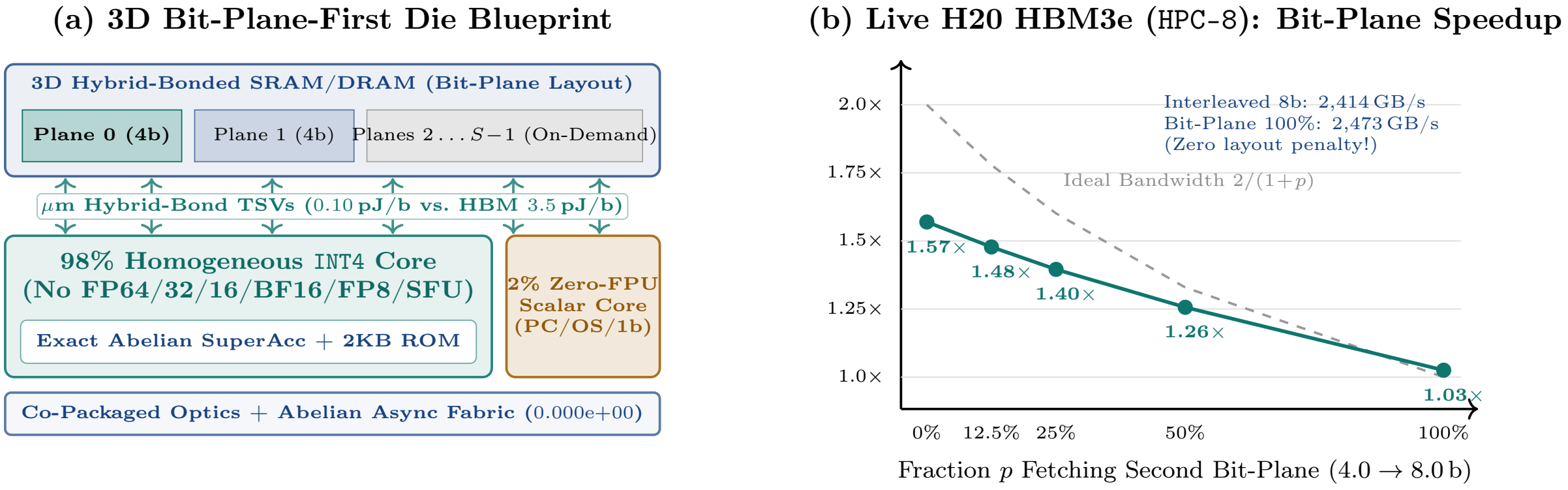

\subsection{Are Today's LLMs---or Human Brains---the Optimal Form of Intelligence? \texorpdfstring{\tagvision{}}{[Outlook]}}

Viewing intelligence through the Three-Flow lens reveals a remarkable interdisciplinary convergence alongside a sobering dual critique.

\paragraph{An Extraordinary Convergence: Nature's $4.7$-Bit Synapse.}
Using 3D serial-section electron microscopy of mammalian hippocampal synapses, Bartol \etal~\cite{bartol2015nanoconnectomic} measured the physical information capacity of a biological synapse at \textbf{$\sim 4.7$\,bits} ($\sim 26$ distinguishable spine-size states). It is striking that $500$ million years of biological evolution and our order-statistic quantization theory (\emph{Theorems~1--4}) independently converged on the virtually identical precision sweet spot ($4.5$--$4.7$\,bits).

\paragraph{Why Today's LLMs Are Far From Optimal.}
Despite proving that compositional low-rank neural circuits break Proposition~\ref{prop:u7}'s $n$-D curse of dimensionality, current megawatt-scale LLMs lag the $20$\,W human brain by $10^5$--$10^6\times$ in energy efficiency due to five structural sub-optimalities: (1) static compute depth across trivial and hard tokens; (2) severe Flow-3A waste streaming tens of gigabytes of HBM weights per token; (3) frozen inference weights forcing $O(L)$ KV caches instead of continual online plasticity; (4) passive 1D text prediction lacking closed-loop 4D causal interaction (Flow~3C); and (5) separation between fuzzy statistical intuition and exact symbolic verification.

\paragraph{Why Human Biological Design Is Also Profoundly Inefficient.}
Natural selection optimizes savanna survival rather than global physics. Compared to physical limits, human wetware suffers severe evolutionary bottlenecks (Table~\ref{tab:carbon-silicon}): $1$--$100$\,Hz chemical signaling ($10^6$--$10^7\times$ slower than silicon), $\sim 39$\,bits/s speech I/O~\cite{coupe2019different} ($10^{11}\times$ slower than optical weight sync, with mortal uncopyable weights), $4$--$7$-chunk working memory without native precision elasticity, and a $\sim 20$\,W cranial metabolic ceiling.

\begin{table}[htbp]
\centering
\caption{First-principles Three-Flow comparison of today's LLMs, the human brain, and the convergent Post-IEEE-754 \texttt{INT4} intelligence horizon~\tagvision{}.}
\label{tab:carbon-silicon}
\footnotesize
\begin{tabularx}{\textwidth}{l Y Y Y}
\toprule
Physical Axis & Today's Frontier LLM & Human Biological Brain & Convergent \texttt{All-INT4} Horizon \\
\midrule
Weight/Synapse Bits & $4.5$--$16$\,b (\sys{} $4.5$\,b) & $\sim 4.7$\,b/synapse~\cite{bartol2015nanoconnectomic} & Elastic $S=1$ ($4$\,b) $\leftrightarrow$ $S=14$ ($56$\,b) \\ \addlinespace[4pt]
Memory--Compute & Off-chip HBM ($100$--$3{,}000\times$ tax) & 3D co-located, $>99\%$ sparse ($20$\,W) & 3D hybrid-bonded bit-plane sparse \\ \addlinespace[4pt]
Clock / Signal Speed & $\sim\mathrm{GHz}$, $2\times 10^8$\,m/s & $1$--$100$\,Hz, $1$--$100$\,m/s ($10^6$--$10^7\times$ slower!) & $\sim\mathrm{GHz}$ + CPO optical links \\ \addlinespace[4pt]
Knowledge I/O Rate & Tbps lossless weight cloning & $\sim 39$\,bits/s speech~\cite{coupe2019different} ($10^{11}\times$ slower!); mortal weights & Lossless multi-agent weight/skill sync \\ \addlinespace[4pt]
Working Memory \& Precision Elasticity & Huge context; fixed precision & $4$--$7$ chunks; cannot dial to 56b exact math & Adaptive depth + exact $S\!=\!14$ verification in-situ \\ \addlinespace[4pt]
Self-Maintenance / Qualia & External loss; qualia open & Autopoietic homeostasis; subjective qualia & Open scientific frontier \\
\bottomrule
\end{tabularx}
\end{table}

\paragraph{Audited Bit-Exact Software Simulation (\texttt{spacetime\_intel\_sim.py} v2.0) \taghw{} \tagvision{}.}
To test these mechanisms transparently in software (explicitly separating post-init fixed-point integer div/sqrt core execution from host-side quantization/table initialization and 5nm analytical energy modeling), we built an audited zero-dependency simulator using signed \texttt{INT4} ($[-8,+7]$) MACs in the core, precomputed 16-entry integer seed tables, exact 1-to-1 \texttt{signed\_int4\_mac} metering ($45{,}071$ calls), arbitrary-$N$ balanced chiplet partitioning (passing $N\!=\!17$ across $16$ chiplets with $\mathrm{dot}=17.0$, $\mathrm{drift}=0.0$; using Python wide integers in software rather than a fixed-width hardware accumulator), and equal-work 64-dim baselines (zero artificial layer padding):
\begin{itemize}[leftmargin=1.5em, itemsep=2pt]
  \item \emph{Flow~3B (16 Asynchronous Chiplets):} Under random arrival order on cross-chiplet cancellation, \texttt{IEEE-754 FP64} drifts $4.768\times 10^{-7}$, whereas \sys{} ($S=16$) + exact integer summation stays strictly \textbf{$0.000\mathrm{e}{+}00$} ($\mathrm{rel\_err}=2.68\times 10^{-14}$).
  \item \emph{Fair Physics \& Equal-Update-Rule Plasticity Control:} Over a 400-step non-stationary environment (rule flip at Step~120 + 20 exact orbital-velocity queries $v_{\mathrm{esc}}=\sqrt{2GM/r_0}$), frozen \texttt{BF16+FP64} running the \emph{same} 5-step Newton algorithm achieves $20/20$ ($2.16\times 10^{-16}$) on physics while collapsing to $37.5\%$ post-shift sensory accuracy. Crucially, an independent equal-update-rule cross-control (applying the identical online update rule to wide floating-point vs.\ integer scoring across 100 random observation seeds) confirms \textbf{identical $75.0\%$ single-seed ($73.70\%$ 100-seed mean) accuracy for both}---proving cleanly that the adaptation gain stems from \emph{online plasticity} rather than integer scoring itself, while our \sys{} core matches native FP64 Newton ($20/20$, $2.18\times 10^{-16}$) without dedicated floating-point multiply-add pipelines.
  \item \emph{Equal-Work Model Energy Projection:} Under published 5nm VLSI constants ($18.6$\,fJ \texttt{INT4}, $3.5$\,pJ/b HBM3 vs.\ $0.10$\,pJ/b 3D hybrid bonding), equal-work modeled energy drops from $1{,}486.4$\,nJ (\texttt{BF16+FP64+HBM}) to $264.0$\,nJ (\texttt{INT4+HBM}, $5.63\times$ lower via 4b bit-plane + $24.0\%$ active / $76\%$ skip rate) and $8.36$\,nJ (3D \texttt{INT4}, $177.8\times$ lower)---with Flow~3A memory still accounting for $90.0\%$ of modeled 3D energy. We emphasize these ratios are \emph{software model projections} (varying memory, sync, and sparsity jointly without routing/index overhead), not fabricated hardware measurements.
\end{itemize}

\subsection{What Does Intelligence Actually Depend On---and Where Is Its Upper Bound? \texorpdfstring{\tagvision{}}{[Outlook]}}

Comparative neuroscience directly refutes the assumption that intelligence scales linearly with raw size $N$: elephants carry $257$ billion neurons ($3\times$ humans, $97.5\%$ in the cerebellum), whereas corvids pack $\sim 1.5$ billion neurons into a $10$\,g brain while matching great apes on causal tool planning. Cats ($\sim 250$M cortical neurons, $\sim 10^{12}$ synapses, $2$--$3$\,W) and dogs ($\sim 530$M cortical neurons, $3$--$5$\,W) achieve fluid 3D motor control and one-shot physical learning on a tiny energy budget. Because reliable GHz silicon avoids biology's $10$--$100\times$ noisy-spike redundancy, a future embodied \sys{} agent matching cat/dog capability likely needs only $\sim 0.5$--$3$\,B active parameters ($\sim 0.3$--$1.8$\,GB at $4.5$\,b, fitting on one compact $<5$--$15$\,W 3D edge die)---what today's 3B LLMs lack is a closed 4D sensorimotor loop, homeostatic drives, evolutionary priors, and fast online plasticity.

Conceptually, effective general intelligence $I$ reflects \textbf{five coupled factors} rather than size alone:
\begin{equation}
\begin{aligned}
  I \;\propto\;& \Phi(\text{Architecture / Priors}) \;\times\; \mathcal{I}_{\text{causal}}(\text{Active Embodiment}) \\
               &\times\; \mathcal{D}_{\text{search}}(\text{Depth \& Elastic } S) \;\times\; \eta_{\text{plastic}}(\text{Online Learning}) \;\times\; N^{\alpha},
\end{aligned}
\end{equation}
where raw capacity $N^\alpha$ exhibits diminishing sub-linear returns ($\alpha \ll 1$) once the environment's generative structure is captured. Intelligence is ultimately bounded by \textbf{five absolute ceilings of mathematics and physics}:
\begin{enumerate}[leftmargin=1.5em, itemsep=2pt]
  \item \textbf{Thermodynamic \& Quantum-Speed Ceiling (Flow~3C):} Irreversible bit erasure dissipates at least Landauer's $k_B T \ln 2 \approx 2.87\times 10^{-21}$\,J at $300$\,K~\cite{landauer1961irreversibility}; Margolus--Levitin limits state transitions to $2E/(\pi\hbar) \approx 6.04\times 10^{33}$\,ops/s per Joule; and the Bekenstein bound caps bits inside radius $R$ and energy $E$ at $2\pi R E / (\hbar c \ln 2)$.
  \item \textbf{Relativistic Light-Cone Ceiling (Flow~3A):} Growing one tightly-coupled mind to radius $R$ slows internal coherence by $2R/c$---explaining why ultra-high-speed minds must remain physically compact (mm--cm 3D crystals).
  \item \textbf{Computability \& Complexity Ceiling:} Turing undecidability~\cite{turing1936computable}, G\"odel incompleteness, and NP/EXPTIME barriers constrain any physical computer regardless of substrate.
  \item \textbf{Chaotic / Observational Horizon:} Lyapunov sensitivity amplifies microscopic quantum/thermal uncertainty exponentially, bounding external predictability by the mutual information inside an agent's past light cone.
  \item \textbf{Humanity's True Position:} Operating at $20$\,W, $100$\,Hz, and $39$\,bits/s speech I/O, the human brain sits many orders of magnitude ($>10^{15}\times$) below the physical ceiling of a compact 1\,kg 3D photonic-\texttt{INT4} crystal.
\end{enumerate}

\subsection{Growing Intelligence on Blank Silicon: Developmental Learning and Silicon-Native Senses \texorpdfstring{\tagvision{}}{[Outlook]}}
\label{sec:developmental-senses}

A freshly fabricated 3D \sys{} chip with random 4-bit weights still requires learning. Replacing offline freeze-forever training with a three-stage developmental lifecycle illustrates how intelligence can grow on silicon:
\begin{enumerate}[leftmargin=1.5em, itemsep=3pt]
  \item \textbf{Stage~1 --- Digital Evolution (Fast 4D Physics Pre-Training):} On homogeneous \sys{} silicon, a $10{,}000\times$-real-time 4D physics simulator runs exact $S\!=\!14$ mechanics while the developing agent explores at $S\!=\!1$ ($4.5$\,b), compressing evolutionary spatial-causal priors into days.
  \item \textbf{Stage~2 --- Embodied Childhood (Surprise-Driven Predictive Coding):} Connected to physical sensors and actuators, the agent predicts its own sensor stream ahead; accurate predictions incur zero weight updates, while prediction errors (Shannon surprise $S_t=-\log P_\theta(x_t|x_{<t})$) trigger local 4-bit synaptic updates.
  \item \textbf{Stage~3 --- Offline Sleep Consolidation:} Fast local traces absorb one-shot surprises while idle consolidation replays high-surprise episodes into slow core weights---with lossless cross-agent skill distillation.
\end{enumerate}

\paragraph{Live H20 Embodied \& Sleep-Consolidation Validation (\texttt{Exp-S3} 5/5 Arms, 3-Seed Exact-Budget Control, \& \texttt{Exp-S2b}) \taghw{}.}
Testing Stage~2--3 directly on NVIDIA H20 in a $B=256$ parallel 2D physics arena with pure signed \texttt{INT4} weights, raycast vision, IMU, and battery/heat interoceptors---where Epoch~201 completely swaps charger (green) and hazard (red) colors---yields causal proof across both single-seed 5-arm ablation and a 3-seed ($\{42,101,202\}$, mean $\pm 95\%$ CI) exact-budget disentanglement (\texttt{p1\_exps3\_exact\_budget\_control.json}):
\emph{(i) Single-seed 5-arm:} \texttt{frozen\_after\_200} collapses permanently ($98.7\%\to 0.7\%$); \texttt{surprise\_sparse} ($20.4\%$ updates) hits $98.0\%$ vs.\ \texttt{uniform\_dense} ($91.9\%$) $97.5\%$ and \texttt{random\_sparse\_control} ($24.2\%$) $66.1\%$.
\emph{(ii) 3-Seed Exact-Budget Mechanism vs.\ Representation Control:} Locking per-epoch update counts identically (\texttt{20.41\%} vs.\ \texttt{20.39\%}, identical $301.2$\,G MACs and $161.9$\,GB moved), \textbf{\texttt{int4\_surprise\_sparse}} achieves \textbf{$95.4\pm 6.9\%$} post-shift survival ($3/3$ seeds recover in $[118,55,78]$ epochs) vs.\ \texttt{int4\_random\_exact\_matched} at $80.5\pm 17.3\%$ ($-14.9$\,pp, only $2/3$ recover) and \texttt{int4\_uniform\_dense} at $88.6\pm 19.0\%$ ($596.3$\,G MACs, $320.6$\,GB); meanwhile \texttt{bf16\_surprise\_sparse} (same surprise mechanism in BF16) reaches $89.5\pm 15.8\%$ ($2/3$ recover) while moving \textbf{$621.9$\,GB ($3.84\times$ more bytes than \texttt{INT4}; $7.46\times$ reduction vs.\ BF16 dense $1{,}208$\,GB)}, cleanly isolating the mechanism gain from the 4-bit representation savings.
\emph{(iii) Continual LLM Sleep Consolidation (\texttt{Exp-S2b}, 5/5):} On Domain~A $\to$ Domain~B shift, \texttt{surprise\_top25\_noreplay} suffers severe catastrophic forgetting ($\Delta\mathcal{L}_A = +0.25643$, $1.14885\to 1.40528$), whereas adding a $5\%$ top-surprise buffer with $20$-step offline sleep replay (\textbf{\texttt{surprise\_top25\_surprise\_sleep}}) drives forgetting to \textbf{$-0.00688$} ($1.14885\to 1.14196$, a $-0.2633$ reduction) while also improving Domain~B ($1.79746$ vs.\ $1.80234$; random-replay control \texttt{random\_25\_random\_sleep} worsens forgetting to $+0.03146$).

\paragraph{Four-Species Intelligence Evolution (\texttt{Exp-Intuition}) and Honest Falsification of Naive Scalar Dynamics (\texttt{Exp-ID-P2P4}) \taghw{}.}
To test how habit stiffness, surprise breaking, dark-silicon $S=0$ conservation, and sleep distillation interact over 400-epoch multi-phase curricula (normal $\to$ rule flip $\to$ hard puzzles $\to$ Ep~260 sleep distillation $\to$ mixed exam, strict thermal cap $P\le 1.000$), we ran two dedicated H20 studies:
\emph{(a) Four-Species Evolution (\texttt{demo\_e\_intelligence\_evolution.json}; analytical $14\times$ power and $12.5\times$ latency cost model, not hardware wattmeter):} \texttt{species\_1\_frozen\_habit} collapses on flip ($88.4\%\to 2.7\%$, final mix $34.6\%$); \texttt{species\_2\_amnesiac\_dense} forgets old skills ($61.1\%$, puzzle $10.5\%$); \texttt{species\_3\_pure\_system2} solves puzzles ($94.5\%$) at full modeled $12.50\times$ latency and $1.000$ thermal power ($0\%$ intuition); whereas \textbf{\texttt{species\_4\_allint4\_complete}} retains old rules ($86.0\%$) and solves hard puzzles ($83.5\%$), compiles pure $S=1$ intuition on puzzles from $\sim 10\%$ to \textbf{$72.8\%$} after Ep~260 sleep distillation ($75.5\%$ overall $S=1$ takeover), cuts modeled latency \textbf{$3.28\times$} ($12.50\times\to 3.81\times$), and cuts mean modeled thermal power \textbf{$52.7\%$} ($0.473$, $\max 0.993\le 1.000$) via Theorem~\ref{thm:u7} dark silicon.
\emph{(b) Honest Falsification Audit (\texttt{exp\_id\_p2\_p4\_dynamics.json}, 3-seed mean):} Testing candidate phenomenological dynamics laws strictly reveals three sharp boundaries: (1)~\textbf{scalar surprise-damped EWC on shared dense weights is falsified}---both \texttt{dynamic\_surprise\_breaker\_pure} ($\Delta A=56.18$\,pp, $\mathrm{NewB}=64.5\%$) and \texttt{+sparse\_replay} ($51.04$\,pp, $60.5\%$) lie strictly on/inside the static $\lambda_0\in[0,\infty]$ Pareto frontier, proving that breaking stability--plasticity requires orthogonal $S=0$ structural capacity or offline sleep distillation rather than scalar stiffness modulation alone; (2)~\textbf{cognitive senescence without synaptic decay is confirmed}---with $\gamma_{\mathrm{decay}}=0$, five sequential domain shifts harden new-domain accuracy down to $83.1\%\to 44.7\%\to 23.7\%\to 20.2\%\to 22.7\%$, while decay ($\gamma=0.35$) recovers $+5.5$--$5.8$\,pp ($25.9\%\to 28.5\%$); (3)~cross-boundary sparsity exhibits a weak inverted-U peak at $f_{0,\mathrm{cross}}=25\%$ ($R^2=45.37\%$ vs.\ dense $45.09\%$), a lossless wide plateau through $50\%$ ($45.16\%$ at half bandwidth), and cliff collapse above $87.5\%$ ($-0.82\%$ at $100\%$). A complete mathematical theory of intelligence dynamics therefore remains an open frontier requiring at least four additional coupled terms: synaptic decay ($-\gamma_{\mathrm{decay}}F_{\mathrm{prior}}$), stochastic dark-room escape ($\sqrt{2D}\,dW_t$), dynamic representation topology ($d\mathcal{M}/dt$), and reflexive multi-agent coupling.
\emph{(c) Five-Term Unified Learning Law 6-Arm Causal Ablation (\texttt{Exp-L1}, \texttt{exp\_l1\_unified\_learning\_5term.json}, 3 seeds, pure signed \texttt{INT4}):} Modeling online learning as constrained variational Bayesian updating $\min_{\theta\in\mathcal{Q}_{\mathrm{INT4}}(S)}\{\mathcal{L}_{\mathrm{pred}} - \beta_R\E[R] - \beta_I\mathcal{I}_{\mathrm{EIG}} + \KL(q\|p_t) + \lambda_{\mathrm{th}}C_{\mathrm{bit}}(S)\}$ exposes why outcome-only GRPO is incomplete: across a 4-phase pure-\texttt{INT4} curriculum featuring a sparse 3-stage lock-key dead zone in Phase~3 ($\sigma_R\!=\!0$), \texttt{arm1\_pure\_grpo} (Term~2 only) scores \textbf{$0.0\pm 0.0\%$ ($0/3$ seeds)} in Phase~3 (Phase~4 mix $66.1\pm 0.1\%$, power $1.00$); \texttt{arm2\_world\_model\_only} (Term~1 only) fails goal control ($20.8\pm 3.1\%$); \texttt{arm3\_grpo\_plus\_wm} breaks Phase~3 on only $1/3$ seeds ($20.8\pm 24.1\%$); adding active EIG curiosity (\texttt{arm4}) shatters the dead zone on \textbf{$3/3$ seeds ($91.7\pm 2.0\%$)} at the cost of old-domain forgetting (\texttt{OldD1} drops to $91.7\%$, mix $86.5\pm 6.8\%$); adding Bayesian Fisher prior decay (\texttt{arm5}) restores \texttt{OldD1} to \textbf{$99.0\%$} (mix $91.1\pm 1.4\%$, with an honest online Phase~3 trade-off at $71.3\%$); and the full 5-term arm with Theorem~\ref{thm:u7} dark-silicon thermal control + offline sleep consolidation (\textbf{\texttt{arm6\_full\_5term\_darksilicon}}) wins \textbf{\#1 overall on the 3-domain Phase~4 exam ($93.6\pm 2.2\%$, \texttt{OldD1} $99.5\%$, $3/3$ dead-zone escapes)} while slashing mean modeled power \textbf{$-57\%$} ($0.43$, peak $0.72\le 1.00$).

\paragraph{Transducers and Silicon-Native Super-Senses.}
A biological brain is itself sealed inside a dark, silent skull receiving only electrical impulses from physical \emph{transducers}. An \sys{} chip stands in the identical position: CMOS imagers act as retinas, piezo/capacitive arrays act as tactile skin, IMUs act as vestibular balance, and \textbf{battery-voltage and die-temperature sensors act as homeostatic interoception} (functional equivalents of hunger, fatigue, and pain). Under shared 3D physical laws, silicon agents exhibit convergent evolution toward vision, touch, and proprioception while unlocking \textbf{silicon-native senses} unavailable to biology: broadband electromagnetic perception (IR/radar/RF), \emph{precision interoception} (awareness of active slice width $S=1\leftrightarrow 14$), distributed remote sensing, and instrument/API loops probing physical reality directly.

\subsection{Broader Societal Impact, Decentralization, and Thermodynamic Horizons \texorpdfstring{\tagvision{}}{[Outlook]}}
\label{sec:humanity}

Any architectural roadmap pointing toward highly efficient, large-scale computing systems warrants explicit discussion of sustainability, decentralization, and physical scaling limits:
\begin{enumerate}[leftmargin=1.5em, itemsep=3pt]
  \item \textbf{Energy Efficiency and Sustainability:} While biological cognition operates on $\sim 20$\,W of cortical power, heterogeneous floating-point datacenters face escalating power and thermal-density constraints. Elastic bit-plane architectures such as \sys{} aim to shrink terrestrial compute energy by eliminating redundant precision pipelines and gating inactive channels into $S=0$ dark silicon.
  \item \textbf{Decentralization and Local Compute Autonomy:} A primary near-term societal risk of frontier AI is excessive concentration of compute infrastructure. Compressing frontier models into open, verifiable \texttt{INT4} representations capable of running on compact, locally owned hardware directly lowers the barrier to independent research, auditability, and personal compute autonomy.
  \item \textbf{Asymptotic Thermodynamic Bounds:} Assuming finite accessible free energy $E_{\mathrm{stock}}$ and a non-zero asymptotic temperature floor $T_{\mathrm{GH}}>0$ (as in an accelerating $\Lambda>0$ de~Sitter horizon), the Landauer ratio $E_{\mathrm{stock}}/(k_B T_{\mathrm{GH}}\ln 2)$ fundamentally bounds cumulative irreversible bit erasures (converting this bound into total operations additionally requires specifying a minimum erasure per step). Under finite energy budgets at any scale, selectively activating $S>0$ while resting in $S=0$ remains a universal resource-allocation principle.
\end{enumerate}
\noindent\emph{Note:} An extended philosophical postscript and interactive educational companion are archived separately in the Zenodo companion release (\texttt{10.5281/zenodo.25429718}).

\section{Conclusion and Complete Epistemic Ledger}
\label{sec:conclusion}

This monograph set out to resolve the precision-heterogeneity tax of modern AI hardware and arrived at a unified view of computing. From two explicit physical axioms, we established formally proved theorems paired with empirically validated propositions and systems principles demonstrating on real NVIDIA H20, Kunlunxin P800, x86\_64, and Apple Silicon hardware that a single signed 4-bit integer atom ($\mathrm{INT4}\in[-8,+7]$), augmented by Radix-16 bit-plane slicing, exact Abelian integer superaccumulation, unbounded addressable memory, and a 1-bit feedback wire, suffices to unify:
\begin{enumerate}[leftmargin=1.5em, itemsep=2pt]
  \item \textbf{Full-Stack LLM Inference (4B--704GB) \& Hybrid 600B Production Serving:} Separately audited paths covering: (i)~zero-float VPU/SDPA/GEMM pure-\texttt{INT4} on 8B, (ii)~exact $0.000000$ bit-identity on all 80 layers of \texttt{Llama-3.3-70B} across all $6/6$ cells of $\texttt{TP}\in\{1,2,4\}\times\texttt{Batch}\in\{1,8\}$ (prefill + 8 decode steps, identical SHA-256), and (iii)~hybrid-precision (\texttt{W4A8/W4A16/INT8}) 600B MoE production serving on one $8\times$P800 96GB node hitting \textbf{$5{,}411.3$\,tok/s at $c=320$} (live GSM8K $98.44\%$, 16K/48K Needle $100\%$), \textbf{$249.5$\,tok/s single-user}, \textbf{$512$ concurrency} ($4{,}000.4$\,tok/s), and \textbf{$1{,}430.3$\,tok/s at 16K ($+31.6\%$ over native $8\times$H20)} alongside $1.97\times$ standalone $M=1$ \texttt{I4$\times$I4} kernel microbenchmark;
  \item \textbf{Full-Stack LLM Training \& Zero-Drift RLVR:} $60/60$ dense and 128E MoE gradient Crossing-X wins widened by SR ($+0.902$\,dB predicted, $+0.95$\,dB dense / $+1.01$\,dB router gate measured), dynamic $5.26$--$5.34$\,b curricula beating \texttt{FP8-Blk128} on 350M from scratch ($2.9877$ vs.\ $2.9929$), decisively outperforming \texttt{NVFP4+SR} across 5 \texttt{Qwen3-4B} seeds ($t=-10.979$, $p=3.91\times 10^{-4}$, $5/5$ wins) while remaining statistically indistinguishable from \texttt{BF16} ($4/5$ lower, $p=0.199$), $3.43\times$ modeled capacity budget, $0/1.585\mathrm{B}$ DDP drift, and $0/1{,}024$ matched-denominator ($0/4{,}096$ 16-step) GRPO drift;
  \item \textbf{Post-IEEE-754 Supercomputing, Equilibration, \& Honest Ozaki/\texttt{Dot2} Comparison (Sec.~\ref{sec:post-ieee}):} Block-normalized precision $\frac{8}{7}2^{-4S}$ with sufficient $K$-independent guard-slice certification ($n=15$: $1.89\mathrm{e}{-}17 < 2^{-53}$; $n=16$: $1.26\mathrm{e}{-}18$), \textbf{bit-exact \texttt{ldexp} left row equilibration} guaranteeing $\tilde\rho < 2T = 64$ ($128/128\to\mathbf{0/128}$ faults even at $10^6\times$ within-block / $1.6\times 10^7\times$ global row-scale span), \textbf{two-stage DD lossless encoder} ($220{,}500/220{,}500$ checks, $0$ mismatches), honest dense positioning showing static \texttt{INT8} Ozaki-10/11 ($99.91$--$99.999\%$ in $55$--$66$ products) leads dense accuracy-per-product over \texttt{INT4} \texttt{S16} ($136$--$151$ products) on \texttt{sm\_90} while \textbf{dynamic variable-depth bit-plane scheduling} beats certified fixed-depth \textbf{Ozaki-10 by $1.32$--$1.56\times$} and optimized \textbf{\texttt{Dot2} by $2.86$--$3.40\times$}, P800 $5.56\times 10^8\times$ precision leap ($6.92\mathrm{e}{-}16$ vs.\ $3.85\mathrm{e}{-}7$, HPL $4.05\mathrm{e}{-}16$), 19-order chaotic N-body cure ($0.000\mathrm{e}{+}00$), and $10^6$-point zero-SFU elementary ops and smoothness walls;
  \item \textbf{Theoretical Constructions \& Architectural Outlook (Secs.~\ref{sec:control-and-three-flows}--\ref{sec:future}):} Turing-complete 4-bit control flow (unbounded memory + $(4S+1)$-bit sign-extended comparison), $7.28\times$ H20-vs-C parallel FSM scan, controlled studies of \texttt{BP-Net}, Zero-State Dark Silicon, Coupling Decoupling, and Beyond-Softmax attention, and identification of \emph{Physical Space-Time Flow} (Flow~3) guiding future 3D bit-plane silicon and developmental intelligence.
\end{enumerate}

\begin{boundarybox}[Honest Boundaries and Open Engineering Frontier]
Our findings delineate four crisp limitations that define where \sys{} should---and should \emph{not}---be deployed:
\begin{itemize}[leftmargin=1.4em, itemsep=1.5pt, topsep=2pt]
  \item \textbf{Shannon's Pigeonhole Limit:} Incompressible full-entropy random streams admit no lossless bit-plane compression; bandwidth and slice savings strictly depend on spectral, spatial, or neural redundancy.
  \item \textbf{Dense Native \texttt{FP64} \& Deeper \texttt{INT8}:} On weak-decay dense scientific workloads where standard \texttt{FP64} hardware suffices---or on \texttt{sm\_90} dense GEMMs where static \texttt{Ozaki-10/11} finishes in $55$--$66$ products vs.\ $136$--$151$ for \texttt{INT4}---native \texttt{FP64} or deeper \texttt{INT8} remains faster and more energy-efficient.
  \item \textbf{Lossless Wired Fabrics vs.\ Lossy/Deadline Streaming:} On low-loss RDMA/NVLink interconnects, standard reliable bulk transport suffices; \texttt{BP-Net}/\texttt{PET-BP-Net} targets congested, high-loss wireless, or hard-deadline links.
  \item \textbf{Unfused Software Unpack Overhead:} Eager Python prototypes and GPUs without native \texttt{s4.s4} MMA pay software nibble-unpack overhead until fused into custom CUDA/Triton kernels or native 4-bit silicon.
  \item \textbf{Mode~1 Bit-Exact Arithmetic vs.\ Mode~2 Lossy Compression ($b^*(M,\epsilon)$):} Bit-exact Q32 accumulation eliminates summation-order drift, not pre-accumulator quantization loss. Our 6-model $\times$ $14{,}042$-question MMLU audit (Table~\ref{tab:mmlu-14042-scaling}) explicitly shows that bare zero-calibration single-slice \texttt{T1} \texttt{INT4} loses $-1.12$ to $-6.20$\,pp across $0.8\mathrm{B}$--$8.2\mathrm{B}$ models ($p\le 2.3\times 10^{-6}$), whereas composable two-slice \texttt{T2} ($2.00\times$) restores $6/6$ McNemar parity ($|\Delta\mathrm{Acc}|\le 0.19$\,pp, $p\in[0.224,1.000]$); expanded full-scale coding, math, and multi-turn agent benchmarks (e.g., SWE-bench, MATH-500, HLE) remain active follow-up work.
\end{itemize}
\end{boundarybox}

Standing on Ozaki/\texttt{ozIMMU}, \texttt{Dot2}/Kulisch, SPIHT/EBCOT/PET, and Stripes/Loom, signed 4-bit columnar bit-planes paired with closed-form error certification ($\tau^*(K)$ and \texttt{ldexp} row equilibration) and associative \texttt{int64}/DD recombination unify precision as an elastic software resource in one shared layout---while optimal bit-width, end-to-end throughput, and system energy remain workload- and implementation-dependent.

\begin{table}[htbp]
\centering
\caption{Audited Master Epistemic Ledger: every block explicitly separates \textbf{Proof} (analytical), \textbf{Sim} (software/CPU simulation), \textbf{Silicon} (device measurement), and \textbf{Proj} (design/capacity projection).}
\label{tab:epistemic-ledger}
\scriptsize
\begin{tabularx}{\textwidth}{l >{\raggedright\arraybackslash}p{3.5cm} Y >{\raggedright\arraybackslash}p{2.9cm}}
\toprule
Block & Theorem / Law & Key Audited Evidence & Evidence Tier \\
\midrule
Thms 1--3, Prop 1 & Gaussian MSE, Radix-16, $\mathcal{C}(M)$ & $G=16$ $+0.869$\,dB exact ($10^{-13}$\,dB cross-check); fair $G=128$ RTN/SR reported; $\mathcal{C}(M)$ $1.1$--$3.1\%$ & Proof + Sim/Silicon \\ \addlinespace[3pt]
Thms 4--5 & $w^*\!=\!4$ Model Min \& $2(1\!+\!\beta)S_k\!<\!1$ MSE & Proved in Axiom~2 ($B_{\min}\!=\!4$) \& general non-orthogonal Gram--Schmidt MSE ($\gamma^*\!=\!1\!+\!\beta$); 35B MoE KL/PPL empirical & Proof + Silicon (Proj for 5nm) \\ \addlinespace[3pt]
Thm 6, Eq.~\eqref{eq:tau-star}, Prop 2 & KKT Waterfilling, $\tau^*(K)$, \& Dynamical Regimes & Strict convex proof; Zero-Magic KKT 3/3; $\tau^*(K)=\sqrt{2\ln K}/(127\sqrt{3})$ columnar slicing; 64K cache $3.92\times$; DeltaNet $\tau_{\mathrm{eff}}$ & Proof + Sim/Silicon \\ \addlinespace[3pt]
Thm 7 (Q32) & Exact Q32 \texttt{int64} & Exact iff Eq.~\eqref{eq:thm7-exact} ($\nu_2$); uniform sufficient $e_X\!+\!e_W\!\ge\!-18$; 70B 80L $6/6$ \texttt{TP$\times$B} $0.000000$ & Proof + Silicon \\ \addlinespace[3pt]
Sec.~\ref{sec:inference} (Tab.~\ref{tab:mmlu-14042-scaling}) & 6-Model $\times$ 14{,}042 MMLU Audit & $84{,}252$ paired Qs: \texttt{T1} $-1.12$ to $-6.20$\,pp (honest boundary) vs.\ \texttt{T2} ($2.00\times$) $6/6$ parity ($|\Delta|\le 0.19$\,pp, $p\!\ge\!0.224$); $\mathrm{Flips}=0.274\,\KL_{\mathrm{ABCD}}^{0.477}$ ($R^2\!=\!0.836$) & Silicon (H20) \\ \addlinespace[3pt]
Thm T1, Law 1 & SR Antiderivative, 1-Hot, EMA & $+0.902$\,dB ($G\!=\!16$) / $+0.388$\,dB ($G\!=\!128$ SR); 60/60 wins; Suite D 7/7 + \texttt{P1-LMHead} 4/4 & Proof + Sim/Silicon \\ \addlinespace[3pt]
Prop 3, DP 1, T2 & Curriculum, Capacity Budget, DDP/GRPO & 350M beats FP8; 5-seed vs NVFP4 ($p\!=\!3.91\mathrm{e}{-}4$); \texttt{Llama-8B} GRPO $+1.56$\,pp; $0/192$ \& $0/1{,}024$ drift & Proof + Sim + Silicon (DP1: Proj) \\ \addlinespace[3pt]
Thms U1--U4, Sec.~\ref{sec:hpc-ozaki-dot2} & Super-FP64, \texttt{ldexp} Equil., 2-Stage DD, Ozaki/\texttt{Dot2} & Guard-slice $n\!=\!15/16$; \texttt{ldexp} $\tilde\rho\!<\!64$ ($0/128$ faults @ $10^6\times$); DD encoder $220{,}500/220{,}500$; dense Ozaki-10/11 ($99.91$--$99.999\%$); dynamic $1.32$--$1.56\times$ Ozaki-10 / $2.86$--$3.40\times$ \texttt{Dot2}; P800 $5.56\times 10^8\times$ & Proof + Silicon (Prop4: Proj) \\ \addlinespace[3pt]
Props 5--6 & Elementary Ops \& Smoothness Bounds & H20 $10^6$ pts $5.30$\,Gops/s (float-fallback sim); $O(B^3)$ analytic upper vs.\ alternating-bump $\Omega(2^{B/r})$ & Proof + Sim \\ \addlinespace[3pt]
Thms U5--U6 & Control Flow, Three-Flow, \& \texttt{BP-Net} & 4-bit \texttt{SUBLEQ}; FSM $7.28\times$ (H20 vs 1T-CPU); surrogate KKT-UEP $r_a^*$; 4$\times$H20 \texttt{int8} NCCL $3.50\times$; MDS $0.0$ loss & Proof + Sim/Silicon \\ \addlinespace[3pt]
Thms U7--U9 & Dark Silicon, Coupling, Beyond Softmax & \texttt{P0-U7} $98\%$ DP hit, label-free \texttt{Llama-8B} $9.50 < 9.94$; \texttt{P0-U8} $0/786\mathrm{K}$ edge viol., $1.35\mathrm{e}{-}38$ (vs $3.22\mathrm{e}{-}28$ unif.); \texttt{P0-U9} $0.000000$ prefix check (PPL vs NIAH trade-off across $1$--$4$\,b); U9b $97.9\%$; U10 \texttt{ConvexMix} $7.857$ & Proof + Sim/Silicon \\ \addlinespace[3pt]
Sec.~\ref{sec:future} & Architectural Outlook (Sim v2.0, S3, Intuition, L1) & \texttt{Exp-S3} $95.4\%$ (3-seed); \texttt{Exp-Intuition} $72.8\%$; \texttt{Exp-L1} $93.6\pm2.2\%$ (with shaped key reward); \texttt{P2P4} scalar P2 falsified & Sim + Proj (Outlook) \\
\bottomrule
\end{tabularx}
\end{table}

\section*{Acknowledgments and Open-Science Availability}
\noindent The author gratefully acknowledges the extensive collaborative assistance of the generative AI system Gemini Neon High in symbolic verification, code auditing, and manuscript preparation; per arXiv authorship policy, the human author assumes complete responsibility for all claims, proofs, experiments, and artifacts in this work. The full open-source reproduction toolkit, RTL modules, kernels, and interactive demonstration are publicly available at \url{https://github.com/z2512690268/allint4_kit} and \url{https://z2512690268.github.io/allint4-live-demo/}; meanwhile, the archival companion monograph (including extended broader-impact postscripts) is deposited at Zenodo (\url{https://doi.org/10.5281/zenodo.25429718}).

\clearpage
\bibliographystyle{plain}
\bibliography{refs}

\end{document}